\documentclass[12pt]{article}

\usepackage{newtxtext,newtxmath}

\usepackage{graphicx}

\usepackage[letterpaper,margin=1in]{geometry}

\renewenvironment{abstract}
	{\quotation}
	{\endquotation}

\date{}

\makeatletter
\renewcommand{\fnum@figure}{\textbf{Figure \thefigure}}
\renewcommand{\fnum@table}{\textbf{Table \thetable}}
\makeatother

\usepackage{scicite}

\usepackage{url}

\newcommand{\ket}[1]{\lvert #1 \rangle}
\newcommand{\bra}[1]{\langle #1 \rvert}

\newcommand{\expval}[1]{\langle #1 \rangle}

\def\scititle{
	Near-Heisenberg-limited sensing with two-axis counter-twisting in a single trapped-ion qudit
}
\title{\bfseries \boldmath \scititle}

\author{
	Evan R. Ritchie$^{1\ast}$,
	Juan C. Zuñiga Castro$^{2}$,
	Yicheng Zhang$^{3}$,
	David J. Wineland$^{1}$,\and
	David T. C. Allcock$^{1}$,
	Ana Maria Rey$^{4}$,
	Jameson O'Reilly$^{1\ast}$\and
	\small$^{1}$Department of Physics and Astronomy, University of Oregon, Eugene, OR, USA.\and\
	\small$^{2}$Homer L. Dodge Department of Physics and Astronomy, The University of Oklahoma, Norman, OK, USA.\and
	\small$^{3}$Department of Physics and Astronomy, George Mason University, Fairfax, VA, USA. \and
	\small$^{4}$JILA, NIST and Department of Physics, University of Colorado, Boulder, CO, USA. \and
	\small$^\ast$Corresponding authors. Email: eritchi2@uoregon.edu, joreilly@uoregon.edu\and
}

\begin{document} 

% Insert the title and author list
\maketitle

\begin{abstract} \bfseries \boldmath

Spin squeezing enables atomic sensors to surpass the standard quantum limit, but its generation must compete with decoherence. In trapped-ion qubits, squeezing typically relies on interactions mediated by shared motion, with coupling strengths suppressed by the Lamb--Dicke parameter. We circumvent this limitation by engineering three nonlinear spin Hamiltonians through stimulated Raman transitions within six levels of a single $^{40}\mathrm{Ca}^{+}$ ion. Two-axis counter-twisting exploits a dynamical instability to generate $3.39\,\mathrm{dB}$ of squeezing in just $4.6\,\mu\mathrm{s}$. Continued evolution produces non-Gaussian states for which time-reversal readout reveals $5.92\,\mathrm{dB}$ of metrological gain after $10.5\,\mu\mathrm{s}$ of preparation, within $1.1\,\mathrm{dB}$ of the Heisenberg limit. This gain witnesses entanglement between the electron's orbital and spin degrees of freedom. We further show theoretically that combining fast local nonlinear control with switchable phonon-mediated interactions accelerates the preparation of metrologically useful many-body states, opening a route to quantum-enhanced precision spectroscopy.
\end{abstract}

\noindent
Quantum correlations can enhance the sensitivity of atomic sensors beyond the standard quantum limit (SQL). These correlations can be generated both between different atoms and among the internal degrees of freedom of individual atoms. Their practical utility, however, depends critically on how rapidly they can be generated, as long preparation times increase exposure to decoherence and reduce the fraction of each measurement cycle available for interrogation. Trapped ions, with their narrow optical transitions~\cite{Marshall2025,Zhang2026,Arnold2026}, long coherence times~\cite{Ruster2016,Wang2021}, and precise quantum control, are particularly attractive platforms for precision spectroscopy. In conventional trapped-ion sensors, each ion encodes a two-level system (qubit), and surpassing the SQL requires entanglement between ions. Such entanglement is typically generated through interactions mediated by shared motional modes~\cite{RevModPhys.93.025001,Gilmore2021,Franke2023}. At fixed optical drive strength, however, the coupling to these modes is suppressed by the Lamb--Dicke parameter, limiting the rate at which quantum correlations can be established.

The rich internal structure of trapped ions offers a complementary route to quantum-enhanced sensing. Encoding quantum information in multiple internal levels (qudits) has already opened new opportunities for quantum simulation~\cite{Senko2015,Meth2025} and quantum error correction~\cite{Brock2025,DeBry2026}. For metrology, a particularly attractive feature of qudits is their ability to support nonlinear spin dynamics within a single particle. Unlike a spin-$1/2$ system, for which the square of any spin component is proportional to the identity, a spin $J>1/2$ admits nontrivial quadratic spin Hamiltonians. These can generate spin squeezing and, more generally, reduce the rotation-angle variance from the coherent spin state (CSS) limit, $1/(2J)$, toward the Heisenberg limit (HL), $1/(2J)^2$ without requiring interactions between particles~\cite{Pezze2018,Braun2018}.

Experiments with Cs atoms demonstrated internal spin squeezing through optical and magnetic control~\cite{Chaudhury2007}, including effective two-axis counter-twisting and squeezing associated with nuclear--electronic spin entanglement~\cite{Fernholz2008}. In Dy~\cite{Lu2010,Chalopin2018,Evrard2019} and $^{173}\mathrm{Yb}$ atoms~\cite{Yang2024}, nonlinear spin dynamics have enabled the preparation of Schr{\"o}dinger-cat states with near-Heisenberg-limited sensitivity, with coherence times reaching minutes in the latter. Trapped-ion qudits offer the additional opportunity to combine fast, programmable nonlinear control within individual particles with tunable interactions between them, bringing together two complementary resources for quantum-enhanced sensing.

The efficiency of state preparation depends on both the strength and the form of the underlying nonlinear Hamiltonian. Although linear rotations combined with a suitable nonlinear operation suffice for universal control within a spin manifold~\cite{Deutsch2010}, synthesizing a desired evolution can require lengthy pulse sequences. A particularly appealing Hamiltonian is two-axis counter-twisting (TACT), introduced alongside one-axis twisting (OAT) by Kitagawa and Ueda~\cite{Kitagawa1993}. Whereas OAT generates squeezing through a shearing of the spin distribution, TACT exploits a dynamical instability that exponentially suppresses fluctuations along one quadrature while amplifying them along the orthogonal one in the large-spin limit. This mechanism enables rapid preparation of states with Heisenberg scaling of the sensitivity~\cite{Kajtoch2015}. Despite numerous proposals for its implementation~\cite{Liu2011,Wang2017,Trail2010}, TACT has remained experimentally challenging, with recent realizations using cavity-mediated interactions~\cite{Luo2025} and Floquet-engineered interactions between polar molecules~\cite{Miller2024}. Related twist-and-turn dynamics have also enabled quantum-enhanced sensing in Bose--Einstein condensates~\cite{Muessel2015} and optical cavities~\cite{LiScrambling2023}.

Here we demonstrate programmable nonlinear spin dynamics within the six-level $J=5/2$ manifold of a single trapped $^{40}\mathrm{Ca}^{+}$ ion. Using stimulated Raman transitions, we directly engineer OAT, spin-dependent rotation (SDR), and TACT without the Lamb--Dicke suppression associated with motional sidebands (Fig.~\ref{fig:fig1}). 

Through spin Wigner function tomography, we visualize the distinct dynamics generated by SDR and TACT, including the emergence of spin squeezing and highly non-Gaussian states (Fig.~\ref{fig:dynamics}). With TACT, we achieve $3.39^{+0.42}_{-0.38}\,\mathrm{dB}$ of Ramsey sensitivity enhancement after just $4.6\,\mu\mathrm{s}$ of nonlinear evolution (Fig.~\ref{fig:squeezing}). Beyond the optimal squeezing time, we exploit the reversibility of TACT to access the metrological potential of non-Gaussian states through a single population measurement (Fig.~\ref{fig:tact_tr}). After $10.5\,\mu\mathrm{s}$ of state preparation, we infer a metrological gain of $5.92^{+0.09}_{-0.21}\,\mathrm{dB}$, within $1.1\,\mathrm{dB}$ of the single-qudit HL, witnessing entanglement between the orbital and spin degrees of freedom of the valence electron.

Finally, we explore how fast nonlinear dynamics within individual ions can accelerate the generation of metrologically useful correlations between ions. Previous theoretical~\cite{Norris2012,Kurucz2010} and experimental~\cite{Zhang2025} studies have demonstrated the benefits of combining internal and collective spin squeezing. Trapped ions offer the flexibility to independently control both processes using the same optical fields. We show theoretically that combining local nonlinear control with switchable phonon-mediated interactions accelerates the preparation of collective probes whose sensitivity surpasses that achievable with independent, optimally prepared qudits (Fig.~\ref{fig:multiqudit}). Together with the recent demonstration of nuclear-spin squeezing transfer onto an optical clock transition in $^{171}\mathrm{Yb}$~\cite{PedrozoPenafiel2020}, these results point toward new opportunities for quantum-enhanced optical spectroscopy.

\subsection*{Experimental Platform and Hamiltonian Engineering}
\begin{figure}
    \centering
    \includegraphics[width=\textwidth]{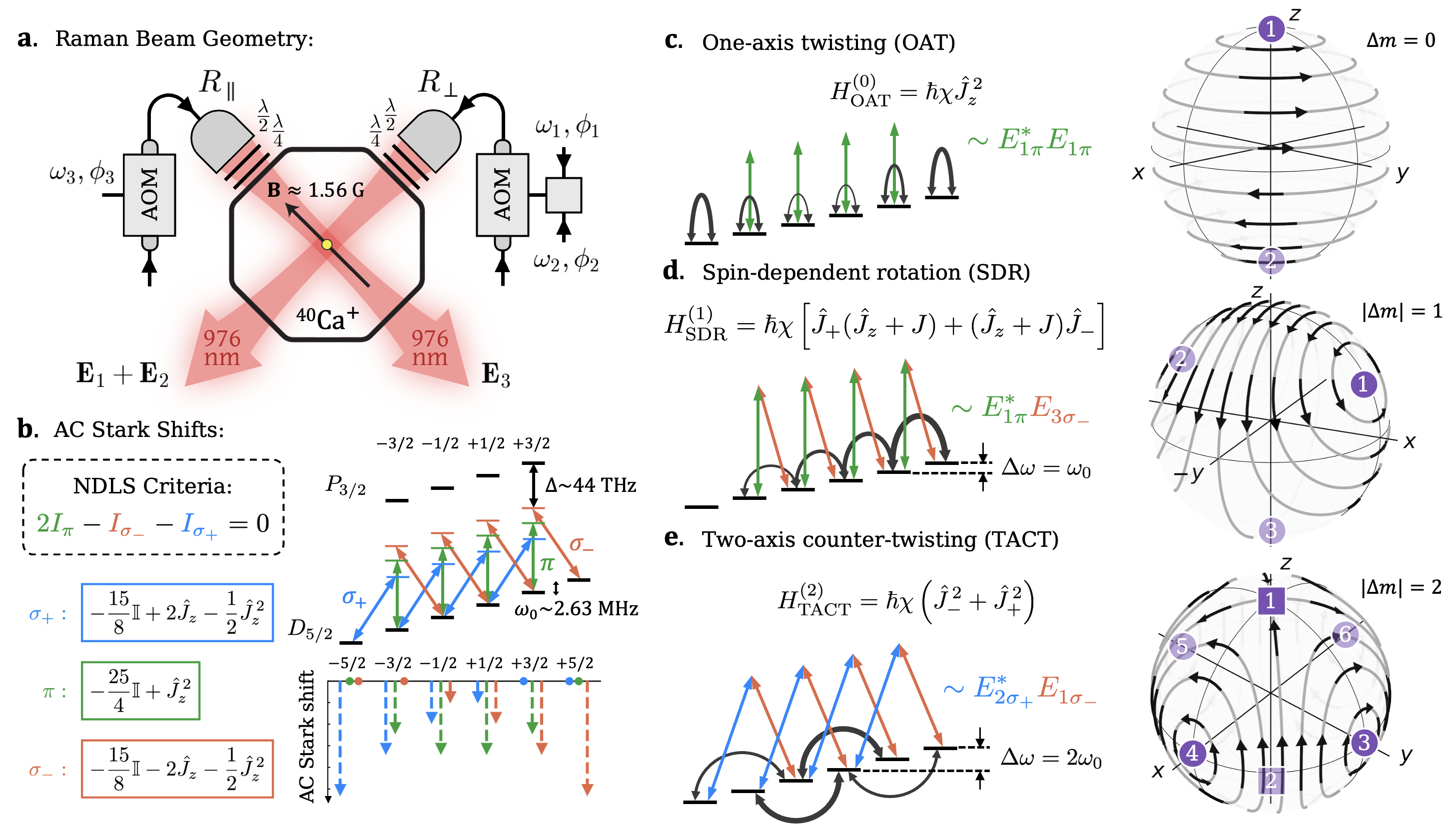}
    \caption{\textbf{Experimental setup and tunable nonlinear interactions.} (\textbf{a}) Geometry of the Raman beams used to generate nonlinear operations. Quarter- and half-waveplates (QWPs and HWPs) and acousto-optic modulators (AOMs) control the polarization composition, intensity, frequency, and phase of the Raman fields. (\textbf{b}) Dipole-allowed coupling between the $D_{5/2}$ and $P_{3/2}$ manifolds via 976 nm Raman light (top), and the corresponding ac Stark shifts induced by each spherical polarization component (bottom). The condition for nulling the tensor light shifts is also shown. (\textbf{c}-\textbf{e}) Three nonlinear spin Hamiltonians directly accessible using the Raman system: one-axis twisting (OAT), spin-dependent rotation (SDR), and two-axis counter-twisting (TACT). Black arrows indicate the effective intra-$D_{5/2}$ couplings, with widths indicating relative coupling strengths. The corresponding spheres depict the mean-field phase-space flows. Stable and unstable fixed points are indicated by blue circles and squares, respectively, with shaded markers denoting fixed points on the opposite side of the sphere.}
    \label{fig:fig1}
\end{figure}

We encode a spin-$5/2$ qudit in the six Zeeman sublevels $\ket{m}\equiv\ket{D_{5/2},m}$ of the metastable $3d\,{}^2D_{5/2}$ manifold of a single trapped $^{40}\mathrm{Ca}^+$ ion [Fig.~\ref{fig:fig1}(a,b)]. A 1.56\,G bias magnetic field defines the quantization axis and produces a nearly uniform splitting $\omega_0=2\pi\times2.63$\,MHz between adjacent sublevels. We prepare and detect individual qudit states through coherent optical shelving at 729\,nm and fluorescence detection on the 397\,nm $4s\,{}^2S_{1/2}\leftrightarrow4p\,{}^2P_{1/2}$ transition (see Methods, Qudit state preparation and readout).

The nearly uniform level spacing allows a single resonant radio-frequency (RF) magnetic field to coherently rotate the entire spin. By controlling the RF phase $\phi$ and pulse duration, we implement rotations $R_\phi(\theta)=\exp(-i\theta\hat J_\phi)$, where $\hat J_\phi=\hat J_x\cos\phi+\hat J_y\sin\phi$ and $\hat J_{x,y,z}$ are the spin-$5/2$ angular momentum operators. We use these rotations both to imprint controlled signals and to characterize the quantum states generated by nonlinear evolution.

To visualize these states, we reconstruct the spin Wigner function, a quasiprobability distribution on the Bloch sphere that provides a complete representation of the spin density matrix. A coherent spin state appears as a nearly circular distribution centered along its mean-spin direction, while spin squeezing manifests as a narrowing of the distribution along one direction and a broadening along the orthogonal one. More complex, non-Gaussian states can develop interference fringes and regions of negative quasiprobability. Experimentally, we sample the Wigner function at different points on the sphere by applying RF rotations that map the corresponding spin direction onto the quantization axis, followed by measurements of the six Zeeman populations $p_m$. The Wigner function at each point is then obtained as a weighted sum $W=\sum_m w_m p_m$, where the weights $w_m$ are independent of the quantum state (see Supplementary Text, Spin Wigner function tomography).

While RF rotations change the orientation of a spin distribution, they preserve its shape. To reshape the distribution and generate nonclassical states, we engineer nonlinear spin dynamics using stimulated Raman transitions. We illuminate the ion with 976\,nm light detuned by $\Delta\approx-2\pi\times44$\,THz from the $D_{5/2}\leftrightarrow P_{3/2}$ transition [Fig.~\ref{fig:fig1}(a,b)]. Since each electric-dipole interaction transforms as a rank-one spherical tensor, the two-photon coupling through virtual excitation of the $P_{3/2}$ manifold decomposes according to the angular momentum addition rule $1\otimes1=0\oplus1\oplus2$, yielding scalar, vector, and rank-two tensor contributions.

Each tensor of rank $K$ has components $Q=-K,\ldots,K$ that couple Zeeman sublevels with $\Delta m=Q$. For a uniformly spaced Zeeman ladder, energy and angular momentum conservation require $\Delta\omega\equiv\omega_i-\omega_j=\omega_0\Delta m$ and $q_i-q_j=\Delta m$, where $\omega_{i,j}$ and $q_{i,j}=0,\pm1$ denote the angular frequencies and angular momentum projections (in units of $\hbar$) of the absorbed and emitted photons, respectively. Since $|Q|\leq K$, transitions with $|\Delta m|=2$ exclusively involve rank-two tensors, whereas those with $|\Delta m|=1$ admit both vector and rank-two tensor contributions. Multiple Raman pathways can satisfy both conservation laws. Their amplitudes, proportional to products of optical field amplitudes and Clebsch--Gordan coefficients divided by $\Delta$, interfere coherently, allowing the optical polarizations to control the relative strengths of linear and nonlinear spin couplings.

By controlling the polarizations, intensities, frequencies, and relative phases of the Raman fields, we therefore engineer the effective Hamiltonian (see Supplementary Text, Derivation of accessible effective intra-$D_{5/2}$ Hamiltonians)
\begin{equation}
\frac{\hat H_{\mathrm{eff}}}{\hbar}=
\underbrace{\delta_0\hat{\mathbb I}}_{\text{common shift}}+
\underbrace{\sum_\alpha\Omega_\alpha\hat J_\alpha}_{\text{linear rotations}}+
\underbrace{\frac{1}{2}\sum_{\alpha,\beta}\chi_{\alpha\beta}\{\hat J_\alpha,\hat J_\beta\}}_{\text{nonlinear dynamics}}.
\label{eq:tensor}
\end{equation}
Here $\alpha,\beta\in\{x,y,z\}$, and $\{\hat A,\hat B\}=\hat A\hat B+\hat B\hat A$. The linear and quadratic coupling strengths, $\Omega_\alpha$ and $\chi_{\alpha\beta}$, arise from the vector and rank-two tensor contributions, respectively. We selectively engineer three nonlinear Hamiltonians by tuning the Raman frequency difference to $0$, $\omega_0$, and $2\omega_0$, corresponding to $|\Delta m|=0$, $1$, and $2$, respectively.

We first consider processes in which a photon is absorbed from and emitted into the same optical tone ($\Delta m=0$). These processes generate AC Stark shifts [Fig.~\ref{fig:fig1}(b)] described by
\begin{equation}
\frac{\hat H^{(0)}}{\hbar}=\delta_0\hat{\mathbb I}+\Omega_z\hat J_z+\chi_{zz}\hat J_z^{\,2}.
\label{eq:lightshifts}
\end{equation}
The scalar term shifts all levels equally, while the vector term uniformly modifies the Zeeman splitting. The tensor term generates a quadratic dependence of the energy on $m$, directly realizing the OAT Hamiltonian [Fig.~\ref{fig:fig1}(c)]. Its strength, $\chi_{zz}\propto 2I_\pi-I_{\sigma_+}-I_{\sigma_-}$, is controlled by the total optical intensities in the three polarization components. The resulting spin-dependent precession about the $z$ axis shears an initially equatorial coherent spin state, generating spin squeezing~\cite{Fernholz2008,Chalopin2018}.

While desirable for OAT, the quadratic light shift makes the Zeeman ladder anharmonic, preventing a single Raman beat note from simultaneously addressing all transitions with a given $\Delta m$ on resonance. To restore uniform spacing while retaining the off-diagonal Raman couplings, we adjust the optical intensities and polarizations to satisfy $2I_\pi=I_{\sigma_+}+I_{\sigma_-}$. 

We realize this nulled differential light shift (NDLS) condition in two configurations [Fig.~\ref{fig:fig1}(a)], using either two beams propagating perpendicular ($R_\perp$) and parallel ($R_\parallel$) to the quantization axis, each carrying one Raman tone (2B), or a single beam ($R_\perp$) carrying both tones (1B).

Tuning the Raman beat note to $|\Delta\omega|=\omega_0$ resonantly couples adjacent Zeeman sublevels through two interfering Raman pathways [Fig.~\ref{fig:fig1}(d)]. For $\Delta m=-1$, the ion can absorb a $\pi$-polarized photon and emit a $\sigma_+$-polarized photon, or absorb a $\sigma_-$-polarized photon and emit a $\pi$-polarized photon. Denoting the corresponding complex optical amplitudes by $A$ and $B$, the linear and quadratic spin couplings are proportional to $A+B$ and $A-B$, respectively (see Supplementary Text, Adjacent-level Raman coupling and spin-dependent rotation). Interference between these pathways can therefore selectively suppress either the linear or the nonlinear contribution.

In our 2B configuration, the beam propagating along the quantization axis cannot support $\pi$ polarization, eliminating pathway $A$. The remaining pathway generates a fixed combination of linear and quadratic interactions, yielding the spin-dependent rotation (SDR) Hamiltonian for $J=5/2$,
\begin{equation}
\begin{aligned}
\frac{\hat H_{\mathrm{SDR}}^{(1)}}{\hbar}
&=\chi_{\mathrm{2B}}^{(1)}\left[4\hat J_x+\{\hat J_x,\hat J_z\}\right]\\
&=\chi_{\mathrm{2B}}^{(1)}\left[\hat J_+(\hat J_z+J)+(\hat J_z+J)\hat J_-\right],
\end{aligned}
\label{eqn:h1}
\end{equation}
where $\hat J_\pm=\hat J_x\pm i\hat J_y$. The linear term generates rotations about the $x$ axis, while the quadratic term makes the rotation rate dependent on the spin projection along $z$, generating squeezing as the mean spin rotates. The fixed ratio between the linear and quadratic couplings leads to an exact cancellation of the transition amplitude between $\ket{-J}$ and $\ket{-J+1}$. Consequently, the stretched state $\ket{-5/2}$ remains isolated from the other five Zeeman sublevels [Fig.~\ref{fig:fig1}(d)].

Tuning the Raman beat note to $|\Delta\omega|=2\omega_0$ provides direct access to purely nonlinear spin dynamics. In this case, a single Raman pathway involving absorption and stimulated emission of photons with opposite circular polarizations transfers two units of angular momentum to the ion. Since only rank-two tensors can mediate these transitions, we directly realize the TACT Hamiltonian
\begin{equation}
\frac{\hat H_{\mathrm{TACT}}^{(2)}(\varphi)}{\hbar}=\chi^{(2)}\left(\hat J_-^{\,2} e^{i\varphi}+\hat J_+^{\,2} e^{-i\varphi}\right).
\label{eq:tact}
\end{equation}
The relative phase of the Raman tones, $\varphi$, controls the orientation of the twisting axes. In particular, shifting $\varphi$ by $\pi$ reverses the sign of the Hamiltonian, enabling time reversal of the nonlinear dynamics without additional control pulses. Both the 1B and 2B configurations support TACT, with the single-beam implementation minimizing sensitivity to differential optical path fluctuations.

For $\varphi=0$, Eq.~(\ref{eq:tact}) reduces to $\hat H_{\mathrm{TACT}}^{(2)}/\hbar=2\chi^{(2)}(\hat J_x^{\,2}-\hat J_y^{\,2})$, describing simultaneous twisting about two orthogonal axes in opposite directions. The resulting dynamics can be understood within a mean-field description, in which the spin is treated as a classical vector whose nonlinear trajectories define a flow on the Bloch sphere [Fig.~\ref{fig:fig1}(e)]. This flow exhibits four stable fixed points along the $\pm x$ and $\pm y$ directions and two unstable fixed points at the poles. Near these unstable fixed points, neighboring trajectories converge exponentially along one direction and diverge exponentially along the orthogonal one. A coherent spin state initialized at either pole therefore develops squeezing along fixed quadratures while its mean-spin direction remains stationary. At the north pole, fluctuations are suppressed along $\mathbf n_+=(\mathbf x+\mathbf y)/\sqrt{2}$ and amplified along $\mathbf n_-=(\mathbf x-\mathbf y)/\sqrt{2}$, with the roles reversed at the south pole.

Remarkably, despite this underlying classical instability, the ideal quantum dynamics of our spin-$5/2$ system are exactly periodic. The $|\Delta m|=2$ selection rule partitions the six-level manifold into two independent three-level subspaces of opposite parity. Each has three equally spaced eigenvalues, $E=0,\pm4\sqrt{7}\hbar\chi^{(2)}$, resulting in a full quantum revival after $T=\pi/(2\sqrt{7}|\chi^{(2)}|)$.

\subsection*{Characterization of Nonlinear Spin Dynamics}
\begin{figure}
    \centering
    \includegraphics[width=\textwidth]{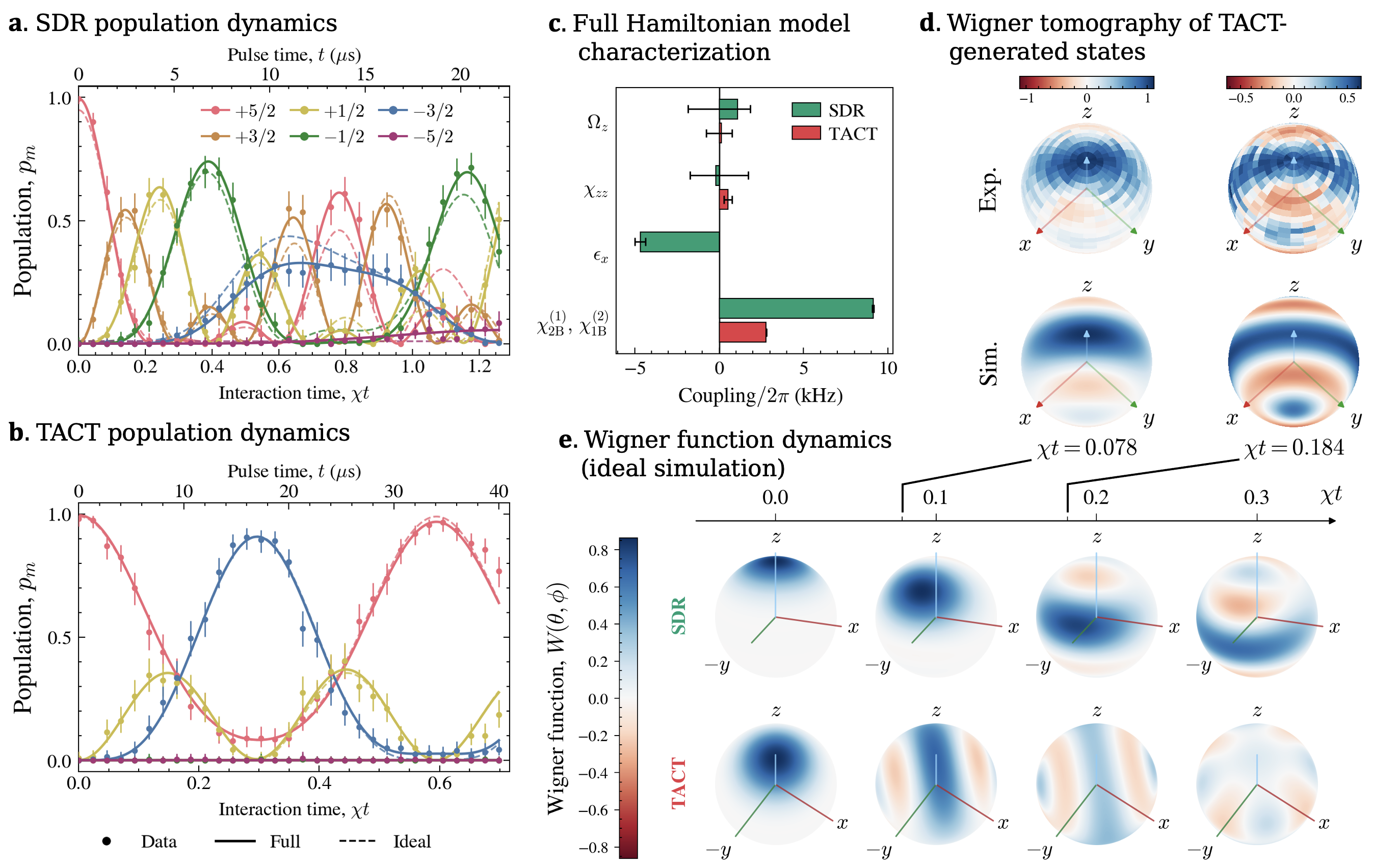}
    \caption{\textbf{Experimental characterization of nonlinear Raman-driven spin dynamics.} (\textbf{a,b}) Population dynamics of the spin-$5/2$ qudit initialized in $\ket{+5/2}$ and evolved under the SDR and TACT Hamiltonians, implemented using the 2B and 1B NDLS configurations, respectively. Error bars denote 95\% confidence intervals. Solid lines show the dynamics predicted by the fitted Hamiltonian models. Dashed lines show the dynamics of the ideal model. (\textbf{c}) Hamiltonian coupling coefficients obtained through maximum-likelihood fits to the population dynamics in (\textbf{a,b}), including residual vector ($\Omega_z$) and tensor ($\chi_{zz}$) light shifts, the deviation of the SDR linear coupling from its ideal value ($\epsilon_x$), and the respective nonlinear coupling strengths. Error bars denote 95\% confidence intervals obtained from the covariance matrices of the fitted parameters. (\textbf{d}) Experimentally reconstructed (top) and simulated (bottom) spin Wigner functions of TACT-generated states near optimal squeezing and maximal quantum Fisher information. The experimental states in (\textbf{d}) are generated using the 2B NDLS configuration. (\textbf{e}) Simulated spin Wigner functions at successive interaction times, illustrating the generation of squeezed states at short times and increasingly non-Gaussian states at longer times.}
    \label{fig:dynamics}
\end{figure}

We initialize the qudit in the coherent spin state $\ket{+5/2}$, at the north pole of the Bloch sphere, and measure the populations of all six Zeeman sublevels as a function of Raman pulse duration. Under SDR (2B), we observe multifrequency oscillations among the five coupled levels, with negligible population of the nominally isolated $\ket{-5/2}$ state [Fig.~\ref{fig:dynamics}(a)]. In contrast, TACT (1B) confines the dynamics to three states of the same parity, $\ket{+5/2}$, $\ket{+1/2}$, and $\ket{-3/2}$, and produces nearly perfect revivals, consistent with the equally spaced spectrum of the ideal Hamiltonian [Fig.~\ref{fig:dynamics}(b)].

To quantify the accuracy of our Hamiltonian engineering, we perform maximum-likelihood fits to the population dynamics, including residual vector and tensor light shifts and, for SDR, deviations from the ideal ratio of linear and quadratic coupling strengths [Fig.~\ref{fig:dynamics}(c)]. We extract nonlinear coupling strengths of $\chi_{\mathrm{2B}}^{(1)}/2\pi=9.106(57)$\,kHz and $\chi_{\mathrm{1B}}^{(2)}/2\pi=2.780(15)$\,kHz for SDR and TACT, respectively. The dominant deviations are a $12.83(75)\%$ reduction in the linear coupling for SDR and a residual tensor light shift of $\chi_{zz}/2\pi=0.53(23)$\,kHz for TACT. The fitted models accurately reproduce the measured dynamics [Fig.~\ref{fig:dynamics}(a,b)]. All uncertainties correspond to 95\% confidence intervals (see Supplementary Text, Hamiltonian characterization from population dynamics).

Much of the faster population redistribution observed under SDR reflects the rotation of the mean spin. The distinct mechanisms by which the two Hamiltonians generate squeezing become apparent in their simulated spin Wigner functions at equal dimensionless interaction times $\chi t$ [Fig.~\ref{fig:dynamics}(e)]. Under SDR, the distribution gradually deforms as it moves away from the north pole. Under TACT, the instability of the north pole drives a rapid contraction of the distribution along one quadrature and expansion along the orthogonal one, while the mean spin initially retains its orientation.

We directly visualize the resulting TACT dynamics through spin Wigner tomography using the 2B configuration [Fig.~\ref{fig:dynamics}(d)]. Near optimal squeezing ($\chi t=0.078$), the reconstructed distribution exhibits reduced fluctuations along the expected quadrature. At longer times ($\chi t=0.184$), near the predicted maximum of the quantum Fisher information (QFI), the distribution develops pronounced non-Gaussian features, including regions of negative quasiprobability. These two regimes offer distinct opportunities for quantum-enhanced sensing, which we explore below using the single-beam implementation of TACT.

\subsection*{Spin Squeezing and Ramsey Sensitivity Enhancement}
The metrological gain from spin squeezing depends on the competition between the suppression of transverse spin fluctuations and the reduction of the mean spin length. This competition is quantified by the squeezing parameter in Ref.~\cite{Wineland1994},
\begin{equation}
\xi_R^2=\frac{2J\displaystyle\min_{\mathbf n_\perp}(\Delta\hat J_{\mathbf n_\perp})^2}{|\langle\hat{\mathbf J}\rangle|^2},
\label{eq:ramsey-wineland}
\end{equation}
where $\mathbf n_\perp$ denotes a unit vector perpendicular to the mean spin. For an optimally aligned Ramsey measurement, $\xi_R^2$ gives the rotation-angle variance normalized to the SQL, with $\xi_R^2<1$ indicating metrological gain.

To measure the metrological gain, we initialize the qudit in $\ket{+5/2}$, apply either TACT or SDR for a duration $t$, and imprint a signal rotation $R_\phi(\theta)$, with $\phi=-\pi/4$ for TACT and $\phi=0$ for SDR [Fig.~\ref{fig:squeezing}(a,d)] (see Supplementary Text, Ramsey sensitivity enhancement characterization). From the measured populations of all six Zeeman sublevels, we determine the rotation-angle sensitivity through error propagation,
\begin{equation}
(\Delta\theta)^2=\frac{(\Delta\hat J_z)^2}{|\partial_\theta\langle\hat J_z\rangle|^2}.
\label{eq:ramsey-propagation}
\end{equation}

A particularly attractive feature of ideal TACT is that the squeezing axes remain fixed during the squeezing dynamics. A rotation by $\theta=\pi/2$ about the anti-squeezed axis maps the squeezed quadrature onto the measurement axis while maximizing the Ramsey signal slope, yielding $2J(\Delta\theta)^2=\xi_R^2$. For SDR, the simultaneous rotation and deformation of the spin distribution cause the optimal sensing angle to vary with preparation time. We report the metrological gain in decibels as $-10\log_{10}[2J(\Delta\theta)^2]$, the negative of the SQL-normalized rotation-angle variance expressed in decibels.

Both protocols achieve sensitivities beyond the SQL [Fig.~\ref{fig:squeezing}(b,c,e,f)]. Despite its approximately 3.3-fold weaker nonlinear coupling, TACT achieves a Ramsey sensitivity enhancement of $3.39^{+0.42}_{-0.38}$\,dB after just $4.6\,\mu\mathrm{s}$, compared with $2.24^{+0.40}_{-0.38}$\,dB after $4.0\,\mu\mathrm{s}$ for SDR [Fig.~\ref{fig:squeezing}(g)]. The TACT result agrees closely with the ideal prediction of 3.55\,dB at $\chi t\simeq0.078$.

The maximum SDR enhancement falls 1.19\,dB below the ideal prediction. We attribute much of this discrepancy to differential optical path fluctuations between the two Raman beams, which cause shot-to-shot variations in the orientation of the prepared spin distribution relative to the axis of the subsequent RF signal rotation. These fluctuations leave the Zeeman populations unchanged [Fig.~\ref{fig:dynamics}(a)] but compromise the alignment of the squeezed quadrature with the Ramsey readout, reducing the metrological gain. Fitting the measured Ramsey gains yields rms relative Raman--RF phase fluctuations of $23.9^{+2.1}_{-2.6}$ degrees [Fig.~\ref{fig:squeezing}(g)] (see Supplementary Text, Relative Raman--RF phase fluctuations). The single-beam implementation of TACT largely eliminates this source of noise.

To isolate the role of the nonlinear Hamiltonian, we numerically compare ideal OAT, SDR, and TACT dynamics at equal nonlinear coupling strengths for spins up to $J=8$, as available in the electronic ground state of Dy~\cite{Chalopin2018}. Even when optimizing the initial spin orientation for SDR within the $yz$ plane, TACT reaches optimal squeezing substantially earlier than either SDR or OAT [Fig.~\ref{fig:squeezing}(h)]. At the TACT-optimal preparation time, its squeezing advantage over both protocols grows with spin size [Fig.~\ref{fig:squeezing}(i)], highlighting the efficiency of exploiting a dynamical instability to rapidly suppress quantum fluctuations.

\subsection*{Quantum-Enhanced Sensing with Time Reversal}
Beyond the optimal squeezing time, TACT generates increasingly non-Gaussian states [Fig.~\ref{fig:dynamics}(d,e)]. As the mean spin length decreases, conventional Ramsey sensitivity deteriorates [Fig.~\ref{fig:squeezing}(g)], even as the sensitivity attainable with an optimal measurement continues to improve. For a pure state, the quantum Fisher information (QFI) for rotations about an axis $\mathbf n$ is $F_Q(\mathbf n)=4(\Delta\hat J_{\mathbf n})^2$. Its maximum over rotation axes sets the quantum Cram\'er--Rao bound (QCRB) for the optimal axis, $(\Delta\theta)^2\geq 1/F_Q^{\rm opt}$, which remains well below the SQL deep into the non-Gaussian regime~\cite{Pezze2018}.

To access the metrological information encoded in these states, we exploit the reversibility of TACT dynamics~\cite{PhysRevA.94.010102,Colombo_Time_20222}. Starting from $\ket{\psi_0}=\ket{-5/2}$, we prepare a probe state through TACT evolution $U_2(t)$, apply a signal rotation $R_{\pi/4}(\theta)$, and reverse the sign of the TACT Hamiltonian by shifting the Raman beat-note phase by $\pi$ [Fig.~\ref{fig:tact_tr}(a)]. A second pulse of equal duration ideally produces
\begin{align}
    |\psi_f(\theta)\rangle = U_2^\dagger(t)R_{\pi/4}(\theta)U_2(t)|\psi_0\rangle .
\end{align}
In the absence of the signal rotation, the reversed dynamics restore the initial state. A small signal rotation prevents perfect reversal. The return probability $P_{\rm id}(\theta)=|\langle\psi_0|\psi_f(\theta)\rangle|^2$ thus directly measures the squared overlap of the rotated and unrotated probe states. Measuring this single population reduces the readout time by approximately a factor of six compared with our Ramsey protocol (see Supplementary Text, Experimental cycle time).

Figure~\ref{fig:tact_tr}(b) shows how the measured return probability becomes more sensitive to small rotations as the preparation time increases. From maximum-likelihood fits $P(\theta)=A P_{\rm id}(\theta)$ with free parameters $A$ and $\chi t$ (see Supplementary Text, Time-reversal protocol analysis), we infer the sensitivity limit per shot set by the classical Fisher information $F_C$ of the binary measurement,
\begin{align}
    \frac{1}{F_C(\theta)}=\frac{P(\theta)[1-P(\theta)]}{[\partial_\theta P(\theta)]^2}.
\end{align}
For ideal reversal, $F_C$ approaches the QFI of the signal generator as $\theta\to 0$~\cite{PhysRevA.94.010102}. For ideal spin-$5/2$ TACT evolution from $\ket{-5/2}$, $\hat J_{\pi/4}$ maximizes the QFI throughout the evolution up to the first QFI maximum. Experimentally, imperfect return introduces finite projection noise at zero signal, shifting the optimal sensing point to a finite rotation angle [Fig.~\ref{fig:tact_tr}(c)].

From the measured return probabilities, we infer a metrological gain of $5.92^{+0.09}_{-0.21}$\,dB, within 1.1\,dB of the Heisenberg limit [Fig.~\ref{fig:tact_tr}(d)]. This gain, attained at $\chi t\simeq0.182$ after $10.5\,\mu\mathrm{s}$ of state preparation, exceeds the best TACT Ramsey gain by 2.53\,dB. Figure~\ref{fig:tact_tr}(d) compares the inferred gains with predictions from the ideal TACT Hamiltonian and the full model including residual light shifts.

The observed gain also witnesses entanglement between the electron's orbital and spin degrees of freedom. Since the signal generator is $\hat J_{\mathbf n}=\hat L_{\mathbf n}+\hat S_{\mathbf n}$, additivity of the QFI for product states and convexity under mixing imply $F_C\leq F_Q\leq 4(L^2+S^2)=17$ for separable states with $L=2$ and $S=1/2$~\cite{Pezze2018}. The corresponding maximum gain of $10\log_{10}(17/5)=5.31$\,dB lies below the lower limit of our 95\% confidence interval.%, 5.71\,dB.

The preparation time required to reach high sensitivity becomes particularly favorable for TACT in larger spins. Figure~\ref{fig:tact_tr}(e) compares the times required to reach the global minimum of the QCRB within the time window considered under ideal OAT, SDR, and TACT dynamics. Starting from an equatorial coherent spin state, OAT generates Greenberger--Horne--Zeilinger (GHZ) states at $\chi t=\pi/2$, independent of $J$~\cite{Kitagawa1993,PhysRevLett.132.113402}. For TACT starting from $\ket{+J}$, the optimal preparation time decreases with $J$, consistent with the large-spin scaling $\chi t_{\rm opt}\sim\log(J)/J$~\cite{Kajtoch2015}. The SDR preparation times also decrease over the range shown but remain longer than for TACT.

At the TACT-optimal preparation times [Fig.~\ref{fig:tact_tr}(f)], SDR yields comparable sensitivities than OAT while TACT achieves even greater metrological gain. For $J=1$ and $J=3/2$, a single TACT pulse generates GHZ states that saturate the HL (see Supplementary Text, Metrological comparison across spin sizes). For larger spins, TACT retains its advantage at fixed preparation time. Together with our spin-$5/2$ measurements, these results show how the same nonlinear interaction can rapidly prepare probes with near-Heisenberg-limited sensitivity and, when reversed, make that sensitivity accessible through a single population measurement.

\subsection*{Accelerating quantum-enhanced sensing with interacting qudits}
Building on the experimentally demonstrated nonlinear control of individual qudits, we theoretically investigate how combining intra-ion and inter-ion interactions can accelerate the preparation of metrologically useful many-body states. Previous studies have demonstrated the benefits of combining internal and collective spin squeezing~\cite{Norris2012,Kurucz2010,Zhang2025}. Trapped ions offer the additional flexibility of independently controlling both processes using the same optical fields.

When the Raman beat note is tuned near the center-of-mass (CM) vibrational frequency, the spatial gradient of the oscillating ac Stark shift generates a spin-dependent optical force. Virtual excitation of the shared vibrational mode by this force mediates interactions between ions~\cite{RevModPhys.93.025001} [Fig.~\ref{fig:multiqudit}(a)]. Following adiabatic elimination of the phonons, the resulting phonon-mediated Stark interaction takes the form (see Supplementary Text, Phonon-mediated Stark interactions)
\begin{equation}\label{eqn:ph-m-stark}
\hat H_{\mathrm{Stark}}^{\mathrm{ph-m}}=\hbar\lambda\left(\hat J_z+r\hat Q_z+dN\right)^2,
\end{equation}
where $\hat J_z=\sum_i\hat j_z^{(i)}$ and $\hat Q_z=\sum_i(\hat j_z^{(i)})^2$ denote the collective magnetization and quadrupole moment, respectively. Here, $\lambda$ sets the interaction strength, while $r$ and $d$ characterize the tensor and scalar contributions to the optical force relative to the vector contribution. In addition to conventional one-axis twisting (OAT), $\hat H_{\mathrm{OAT}}^{\mathrm{ph-m}}=\hbar\lambda\hat J_z^2$, the tensor polarizability generates interactions coupling the collective magnetization and quadrupole moment, $\hat J_z\hat Q_z$, as well as quadrupole--quadrupole interactions, $\hat Q_z^2$. The Raman beams also produce static single-ion ac Stark shifts, described by $\hat H^{(0)}$, which include both linear and nonlinear spin terms.

We first consider two spin-$5/2$ ions initially polarized along $x$ and calculate the quantum Cram\'er--Rao bound (QCRB) for collective rotations about an optimized spin axis [Fig.~\ref{fig:multiqudit}(b)]. For $N$ independent spin-$J$ particles, arbitrary intra-ion control allows the QFI to reach $4NJ^2$, corresponding to the single-particle Heisenberg limit for each ion. Surpassing this ion-separable bound certifies metrologically useful entanglement between ions.

The native light shifts enable a rapid enhancement of metrological sensitivity by exploiting intra-ion nonlinearities that are free from Lamb--Dicke suppression. Within just $20\,\mu\mathrm{s}$, the combined dynamics approach the ion-separable bound of $7$~dB below the SQL, while conventional OAT provides negligible enhancement on this timescale [Fig.~\ref{fig:multiqudit}(b), inset]. Conventional OAT requires approximately $1.3$~ms to first reach this bound. The combined intra- and inter-ion dynamics subsequently surpass the bound after approximately $0.8$~ms, compared with $1$~ms for phonon-mediated Stark interactions alone, and outperform conventional OAT over extended intervals of the evolution [Fig.~\ref{fig:multiqudit}(b)].

Remarkably, the additional tensor interactions preserve access to the many-body Heisenberg limit. For an experimentally accessible optical polarization yielding equal vector and tensor coupling strengths ($r=1$), the phonon-mediated evolution at $\lambda t=\pi/2$ is equivalent to conventional OAT up to single-ion operations. With the native light shifts compensated, this evolution directly generates a Greenberger--Horne--Zeilinger (GHZ) state for even $N$. For odd $N$, an additional single-ion quadratic phase $e^{i\pi\hat Q_z/2}$ recovers a GHZ state up to a collective rotation (see Supplementary Text, Exact GHZ preparation with tensor interactions). The resulting states saturate the Heisenberg limit, $F_Q=4N^2J^2$, for arbitrary ion number [Fig.~\ref{fig:multiqudit}(c)].

The native light shifts substantially reduce the time required to surpass the ion-separable bound, with the largest reduction predicted for the largest ion number considered [Fig.~\ref{fig:multiqudit}(d)]. Since $\hat H^{(0)}$ commutes with $\hat H_{\mathrm{Stark}}^{\mathrm{ph-m}}$, the intra-ion evolution can equivalently be applied after the entangling dynamics. It therefore modifies the sensitivity of the resulting many-body state to collective rotations while preserving the entanglement between ions.

The tensor contributions to the phonon-mediated interaction, however, can accelerate entanglement generation itself. We quantify this effect through the second-order R\'enyi entropy of a single ion, $S_2=-\ln\mathrm{Tr}(\rho_i^2)$ [Fig.~\ref{fig:multiqudit}(e)]. At short times, entanglement growth is governed by fluctuations of the local operator $\hat j_z+r\hat j_z^2$ that couples each ion to the common vibrational mode~\cite{YangEntanglement2018}. For initially $x$-polarized spin-$5/2$ ions, the tensor contribution enhances the initial quadratic growth coefficient of $S_2$ by a factor of $(1+2r^2)^2$ relative to conventional OAT at fixed $\lambda$, yielding a ninefold enhancement at $r=1$ (see Supplementary Text, Single-ion purity and intermediate rotations).

Finally, intra-ion control can further accelerate entanglement generation by introducing a rotation between the local nonlinear evolution and the phonon-mediated interaction. This rotation converts fluctuations generated by the intra-ion dynamics into enhanced fluctuations of the operator coupling the ions to the vibrational mode. For an appropriate rotation angle, this protocol simultaneously accelerates entanglement growth [Fig.~\ref{fig:multiqudit}(e)] and reduces the interaction time required to surpass the ion-separable bound.

\subsection*{Conclusion}
We demonstrated programmable nonlinear spin dynamics in a single trapped-ion qudit, realizing two-axis counter-twisting directly through stimulated Raman transitions. By avoiding the Lamb--Dicke suppression associated with phonon-mediated interactions, we generated metrologically useful states on microsecond timescales. Reversing the nonlinear evolution made the sensitivity of non-Gaussian states accessible through a single population measurement. From the measured return probabilities, we inferred a rotation sensitivity within 1.1\,dB of the Heisenberg limit after $10.5\,\mu\mathrm{s}$ of state preparation. This sensitivity witnesses entanglement between the orbital and spin degrees of freedom of a single electron.

Our theoretical analysis identifies two complementary advantages of multilevel ions for collective quantum sensing. Intra-ion nonlinearities reduce the time required to surpass the sensitivity limit of independent ions, while tensor-mediated interactions enhance the initial growth of inter-ion entanglement. An intermediate spin rotation can accelerate both processes simultaneously. The tensor interactions also preserve access to Heisenberg-limited sensitivity for arbitrary ion numbers.

Independent control of intra- and inter-ion interactions, together with the ability to switch them off during interrogation, offers a route to reducing preparation overhead in quantum-enhanced spectroscopy. Extending the transfer of collective nuclear-spin squeezing onto an optical clock transition, demonstrated in $^{171}\mathrm{Yb}$~\cite{PedrozoPenafiel2020}, to multilevel probes could enable optical clocks to harness both internal and interparticle entanglement.

While completing this work, we became aware of an independent demonstration of two-axis counter-twisting, spin squeezing, and time-reversal-based signal amplification in a single antimony nuclear spin embedded in silicon~\cite{Wilhelm2026}.

\begin{figure}
    \centering
    \includegraphics[width=\textwidth]{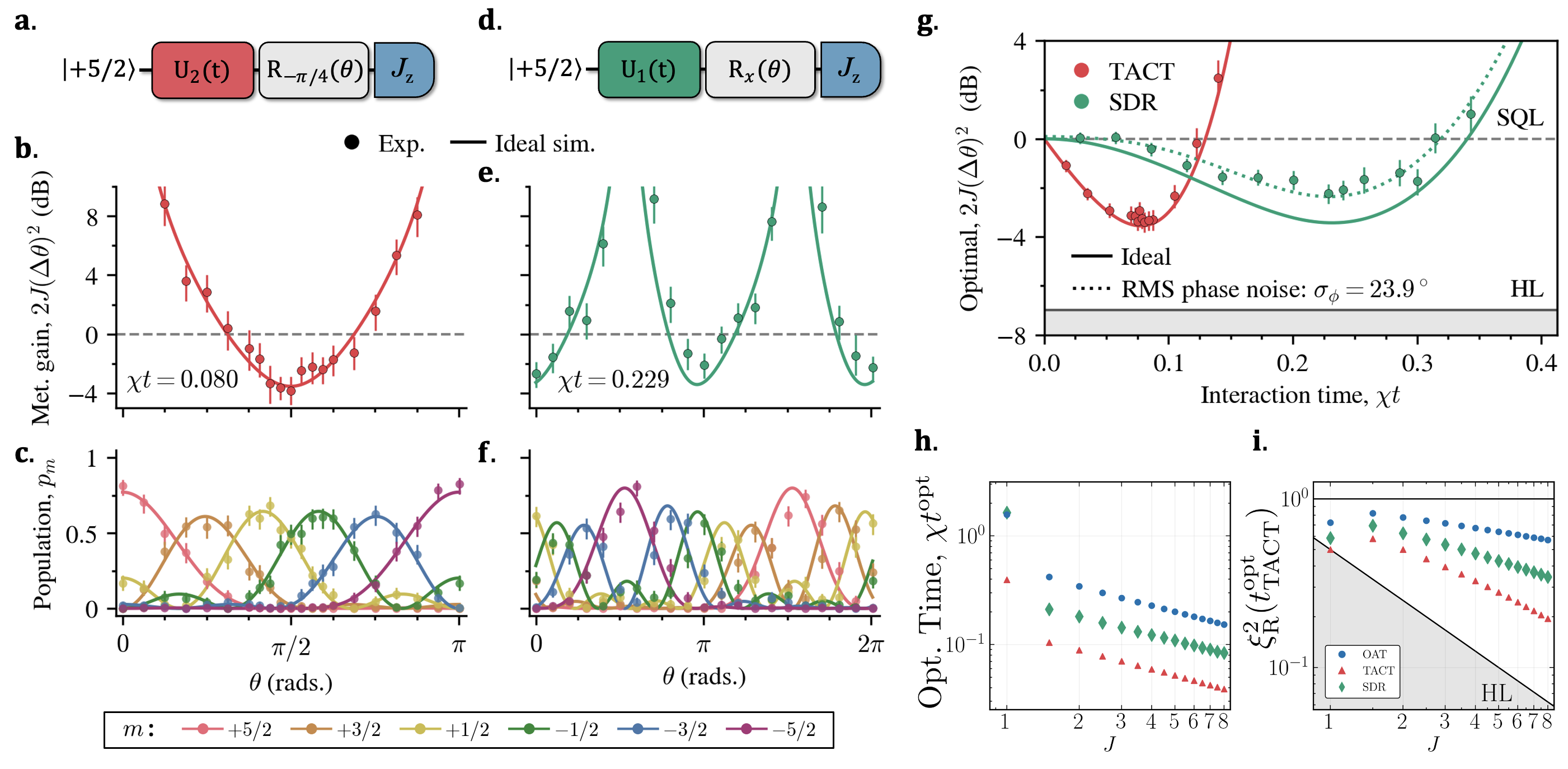}
    \caption{\textbf{Ramsey sensitivity enhancement with TACT and SDR.} (\textbf{a}) Pulse sequence used to characterize Ramsey sensitivity enhancement with TACT-generated spin-squeezed states. (\textbf{b}) Metrological gain versus signal rotation angle $\theta$ for a near-optimally squeezed TACT-generated state. (\textbf{c}) Corresponding measured qudit state populations used to extract the metrological gain in (\textbf{b}). Solid lines in (\textbf{b,c}) show the predictions of the ideal TACT model. (\textbf{d-f}) Analogous pulse sequence, metrological gain, and population measurements for SDR-generated spin-squeezed states. (\textbf{g}) Optimal observed Ramsey metrological gain for both interactions as a function of interaction time $\chi t$. Solid lines show predictions of the ideal Hamiltonian models, while the dotted line shows the SDR prediction accounting for residual Hamiltonian terms and optical phase fluctuations with a fitted rms amplitude of $\sigma_\phi = 23.9^\circ$. (\textbf{h}) Numerically determined interaction times required to attain optimal spin squeezing under OAT, SDR, and TACT evolution as a function of spin $J$.  For SDR, the initial spin and the interaction time are jointly optimized within a prescribed time window for each. (\textbf{i}) Squeezing parameters for the three interactions evaluated at the corresponding TACT-optimal squeezing times, $t_{\mathrm{TACT}}^{\mathrm{opt}}$, from (\textbf{h}).}
    \label{fig:squeezing}
\end{figure}

\begin{figure}
    \centering
    \includegraphics[width=0.98\textwidth]{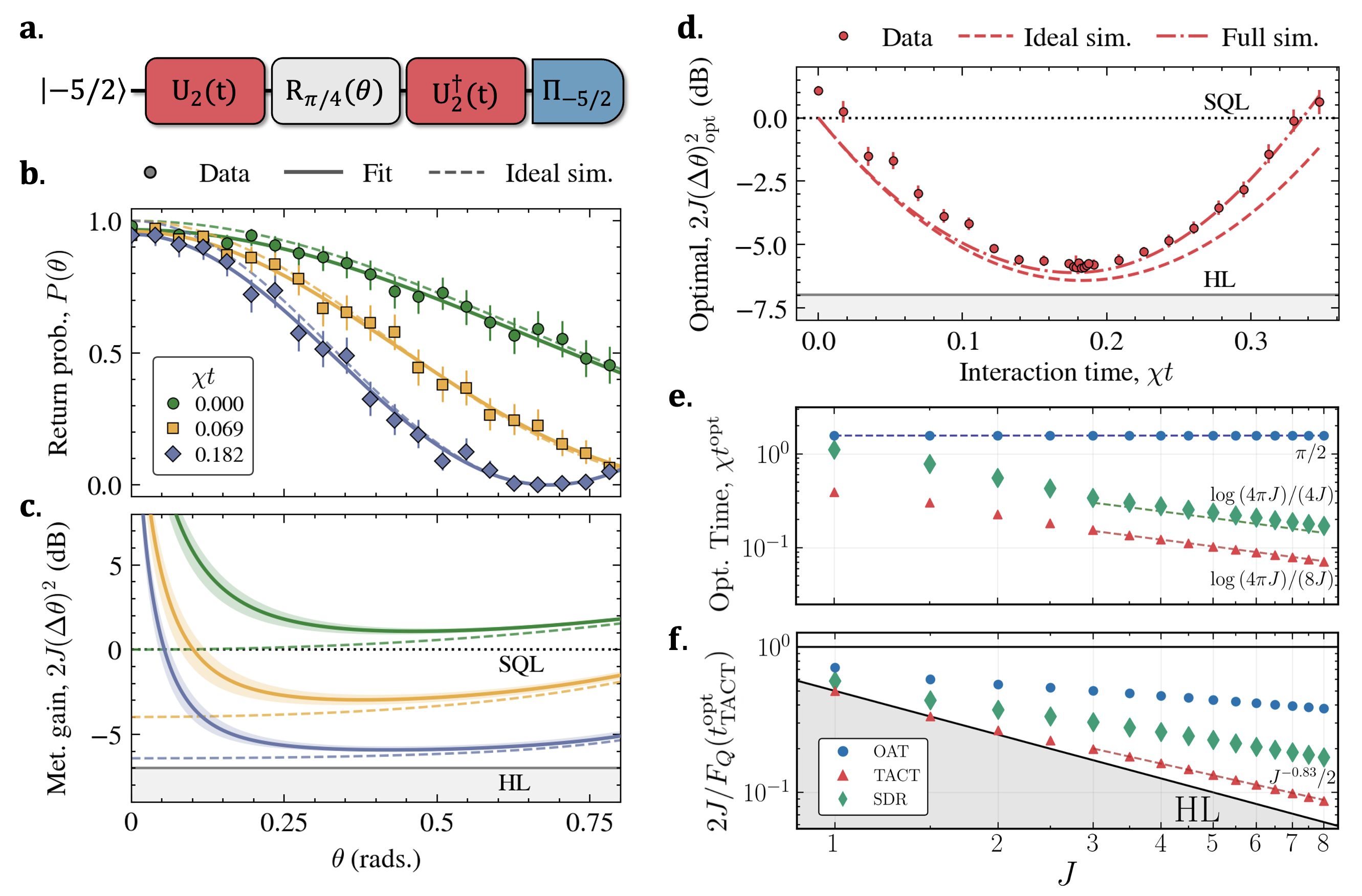}
    \caption{\textbf{Quantum-enhanced sensing with TACT time reversal.} (\textbf{a}) Time-reversal sequence. After TACT and a signal rotation $R_\phi(\theta)$, inverse TACT evolution maps the acquired signal onto the population of the initial state $\ket{-5/2}$. (\textbf{b}) Initial-state return probability versus signal rotation angle $\theta$ for three representative TACT interaction times. Solid lines show maximum-likelihood fits to the measured data, while dashed lines show predictions for ideal TACT evolution and perfect state preparation and measurement. (\textbf{c}) Corresponding metrological gains extracted from the fitted return probabilities, with shaded regions indicating 95\% confidence intervals. Dashed lines show the ideal sensitivities. (\textbf{d}) Maximum metrological gain inferred from the measured return probabilities over the probed range of $\theta$ as a function of TACT interaction time. Dashed and dash-dotted lines show the predictions of the ideal and full Hamiltonian models, respectively, with the latter incorporating residual light shifts. (\textbf{e}) Numerically determined interaction times required to attain the global minimum of the quantum Cramér--Rao bound (QCRB) within the time window considered for OAT, SDR, and TACT as a function of spin $J$. (\textbf{f}) SQL-normalized QCRBs, $2J/F_Q$, for the three interactions evaluated at the TACT-optimal preparation times from (\textbf{e}). Guides show scaling with $J$.}
    \label{fig:tact_tr}
\end{figure}

\begin{figure}
    \centering
    \includegraphics[width=0.70\textwidth]{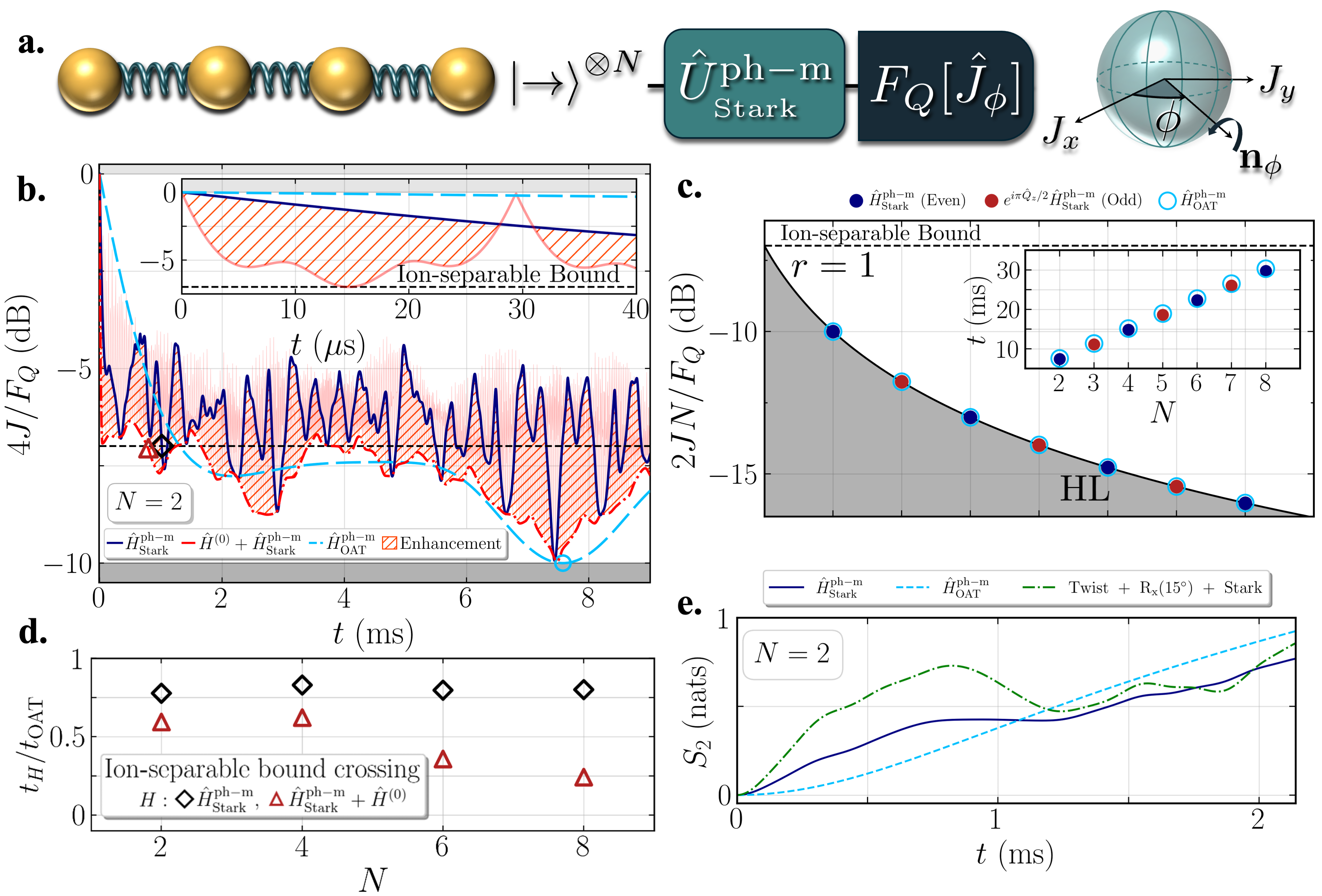}
    \caption{\textbf{Theoretical predictions for quantum-enhanced sensing with interacting qudits.} (\textbf{a}) Virtual CM phonons mediate Stark interactions between ions. The signal rotates the probe about $\mathbf{n}_\phi$. (\textbf{b}) QCRB optimized over all rotation axes and normalized to the SQL for two initially $x$-polarized spin-$5/2$ ions evolving under phonon-mediated OAT (cyan dashed), phonon-mediated Stark interactions (blue), and Stark interactions combined with native single-ion light shifts (red). Red hatching shows the additional gain from native light shifts. The inset shows early times. The dashed horizontal line denotes the ion-separable bound. (\textbf{c}) QCRB at $\lambda t=\pi/2$ for OAT (open circles) and phonon-mediated Stark interactions at $r=1$ with compensated native light shifts (filled circles). For odd $N$, an additional single-ion quadratic phase is applied (red). Both protocols saturate the Heisenberg limit (solid line). The inset shows the interaction times. (\textbf{d}) Time to surpass the ion-separable bound relative to OAT, for phonon-mediated Stark interactions alone (diamonds) and combined with native light shifts (triangles). (\textbf{e}) Single-ion second-order R\'enyi entropy for two ions evolving under OAT (cyan dashed), phonon-mediated Stark interactions (blue), and local twisting by $9\pi/40$ followed by a $15^\circ$ rotation about $x$ before the phonon-mediated evolution (green). Without the intermediate rotation, local twisting leaves the entropy unchanged. Times exclude local preparation pulses.}
    \label{fig:multiqudit}
\end{figure}

\clearpage 

\bibliography{science_draft/qudit_tact_refs}

@article{LiScrambling2023,
  author = {Li, Zeyang and Colombo, Simone and Shu, Chi and Velez, Gustavo and Pilatowsky-Cameo, Sa{\'u}l and Schmied, Roman and Choi, Soonwon and Lukin, Mikhail and Pedrozo-Pe{\~n}afiel, Edwin and Vuleti{\'c}, Vladan},
  title = {Improving metrology with quantum scrambling},
  journal = {Science},
  volume = {380},
  number = {6652},
  pages = {1381--1384},
  year = {2023},
  doi = {10.1126/science.adg9500}
}

@article{YangEntanglement2018,
  author = {Yang, I-Sheng},
  title = {The entanglement timescale},
  journal = {Phys. Rev. D},
  volume = {97},
  pages = {066008},
  year = {2018},
  doi = {10.1103/PhysRevD.97.066008}
}

@Article{Kitagawa1993,
  author  = {Kitagawa, Masahiro and Ueda, Masahito},
  title   = {Squeezed spin states},
  journal = {Physical Review A},
  year    = {1993},
  volume  = {47},
  number  = {6},
  pages   = {5138--5143},
  doi     = {10.1103/PhysRevA.47.5138},
  url     = {https://link.aps.org/doi/10.1103/PhysRevA.47.5138},
}

@Article{Franke2023,
  author  = {Franke, Johannes and
             Muleady, Sean R. and
             Kaubruegger, Raphael and
             Kranzl, Florian and
             Blatt, Rainer and
             Rey, Ana Maria and
             Joshi, Manoj K. and
             Roos, Christian F.},
  title   = {Quantum-Enhanced Sensing on Optical Transitions through Finite-Range Interactions},
  journal = {Nature},
  year    = {2023},
  volume  = {621},
  number  = {7980},
  pages   = {740--745},
  doi     = {10.1038/s41586-023-06472-z},
}

@Article{Gilmore2021,
  author  = {Gilmore, Kevin A. and
             Affolter, Matthew and
             Lewis-Swan, Robert J. and
             Barberena, Diego and
             Jordan, Elena and
             Rey, Ana Maria and
             Bollinger, John J.},
  title   = {Quantum-enhanced sensing of displacements and electric fields with two-dimensional trapped-ion crystals},
  journal = {Science},
  year    = {2021},
  volume  = {373},
  number  = {6555},
  pages   = {673--678},
  doi     = {10.1126/science.abi5226},
  url     = {https://doi.org/10.1126/science.abi5226},
}

@Article{Chaudhury2007,
  author  = {Chaudhury, Souma and
             Merkel, Seth and
             Herr, Tobias and
             Silberfarb, Andrew and
             Deutsch, Ivan H. and
             Jessen, Poul S.},
  title   = {Quantum Control of the Hyperfine Spin of a {Cs} Atom Ensemble},
  journal = {Physical Review Letters},
  year    = {2007},
  volume  = {99},
  number  = {16},
  pages   = {163002},
  doi     = {10.1103/PhysRevLett.99.163002},
  url     = {https://link.aps.org/doi/10.1103/PhysRevLett.99.163002},
}

@Article{Evrard2019,
  author  = {Evrard, Alexandre and
             Makhalov, Vasiliy and
             Chalopin, Thomas and
             Sidorenkov, Leonid A. and
             Dalibard, Jean and
             Lopes, Raphael and
             Nascimbene, Sylvain},
  title   = {Enhanced Magnetic Sensitivity with Non-Gaussian Quantum Fluctuations},
  journal = {Physical Review Letters},
  year    = {2019},
  volume  = {122},
  pages   = {173601},
  doi     = {10.1103/PhysRevLett.122.173601},
}

@Article{Kurucz2010,
  author  = {Kurucz, Z. and M{\o}lmer, K.},
  title   = {Multilevel {Holstein-Primakoff} approximation and its application to atomic spin squeezing and ensemble quantum memories},
  journal = {Physical Review A},
  year    = {2010},
  volume  = {81},
  pages   = {032314},
  doi     = {10.1103/PhysRevA.81.032314},
}

@Article{PedrozoPenafiel2020,
  author  = {Pedrozo-Pe{\~n}afiel, Edwin and
             Colombo, Simone and
             Shu, Chi and
             Adiyatullin, Albert F. and
             Li, Zeyang and
             Mendez, Enrique and
             Braverman, Boris and
             Kawasaki, Akio and
             Akamatsu, Daisuke and
             Xiao, Yanhong and
             Vuleti{\'c}, Vladan},
  title   = {Entanglement on an optical atomic-clock transition},
  journal = {Nature},
  year    = {2020},
  volume  = {588},
  pages   = {414--418},
  doi     = {10.1038/s41586-020-3006-1},
}

@Article{Colombo_Time_20222,
  author  = {Colombo, Simone and
             Pedrozo-Pe{\~n}afiel, Edwin and
             Adiyatullin, Albert F. and
             Li, Zeyang and
             Mendez, Enrique and
             Shu, Chi and
             Vuleti{\'c}, Vladan},
  title   = {Time-reversal-based quantum metrology with many-body entangled states},
  journal = {Nature Physics},
  year    = {2022},
  volume  = {18},
  number  = {8},
  pages   = {925--930},
  doi     = {10.1038/s41567-022-01653-5},
  url     = {https://doi.org/10.1038/s41567-022-01653-5},
}

@Article{Wang2017,
  author  = {Wang, Mingfeng and
             Qu, Weizhi and
             Li, Pengxiong and
             Bao, Han and
             Vuleti{\'c}, Vladan and
             Xiao, Yanhong},
  title   = {Two-axis-twisting spin squeezing by multipass quantum erasure},
  journal = {Physical Review A},
  year    = {2017},
  volume  = {96},
  number  = {1},
  pages   = {013823},
  doi     = {10.1103/PhysRevA.96.013823},
  url     = {https://link.aps.org/doi/10.1103/PhysRevA.96.013823},
}

@Article{PhysRevA.94.010102,
  author  = {Macr\`{\i}, Tommaso and Smerzi, Augusto and Pezz\`e, Luca},
  title   = {{Loschmidt} echo for quantum metrology},
  journal = {Physical Review A},
  year    = {2016},
  volume  = {94},
  number  = {1},
  pages   = {010102},
  doi     = {10.1103/PhysRevA.94.010102},
  url     = {https://link.aps.org/doi/10.1103/PhysRevA.94.010102},
}

@Article{Liu2011,
  author  = {Liu, Y. C. and Xu, Z. F. and Jin, G. R. and You, L.},
  title   = {Spin Squeezing: Transforming One-Axis Twisting into Two-Axis Twisting},
  journal = {Physical Review Letters},
  year    = {2011},
  volume  = {107},
  number  = {1},
  pages   = {013601},
  doi     = {10.1103/PhysRevLett.107.013601},
  url     = {https://link.aps.org/doi/10.1103/PhysRevLett.107.013601},
}

@Article{Kajtoch2015,
  author  = {Kajtoch, Dariusz and Witkowska, Emilia},
  title   = {Quantum dynamics generated by the two-axis countertwisting {Hamiltonian}},
  journal = {Physical Review A},
  year    = {2015},
  volume  = {92},
  number  = {1},
  pages   = {013623},
  doi     = {10.1103/PhysRevA.92.013623},
  url     = {https://link.aps.org/doi/10.1103/PhysRevA.92.013623},
}

@Article{Luo2025,
  author  = {Luo, Chengyi and
             Zhang, Haoqing and
             Chu, Anjun and
             Chitose, Maruko and
             Rey, Ana M. and
             Thompson, James K.},
  title   = {{Hamiltonian} engineering of collective {XYZ} spin models in an optical cavity},
  journal = {Nature Physics},
  year    = {2025},
  volume  = {21},
  number  = {6},
  pages   = {916--923},
  doi     = {10.1038/s41567-025-02866-0},
  url     = {https://doi.org/10.1038/s41567-025-02866-0},
}

@Article{Muessel2015,
  author  = {Muessel, W. and
             Strobel, H. and
             Linnemann, D. and
             Zibold, T. and
             Juli\'a-D\'{\i}az, B. and
             Oberthaler, M. K.},
  title   = {Twist-and-turn spin squeezing in {Bose-Einstein} condensates},
  journal = {Physical Review A},
  year    = {2015},
  volume  = {92},
  number  = {2},
  pages   = {023603},
  doi     = {10.1103/PhysRevA.92.023603},
  url     = {https://link.aps.org/doi/10.1103/PhysRevA.92.023603},
}

@Article{Miller2024,
  author  = {Miller, Calder and
             Carroll, Annette N. and
             Lin, Junyu and
             Hirzler, Henrik and
             Gao, Haoyang and
             Zhou, Hengyun and
             Lukin, Mikhail D. and
             Ye, Jun},
  title   = {Two-axis twisting using Floquet-engineered {XYZ} spin models with polar molecules},
  journal = {Nature},
  year    = {2024},
  volume  = {633},
  pages   = {332--337},
  doi     = {10.1038/s41586-024-07883-2},
  url     = {https://doi.org/10.1038/s41586-024-07883-2},
}

@Article{Marshall2025,
  author  = {Marshall, Mason C. and
             Castillo, Daniel A. Rodriguez and
             Arthur-Dworschack, Willa J. and
             Aeppli, Alexander and
             Kim, Kyungtae and
             Lee, Dahyeon and
             Warfield, William and
             Hinrichs, Joost and
             Nardelli, Nicholas V. and
             Fortier, Tara M. and
             Ye, Jun and
             Leibrandt, David R. and
             Hume, David B.},
  title   = {High-Stability Single-Ion Clock with {$5.5\times10^{-19}$} Systematic Uncertainty},
  journal = {Physical Review Letters},
  year    = {2025},
  volume  = {135},
  number  = {3},
  pages   = {033201},
  doi     = {10.1103/hb3c-dk28},
  url     = {https://link.aps.org/doi/10.1103/hb3c-dk28},
}

@Article{Fernholz2008,
  author  = {Fernholz, T. and
             Krauter, H. and
             Jensen, K. and
             Sherson, J. F. and
             S\o{}rensen, A. S. and
             Polzik, E. S.},
  title   = {Spin Squeezing of Atomic Ensembles via Nuclear-Electronic Spin Entanglement},
  journal = {Physical Review Letters},
  year    = {2008},
  volume  = {101},
  number  = {7},
  pages   = {073601},
  doi     = {10.1103/PhysRevLett.101.073601},
  url     = {https://link.aps.org/doi/10.1103/PhysRevLett.101.073601},
}

@Article{Trail2010,
  author  = {Trail, Collin M. and Jessen, Poul S. and Deutsch, Ivan H.},
  title   = {Strongly Enhanced Spin Squeezing via Quantum Control},
  journal = {Physical Review Letters},
  year    = {2010},
  volume  = {105},
  number  = {19},
  pages   = {193602},
  doi     = {10.1103/PhysRevLett.105.193602},
  url     = {https://link.aps.org/doi/10.1103/PhysRevLett.105.193602},
}

@Article{Norris2012,
  author  = {Norris, Leigh M. and Trail, Collin M. and Jessen, Poul S. and Deutsch, Ivan H.},
  title   = {Enhanced Squeezing of a Collective Spin via Control of Its Qudit Subsystems},
  journal = {Physical Review Letters},
  year    = {2012},
  volume  = {109},
  number  = {17},
  pages   = {173603},
  doi     = {10.1103/PhysRevLett.109.173603},
  url     = {https://link.aps.org/doi/10.1103/PhysRevLett.109.173603},
}

@Article{Zhang2025,
  author  = {Zhang, Youwei and
             Jin, Shenchao and
             Duan, Junlei and
             M\o{}lmer, Klaus and
             Zhang, Guiying and
             Wang, Mingfeng and
             Xiao, Yanhong},
  title   = {Cooperative Squeezing of Internal and Collective Spins in an Atomic Ensemble},
  journal = {Physical Review Letters},
  year    = {2025},
  volume  = {135},
  number  = {21},
  pages   = {213604},
  doi     = {10.1103/xkt1-y58b},
  url     = {https://link.aps.org/doi/10.1103/xkt1-y58b},
}

@Article{Meth2025,
  author  = {Meth, Michael and
             Zhang, Jinglei and
             Haase, Jan F. and
             Edmunds, Claire and
             Postler, Lukas and
             Jena, Andrew J. and
             Steiner, Alex and
             Dellantonio, Luca and
             Blatt, Rainer and
             Zoller, Peter and
             Monz, Thomas and
             Schindler, Philipp and
             Muschik, Christine and
             Ringbauer, Martin},
  title   = {Simulating two-dimensional lattice gauge theories on a qudit quantum computer},
  journal = {Nature Physics},
  year    = {2025},
  volume  = {21},
  number  = {4},
  pages   = {570--576},
  doi     = {10.1038/s41567-025-02797-w},
  url     = {http://dx.doi.org/10.1038/s41567-025-02797-w},
}

@Article{Senko2015,
  author  = {Senko, C. and Richerme, P. and Smith, J. and Lee, A. and Cohen, I. and Retzker, A. and Monroe, C.},
  title   = {Realization of a Quantum Integer-Spin Chain with Controllable Interactions},
  journal = {Physical Review X},
  year    = {2015},
  volume  = {5},
  number  = {2},
  pages   = {021026},
  doi     = {10.1103/physrevx.5.021026},
  url     = {http://dx.doi.org/10.1103/PhysRevX.5.021026},
}

@Article{Brock2025,
  author  = {Brock, Benjamin L. and
             Singh, Shraddha and
             Eickbusch, Alec and
             Sivak, Volodymyr V. and
             Ding, Andy Z. and
             Frunzio, Luigi and
             Girvin, Steven M. and
             Devoret, Michel H.},
  title   = {Quantum error correction of qudits beyond break-even},
  journal = {Nature},
  year    = {2025},
  volume  = {641},
  number  = {8063},
  pages   = {612--618},
  doi     = {10.1038/s41586-025-08899-y},
}

@Article{DeBry2026,
  author  = {DeBry, Kyle and
             Meister, Nadine and
             Valdes Martinez, Agustin and
             Bruzewicz, Colin D. and
             Shi, Xiaoyang and
             Reens, David and
             McConnell, Robert and
             Chuang, Isaac L. and
             Chiaverini, John},
  title   = {Error correction of a logical qubit encoded in a single atomic ion},
  journal = {Nature Physics},
  year    = {2026},
  volume  = {22},
  number  = {9},
  pages   = {1446--1452},
  doi     = {10.1038/s41567-026-03315-2},
  url     = {http://dx.doi.org/10.1038/s41567-026-03315-2},
}

@Article{Deutsch2010,
  author  = {Deutsch, Ivan H. and Jessen, Poul S.},
  title   = {Quantum control and measurement of atomic spins in polarization spectroscopy},
  journal = {Optics Communications},
  year    = {2010},
  volume  = {283},
  number  = {5},
  pages   = {681--694},
  doi     = {10.1016/j.optcom.2009.10.059},
  url     = {https://www.sciencedirect.com/science/article/pii/S0030401809010517},
}

@Book{Varshalovich1988,
  author    = {Varshalovich, D. A. and Moskalev, A. N. and Khersonskii, V. K.},
  title     = {Quantum Theory of Angular Momentum},
  publisher = {World Scientific},
  year      = {1988},
  address   = {Singapore},
  isbn      = {9789971501075},
  doi       = {10.1142/0270},
}

@Article{PhysRev.58.1098,
  author  = {Holstein, T. and Primakoff, H.},
  title   = {Field Dependence of the Intrinsic Domain Magnetization of a Ferromagnet},
  journal = {Physical Review},
  year    = {1940},
  volume  = {58},
  number  = {12},
  pages   = {1098--1113},
  doi     = {10.1103/PhysRev.58.1098},
  url     = {https://link.aps.org/doi/10.1103/PhysRev.58.1098},
}

@Article{PhysRevLett.132.113402,
  author  = {Zhang, Xuanchen and Hu, Zhiyao and Liu, Yong-Chun},
  title   = {Fast Generation of {GHZ}-like States Using Collective-Spin $\mathrm{XYZ}$ Model},
  journal = {Physical Review Letters},
  year    = {2024},
  volume  = {132},
  number  = {11},
  pages   = {113402},
  doi     = {10.1103/PhysRevLett.132.113402},
  url     = {https://link.aps.org/doi/10.1103/PhysRevLett.132.113402},
}

@Article{Chalopin2018,
  author  = {Chalopin, Thomas and
             Bouazza, Chayma and
             Evrard, Alexandre and
             Makhalov, Vasiliy and
             Dreon, Davide and
             Dalibard, Jean and
             Sidorenkov, Leonid A. and
             Nascimbene, Sylvain},
  title   = {Quantum-enhanced sensing using non-classical spin states of a highly magnetic atom},
  journal = {Nature Communications},
  year    = {2018},
  volume  = {9},
  pages   = {4955},
  doi     = {10.1038/s41467-018-07433-1},
}

@Article{Lu2010,
  author  = {Lu, Mingwu and Youn, Seo Ho and Lev, Benjamin L.},
  title   = {Trapping Ultracold Dysprosium: A Highly Magnetic Gas for Dipolar Physics},
  journal = {Physical Review Letters},
  year    = {2010},
  volume  = {104},
  number  = {6},
  pages   = {063001},
  doi     = {10.1103/physrevlett.104.063001},
  url     = {http://dx.doi.org/10.1103/PhysRevLett.104.063001},
}

@Article{Pezze2018,
  author  = {Pezz{\`e}, Luca and
             Smerzi, Augusto and
             Oberthaler, Markus K. and
             Schmied, Roman and
             Treutlein, Philipp},
  title   = {Quantum metrology with nonclassical states of atomic ensembles},
  journal = {Reviews of Modern Physics},
  year    = {2018},
  volume  = {90},
  pages   = {035005},
  doi     = {10.1103/RevModPhys.90.035005},
}

@Article{Braun2018,
  author  = {Braun, Daniel and
             Adesso, Gerardo and
             Benatti, Fabio and
             Floreanini, Roberto and
             Marzolino, Ugo and
             Mitchell, Morgan W. and
             Pirandola, Stefano},
  title   = {Quantum-enhanced measurements without entanglement},
  journal = {Reviews of Modern Physics},
  year    = {2018},
  volume  = {90},
  pages   = {035006},
  doi     = {10.1103/RevModPhys.90.035006},
}

@Article{RevModPhys.93.025001,
  author  = {Monroe, C. and
             Campbell, W. C. and
             Duan, L.-M. and
             Gong, Z.-X. and
             Gorshkov, A. V. and
             Hess, P. W. and
             Islam, R. and
             Kim, K. and
             Linke, N. M. and
             Pagano, G. and
             Richerme, P. and
             Senko, C. and
             Yao, N. Y.},
  title   = {Programmable quantum simulations of spin systems with trapped ions},
  journal = {Reviews of Modern Physics},
  year    = {2021},
  volume  = {93},
  number  = {2},
  pages   = {025001},
  doi     = {10.1103/RevModPhys.93.025001},
  url     = {https://link.aps.org/doi/10.1103/RevModPhys.93.025001},
}

@Article{James_2007,
  author  = {James, D. F. and Jerke, J.},
  title   = {Effective {Hamiltonian} theory and its applications in quantum information},
  journal = {Canadian Journal of Physics},
  year    = {2007},
  volume  = {85},
  number  = {6},
  pages   = {625--632},
  doi     = {10.1139/p07-060},
  url     = {http://dx.doi.org/10.1139/P07-060},
}

@misc{Sotirova2024,
  author = {Sotirova, A. S. and
            Leppard, J. D. and
            Vazquez-Brennan, A. and
            Decoppet, S. M. and
            Pokorny, F. and
            Malinowski, M. and
            Ballance, C. J.},
  title  = {{High-fidelity heralded quantum state preparation and measurement}},
  year   = {2024},
  note   = {arXiv:2409.05805},
}

@Article{Shimasaki2019,
  author  = {Shimasaki, T. and Edwards, E. R. and DeMille, D.},
  title   = {Injection-locking of a fiber-pigtailed high-power laser to an external cavity diode laser via a fiber optic circulator},
  journal = {Review of Scientific Instruments},
  year    = {2019},
  volume  = {90},
  number  = {5},
  pages   = {056102},
}

@Article{JamesD.F.V.1998Qdoc,
  author  = {James, D. F. V.},
  title   = {Quantum dynamics of cold trapped ions with application to quantum computation},
  journal = {Applied Physics B},
  year    = {1998},
  volume  = {66},
  number  = {2},
  pages   = {181--190},
}

@Article{Zhang2026,
  author  = {Zhang, Bao-lin and
             Ma, Zi-xiao and
             Huang, Yao and
             Han, Hui-li and
             Hu, Ru-ming and
             Wang, Yu-zhuo and
             Zhang, Hua-qing and
             Tang, Li-yan and
             Shi, Ting-yun and
             Guan, Hua and
             Gao, Ke-lin},
  title   = {Liquid-Nitrogen-Cooled {$^{40}$Ca$^{+}$} Ion Optical Clock with a Systematic Uncertainty of {$4.4\times10^{-19}$}},
  journal = {Physical Review Letters},
  year    = {2026},
  volume  = {136},
  number  = {5},
  pages   = {053202},
  doi     = {10.1103/vngc-c1xv},
  url     = {http://dx.doi.org/10.1103/vngc-c1xv},
}

@Article{Arnold2026,
  author  = {Arnold, K. J. and
             Lee, M. D. K. and
             Zhao, Qi and
             Qin, Qichen and
             Zhang, Zhao and
             Jayjong, N. and
             Barrett, M. D.},
  title   = {{Lu}$^+$ optical frequency references with accuracy verified at the 19th digit},
  journal = {Nature},
  year    = {2026},
  volume  = {658},
  number  = {8134},
  pages   = {60--64},
  doi     = {10.1038/s41586-026-11072-8},
  url     = {http://dx.doi.org/10.1038/s41586-026-11072-8},
}

@Article{Wang2021,
  author  = {Wang, Pengfei and
             Luan, Chun-Yang and
             Qiao, Mu and
             Um, Mark and
             Zhang, Junhua and
             Wang, Ye and
             Yuan, Xiao and
             Gu, Mile and
             Zhang, Jingning and
             Kim, Kihwan},
  title   = {Single ion qubit with estimated coherence time exceeding one hour},
  journal = {Nature Communications},
  year    = {2021},
  volume  = {12},
  number  = {1},
  pages   = {233},
  doi     = {10.1038/s41467-020-20330-w},
  url     = {http://dx.doi.org/10.1038/s41467-020-20330-w},
}

@Article{Ruster2016,
  author  = {Ruster, Thomas and
             Schmiegelow, Christian and
             Kaufmann, Henning and
             Warschburger, Claudia and
             Schmidt-Kaler, Ferdinand and
             Poschinger, Ulrich},
  title   = {A long-lived {Zeeman} trapped-ion qubit},
  journal = {Applied Physics B},
  year    = {2016},
  volume  = {122},
  pages   = {254},
  doi     = {10.1007/s00340-016-6527-4},
}

@article{Wineland1994,
  title = {Squeezed atomic states and projection noise in spectroscopy},
  volume = {50},
  ISSN = {1094-1622},
  url = {http://dx.doi.org/10.1103/PhysRevA.50.67},
  DOI = {10.1103/physreva.50.67},
  number = {1},
  journal = {Physical Review A},
  publisher = {American Physical Society (APS)},
  author = {Wineland,  D. J. and Bollinger,  J. J. and Itano,  W. M. and Heinzen,  D. J.},
  year = {1994},
  month = Jul,
  pages = {67–88}
}

@Article{Yang2024,
  author  = {Yang, Y. A. and Luo, W.-T. and Zhang, J.-L. and Wang, S.-Z. and Zou, Chang-Ling and Xia, T. and Lu, Z.-T.},
  title   = {Minute-scale {Schr{\"o}dinger}-cat state of spin-5/2 atoms},
  journal = {Nature Photonics},
  year    = {2025},
  volume  = {19},
  pages   = {89--94},
  doi     = {10.1038/s41566-024-01555-3},
  url     = {https://doi.org/10.1038/s41566-024-01555-3},
}

@article{Baker1984,
  author = {Baker, Steve and Cousins, Robert D.},
  title = {Clarification of the use of chi-square and likelihood functions in fits to histograms},
  journal = {Nuclear Instruments and Methods in Physics Research},
  volume = {221},
  pages = {437--442},
  year = {1984},
  doi = {10.1016/0167-5087(84)90016-4}
}

@article{Wilks1938,
  author = {Wilks, S. S.},
  title = {The Large-Sample Distribution of the Likelihood Ratio for Testing Composite Hypotheses},
  journal = {The Annals of Mathematical Statistics},
  volume = {9},
  pages = {60--62},
  year = {1938},
  doi = {10.1214/aoms/1177732360}
}

@book{Cowan1998,
  author = {Cowan, Glen},
  title = {Statistical Data Analysis},
  publisher = {Oxford University Press},
  year = {1998}
}

@article{Aitken1935,
  author = {Aitken, A. C.},
  title = {On Least Squares and Linear Combination of Observations},
  journal = {Proceedings of the Royal Society of Edinburgh},
  volume = {55},
  pages = {42--48},
  year = {1935},
  doi = {10.1017/S0370164600014346}
}

@book{Efron1993,
  author = {Efron, Bradley and Tibshirani, Robert J.},
  title = {An Introduction to the Bootstrap},
  publisher = {Chapman and Hall},
  year = {1993}
}

@article{Clopper1934,
  author = {Clopper, C. J. and Pearson, E. S.},
  title = {The Use of Confidence or Fiducial Limits Illustrated in the Case of the Binomial},
  journal = {Biometrika},
  volume = {26},
  pages = {404--413},
  year = {1934},
  doi = {10.1093/biomet/26.4.404}
}

@book{Jeffreys1961,
  author = {Jeffreys, Harold},
  title = {Theory of Probability},
  edition = {3},
  publisher = {Oxford University Press},
  year = {1961}
}

@article{Braunstein1994,
  author = {Braunstein, Samuel L. and Caves, Carlton M.},
  title = {Statistical Distance and the Geometry of Quantum States},
  journal = {Physical Review Letters},
  volume = {72},
  pages = {3439--3443},
  year = {1994},
  doi = {10.1103/PhysRevLett.72.3439}
}

@article{Agarwal1981,
  author = {Agarwal, G. S.},
  title = {Relation between atomic coherent-state representation, state multipoles, and generalized phase-space distributions},
  journal = {Physical Review A},
  volume = {24},
  pages = {2889--2896},
  year = {1981},
  doi = {10.1103/PhysRevA.24.2889}
}

@article{Dowling1994,
  author = {Dowling, J. P. and Agarwal, G. S. and Schleich, W. P.},
  title = {Wigner distribution of a general angular-momentum state: Applications to a collection of two-level atoms},
  journal = {Physical Review A},
  volume = {49},
  pages = {4101--4109},
  year = {1994},
  doi = {10.1103/PhysRevA.49.4101}
}

@book{CohenTannoudji1992,
  author = {Cohen-Tannoudji, Claude and Dupont-Roc, Jacques and Grynberg, Gilbert},
  title = {Atom-Photon Interactions: Basic Processes and Applications},
  publisher = {Wiley},
  year = {1992}
}

@article{Wineland1992,
  author = {Wineland, D. J. and Bollinger, J. J. and Itano, W. M. and Moore, F. L. and Heinzen, D. J.},
  title = {Spin squeezing and reduced quantum noise in spectroscopy},
  journal = {Physical Review A}, volume = {46}, pages = {R6797--R6800}, year = {1992},
  doi = {10.1103/PhysRevA.46.R6797}
}

@techreport{JCGM2008,
  author = {{Joint Committee for Guides in Metrology}},
  title = {Evaluation of measurement data---Supplement 1 to the Guide to the expression of uncertainty in measurement---Propagation of distributions using a Monte Carlo method},
  number = {JCGM 101:2008}, year = {2008}, institution = {JCGM}
}

@article{Davis2016,
  author = {Davis, Emily and Bentsen, Gregory and Schleier-Smith, Monika},
  title = {Approaching the Heisenberg Limit without Single-Particle Detection},
  journal = {Physical Review Letters}, volume = {116}, pages = {053601}, year = {2016},
  doi = {10.1103/PhysRevLett.116.053601}
}

@article{Nolan2017,
  author = {Nolan, Samuel P. and Szigeti, Stuart S. and Haine, Simon A.},
  title = {Optimal and Robust Quantum Metrology Using Interaction-Based Readouts},
  journal = {Physical Review Letters}, volume = {119}, pages = {193601}, year = {2017},
  doi = {10.1103/PhysRevLett.119.193601}
}

@misc{Wilhelm2026,
  author = {Wilhelm, B. and Kringh{\o}j, A. and Nurizzo, M. and Su, R. Y. and Vaartjes, A. and Holmes, D. and Van Blankenstein, M. R. and Yu, X. and Hsu, K.-S. and Jakob, A. M. and Hudson, F. E. and Itoh, K. M. and Dzurak, A. S. and Jamieson, D. N. and Morello, A.},
  title  = {{Quantum spin squeezing and signal amplification with a single spin qudit}},
  year   = {2026},
  note   = {arXiv:2612.35974},
}
\bibliographystyle{sciencemag}

%%%%%%%%%%%%%%%% ACKNOWLEDGEMENTS %%%%%%%%%%%%%%%

\section*{Acknowledgments}
\paragraph*{Funding:}
We acknowledge support from the NSF through the Q-SEnSE Quantum Leap Challenge Institute, Awards 2016244 and 2552714;  the US Army Research Office under awards W911NF-24-1-0379  
and W911NF24-1-0128; the Air Force Office of Scientific Research under award FA9550-25-1-0080; the table-top experiments for fundamental physics program sponsored by the Alfred P. Sloan Foundation, Gordon and Betty Moore Foundation, John Templeton Foundation, and Simons Foundation; and NIST. J.O. acknowledges support from the University of Oregon's Office of the Vice President for Research and Innovation.

\paragraph*{Author contributions:}
E.R.R. performed the experiments and conducted data analysis with input from J.O. E.R.R, J.C.Z.C., Y.Z., and A.M.R. contributed to underlying theory and numerics. E.R.R, J.C.Z.C., and A.M.R. wrote the manuscript with contributions and input from all authors. A.M.R. and J.O. supervised the project.

\paragraph*{Competing interests:}
D.T.C.A. is an employee of IonQ, Inc.

\paragraph*{Data, code and materials availability:}
The data supporting the figures in this article are available upon reasonable request from J.O. They will be posted on Github along with analysis code in the near future.

\paragraph{AI disclosure statement:} The authors used ChatGPT Astra 6.3 for checking consistency across the manuscript and for help with modeling and calculations. 

\subsection*{Supplementary materials}
Materials and Methods\\
Supplementary Text\\
Figs. S1 to S12\\
Tables S1 to S2\\
References \textit{(\arabic{enumiv})}\\

\newpage

%%%%%%%%%%%%%%%% START OF SUPPLEMENT %%%%%%%%%%%%%%%

% Figures, tables, equations and pages in the supplement are numbered S1, S2 etc.
\renewcommand{\thefigure}{S\arabic{figure}}
\renewcommand{\thetable}{S\arabic{table}}
\renewcommand{\theequation}{S\arabic{equation}}
\renewcommand{\thepage}{S\arabic{page}}
\setcounter{figure}{0}
\setcounter{table}{0}
\setcounter{equation}{0}
\setcounter{page}{1} % not 0 as \newpage already started a supplementary page
% References continue the numbering from the main text.

%%%%%%%%%%%%%%%% SUPPLEMENT TITLE PAGE %%%%%%%%%%%%%%%

\begin{center}
\section*{Supplementary Materials for\\ \scititle}

% Author list for the supplement
% Indicate the corresponding authors, but do NOT include institutions here
% It would be nice if the template auto-generated this, but doing so is complicated...
Evan R. Ritchie \textit{et al}.\\
\small Corresponding authors: Evan R. Ritchie, eritchi2@uoregon.edu; Jameson O'Reilly, joreilly@uoregon.edu\\

\end{center}

% Fill out the numbers for each type of supplementary material,
% and delete any lines that aren't applicable.
% These are just example numbers that don't match the rest of this template.
\subsubsection*{This PDF file includes:}
Materials and Methods\\
Supplementary Text\\
Figures S1 to S12\\
Table S1 to S2\\

\newpage

%%%%%%%%%%%%%%%% MATERIALS AND METHODS %%%%%%%%%%%%%%%

\subsection*{Materials and Methods}

\subsubsection*{Experimental Setup}
\begin{figure}
	\centering
    \includegraphics[width=0.9\textwidth]{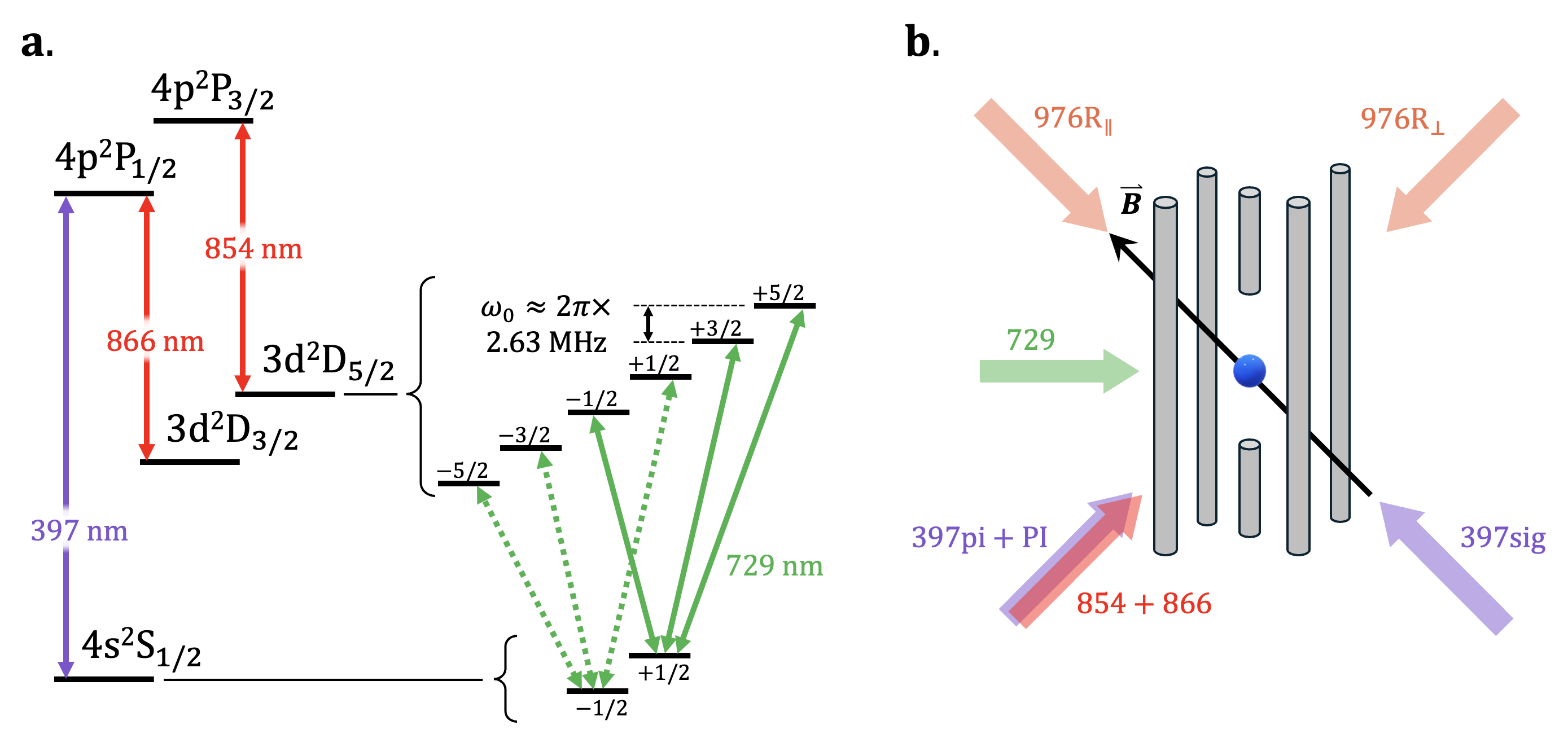}
    \caption{(\textbf{a}) $^{40}{\rm Ca}^+$ energy level diagram and (\textbf{b}) trap diagram showing beam geometry.}
    \label{fig:sm_trap}
\end{figure}

Experiments in this work were conducted using a single $^{40}\mathrm{Ca}^+$ ion trapped in a macroscopic linear RF (radio frequency) Paul trap (see Fig.~\ref{fig:sm_trap}(b)). The ion is produced using a two-step photo-ionization process with a bichromatic beam composed of 423\,nm light resonant with the $4s^2$ $^1S_0 \leftrightarrow$ $4s4p$ $^1P_1$ transition in neutral calcium and 375\,nm light which ultimately promotes the electron to the continuum. Laser cooling, optical pumping, and fluorescence detection are performed using 397\,nm light on the $4s\,^2S_{1/2}\leftrightarrow 4p\,^2P_{1/2}$ transition, and an 866\,nm beam is used to repump population that decays to the metastable ($\sim 1$\,s lifetime) $3d\,^2D_{3/2}$ state back to the ground state. Photons from the fluorescence cycle are collected over a 1\,ms detection window and used for bright and dark state discrimination, constituting a fluorescence check (FC). 

The spin-$5/2$ qudit is encoded in the metastable $3d\,^2D_{5/2}$ manifold. The Zeeman sublevel degeneracy is lifted by a $1.56$\,G bias field that defines the quantization axis and produces a neighboring-state Zeeman splitting of $\omega_0=2\pi\times2.63$ MHz. A 729\,nm laser is used to coherently shelve (deshelve) the ion into (out of) any of the six Zeeman sublevels from the $S_{1/2}$ ground manifold. The laser is locked to a high-finesse Fabry-Perot cavity with an ultralow-expansion glass spacer (Stable Laser System, 6020-4) via a Pound-Drever-Hall (PDH) locking scheme to reduce the linewidth below 5\,kHz. A free space acousto-optic modulator (AOM) is used to tune the 729\,nm light to shelve and deshelve any of the six qudit levels with a 20--30\,$\mathrm{\mu}$s laser pulse.

\subsubsection*{Qudit state preparation and readout}
Before shelving, the ion is optically pumped into the $\ket{S_{1/2},m=+1/2}$ sublevel of the ground state manifold with a 100\,$\mu s$ pulse of a $\sigma_+$-polarized 397\,nm laser beam. Then, depending on the $D_{5/2}$ sublevel being prepared, an RF magnetic field can be used to drive a $\ket{S_{1/2},m=+1/2} \rightarrow \ket{S_{1/2},m=-1/2}$ $\pi$-pulse, followed by the 729\,nm pulse which transfers population to the desired and frequency-resolved $D_{5/2}$ sublevel. Immediately after the shelving pulse, a 1\,ms fluorescence check (FC) is executed to herald state preparation upon a ``dark" outcome. If the FC returns ``bright" the experimental shot is halted and restarted, otherwise the shot proceeds with execution of a variable experiment control sequence~\cite{Sotirova2024}.

At the end of each experimental shot, after the qudit control sequence, an FC is executed to detect leakage out of the qudit subspace due to spontaneous decay or photon scattering. Shots with a ``bright" outcome are tagged for rejection in post processing. Otherwise, we proceed to deshelve and execute an FC for each qudit level from $m_J = -5/2$, in order, up to $+5/2$. The shot outcome is tagged with $m_J$ whenever the ion is ``bright" for the first time during that level's FC. If the ion remains dark during all of these FC's, then the state detection is considered inconclusive and that experimental shot is omitted from the data analysis. This occurs in less than $1\%$ of experimental shots. After detection, a 100\,$\mu$s pulse of 854\,nm light, resonant with the $3d$$^2D_{5/2}\leftrightarrow$ $4p$$^2P_{3/2}$ transition, depumps any residual population that was not pulled down by the 729 pulses. With this scheme, typical state prep and measurement (SPAM) fidelity is $\geq$ 0.99 for each $D_{5/2}$ sublevel.

\subsubsection*{976\,nm Raman System}
\begin{figure}
	\centering
    \includegraphics[width=0.9\textwidth]{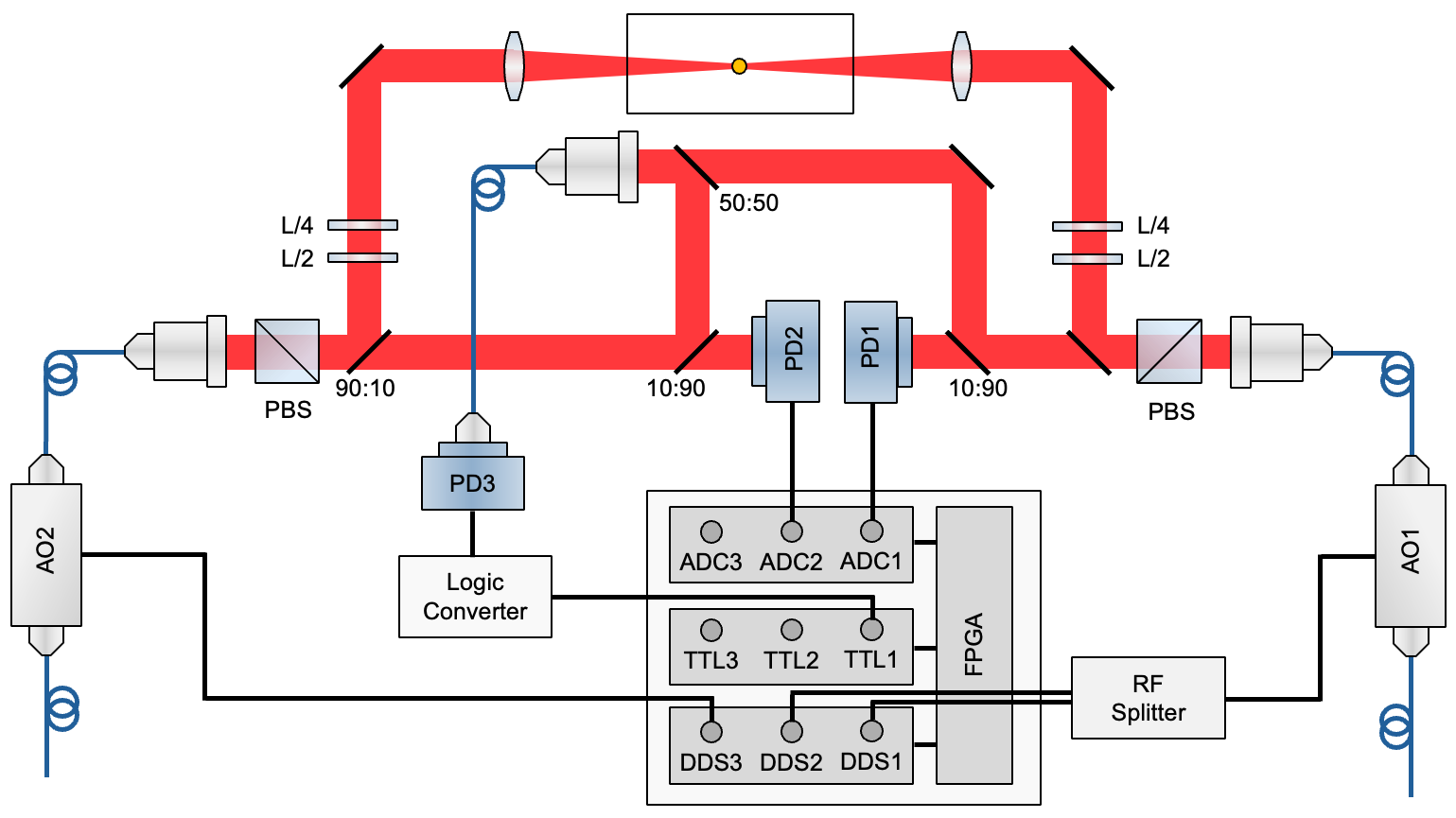}
    \caption{Raman laser optics and phase tracking and stabilization electronics.}
    \label{fig:sm_raman_setup}
\end{figure}

The 976\,nm Raman system is composed of two fiberized diodes injection locked to a free space seed laser~\cite{Shimasaki2019}. Light from each of the injected diodes is coupled into their respective fiberized AOMs (both with 80\,MHz resonance, see Fig.~\ref{fig:sm_raman_setup}), which are used to control the beams' relative detuning and phase and each intensity. Both beams are launched into free space with a beam waist diameter of approximately 25\,mm. A polarizing beamsplitter (PBS) is used to purify polarizations before the beam hits a 90:10 (R:T) beam splitter that routes a small amount of light for power and relative phase stabilization. The polarization of each beam is tuned with a pair of quarter- (QWP) and half-waveplates (HWP). Each beam is focused down to $\sim 30\,\mu{\rm m}$ at the ion. The $976R_\perp$ beam (on the right in Fig. \ref{fig:sm_raman_setup}) enters perpendicular to the quantization axis and thus supports a linear combination of $\pi$ and equal $\sigma_+/\sigma_-$ polarization. The $976R_\parallel$ beam enters parallel to the quantization axis and supports a linear combination of $\sigma_+$ and $\sigma_-$ polarization light.

Approximately 10\% of each beam is used for intensity and phase stabilization. As shown in Fig \ref{fig:sm_raman_setup}, each beam passes through an additional beam splitter (10:90). The transmitted portion is measured on a photo-detector and used to servo beam power by feeding back on the RF amplitude that drives the AOM. 

For applications that utilize a two-beam Raman drive (like the SDR and motional sideband drives) the remaining light from each beam is used to form an interferometer to track the phase of the optical beatnote. A 50:50 beam splitter combines light from both beams before they are coupled into a single-mode fiber. A third photodetector is used to measure the oscillating intensity of the optical beatnote signal. The analog voltage signal is converted into a digital logic pulse (3.3 V) using a logic converter. The logic signal is passed to a TTL channel on the experimental control crate which is used to timestamp when the optical beatnote phase crosses zero at the beginning of each experimental shot. This allows us to define a deterministic phase offset between the optical beatnote and any other control fields.

\subsection*{Supplementary Text}

\subsubsection*{Derivation of accessible effective intra-$D_{5/2}$ Hamiltonians}
We derive the effective Raman interactions within the $D_{5/2}$ manifold by applying second-order perturbation theory to the electric dipole interaction $\hat{V}(\mathbf{r},t)=-\hat{\mathbf{d}}\cdot\mathbf{E}(\mathbf{r},t)$~\cite{CohenTannoudji1992}. We consider an optical field composed of multiple frequency tones,
\begin{align}
    \mathbf{E}(\mathbf{r},t)
    = \sum_b \left[
        \mathbf{E}_b e^{i(\mathbf{k}_b\cdot\mathbf{r}-\omega_b t+\phi_b)}
        + \mathrm{c.c.}
    \right],
    \label{eq:raman_electric_field}
\end{align}
where $\mathbf{E}_b$, $\mathbf{k}_b$, $\omega_b$, and $\phi_b$ denote the complex electric field amplitude, wavevector, frequency, and optical phase of tone $b$, respectively. All tones are assumed to be far detuned from the nearest electric dipole transition, which in our experiment is the $D_{5/2}\leftrightarrow P_{3/2}$ transition at 854 nm. We take $\Delta=\omega_b-\omega_{PD}$ to be the common optical detuning, neglecting differences in detuning between the optical tones and individual Zeeman transitions.

After applying the optical rotating-wave approximation and adiabatically eliminating the excited $P_{3/2}$ manifold, the effective Hamiltonian within the $D_{5/2}$ manifold is
\begin{align}
    \hat{H}_D
    = \hbar\omega_0\hat{J}_z
    + \frac{1}{\hbar\Delta}
    \sum_{b,b'}
    \hat{\mathcal{D}}_{b'b}
    e^{i\omega_{b'b}t-i\Phi_{b'b}(\mathbf{r})},
    \label{eq:effective_raman_hamiltonian}
\end{align}
where
\begin{align}
    \hat{\mathcal{D}}_{b'b}
    &= \hat{P}_D
    (\hat{\mathbf{d}}\cdot\mathbf{E}_{b'}^*)
    \hat{P}_P
    (\hat{\mathbf{d}}\cdot\mathbf{E}_b)
    \hat{P}_D, \\
    \omega_{b'b} &= \omega_{b'}-\omega_b, \\
    \Phi_{b'b}(\mathbf{r})
    &= (\mathbf{k}_{b'}-\mathbf{k}_b)\cdot\mathbf{r}
    + \phi_{b'}-\phi_b.
\end{align}
Here $\hat{P}_D$ and $\hat{P}_P$ project onto the lower and excited manifolds, respectively, and the spin operators are dimensionless. The terms with $b=b'$ describe the light shifts induced by the individual optical tones, while those with $b\neq b'$ describe interference between tones and include stimulated Raman transitions.

Since the electric dipole operator is a rank-one spherical tensor, the product of two dipole operators can be decomposed into irreducible tensors of ranks $K=0,1,2$. Applying the Wigner--Eckart theorem~\cite{Varshalovich1988}, we express the effective coupling operator as
\begin{align}
    \hat{\mathcal{D}}_{b'b}
    = \sum_{K=0}^{2}\sum_{Q=-K}^{K}
    (-1)^{K+Q}\alpha_K
    T_{-Q}^{(K)}(\mathbf{E}_{b'}^*,\mathbf{E}_b)
    T_Q^{(K)}(\hat{\mathbf{J}}),
    \label{eq:raman_tensor_decomposition}
\end{align}
where $T_Q^{(K)}$ denotes the $Q$th component of a rank-$K$ spherical tensor. The scalar, vector, and tensor polarizabilities $\alpha_K$ depend on the angular momenta $J$ and $J'$ of the lower and excited manifolds, respectively, and are given by
\begin{align}
    \alpha_K
    = \frac{(-1)^{J+J'+K}\sqrt{2K+1}}
    {\langle J\Vert T^{(K)}(\hat{\mathbf{J}})\Vert J\rangle}
    \begin{Bmatrix}
        1 & 1 & K \\
        J & J & J'
    \end{Bmatrix}
    |\langle J'\Vert\hat{\mathbf{d}}\Vert J\rangle|^2,
    \label{eq:raman_polarizabilities}
\end{align}
where the quantity in braces is a Wigner-$6j$ symbol. The resulting polarizabilities for the three dipole-allowed angular momentum configurations are summarized in Table~\ref{tab:polarizabilities}. For the $D_{5/2}\leftrightarrow P_{3/2}$ transition, $J=5/2$ and $J'=3/2$, yielding
\begin{align}
    \alpha_1 = \frac{|d|^2}{15}
    = -4\alpha_2 = \frac{7}{2}\alpha_0,
    \label{eq:calcium_polarizabilities}
\end{align}
where $|d|^2=|\langle J'\Vert\hat{\mathbf{d}}\Vert J\rangle|^2$.

The rank-zero spin tensor is proportional to the identity, the rank-one tensors are linear in the spin operators, and the rank-two tensors are quadratic in the spin operators. Consequently, the effective Raman interaction is restricted to Hamiltonians of the form
\begin{align}
    \frac{\hat{H}_{\mathrm{eff}}}{\hbar}
    = \delta_0\hat{I}
    + \sum_\alpha \Omega_\alpha\hat{J}_\alpha
    + \frac{1}{2}\sum_{\alpha,\beta}
    \chi_{\alpha\beta}\{\hat{J}_\alpha,\hat{J}_\beta\},
    \label{eq:general_qudit_hamiltonian}
\end{align}
where $\alpha,\beta\in\{x,y,z\}$. The accessible coefficients are determined by the frequencies, polarizations, intensities, and relative phases of the optical tones.

\noindent\textbf{Resonance conditions: }To identify the resonant contributions to Eq.~\eqref{eq:effective_raman_hamiltonian}, we transform into the interaction picture with respect to the Zeeman Hamiltonian $\hat{H}_0=\hbar\omega_0\hat{J}_z$. The spherical tensor components satisfy
\begin{align}
    [\hat{J}_z,T_Q^{(K)}(\hat{\mathbf{J}})]
    = Q T_Q^{(K)}(\hat{\mathbf{J}}),
\end{align}
and therefore acquire a phase $e^{iQ\omega_0t}$ in the rotating frame. Substituting Eq.~\eqref{eq:raman_tensor_decomposition} into Eq.~\eqref{eq:effective_raman_hamiltonian}, the interaction-picture Hamiltonian becomes
\begin{align}
    \frac{\hat{H}}{\hbar}
    = \frac{1}{\hbar^2\Delta}
    \sum_{b,b'}\sum_{K=0}^{2}\sum_{Q=-K}^{K}
    &(-1)^{K+Q}\alpha_K
    T_{-Q}^{(K)}(\mathbf{E}_{b'}^*,\mathbf{E}_b)
    T_Q^{(K)}(\hat{\mathbf{J}})
    \nonumber\\
    &\times e^{i(\omega_{b'b}+Q\omega_0)t-i\Phi_{b'b}(\mathbf{r})}.
    \label{eq:rotating_frame_raman_hamiltonian}
\end{align}

Each spin tensor component $T_Q^{(K)}$ couples states differing in magnetic quantum number by $\Delta m=Q$. Provided the effective coupling strengths are small compared with $\omega_0$, a second rotating-wave approximation allows us to retain only terms satisfying
\begin{align}
    \omega_{b'b}+Q\omega_0\simeq 0.
    \label{eq:raman_resonance_condition}
\end{align}
For two tones with frequency difference $\Delta\omega=\omega_i-\omega_j>0$, tuning $\Delta\omega\simeq n\omega_0$ selects the $Q=-n$ contribution from the ordered tone pair $(b',b)=(i,j)$ and the $Q=+n$ contribution from its Hermitian conjugate. Since $K\leq 2$, the available resonances correspond to $|\Delta m|=0,1,2$.

Before evaluating the corresponding coupling strengths, we specify our polarization convention. We denote the spherical components of the positive-frequency electric field amplitude $\mathbf{E}_b$ by $E_{b,q}$, such that
\begin{align}
    \hat{\mathbf{d}}\cdot\mathbf{E}_b
    = \sum_{q=-1}^{1}(-1)^q\hat{d}_q E_{b,-q},
    \qquad
    (\mathbf{E}_b^*)_q=(-1)^q E_{b,-q}^*.
\end{align}
In this convention, absorption of a photon associated with the field component $E_{b,q}$ drives a transition with $\Delta m=-q$. To connect with the physical polarization labels used in the main text, we therefore identify
\begin{align}
    E_{b,\pi}=E_{b,0},\qquad
    E_{b,\sigma_+}=E_{b,-1},\qquad
    E_{b,\sigma_-}=E_{b,+1}.
    \label{eq:spherical_polarization_convention}
\end{align}

For convenience, we also define a common coupling prefactor for the $D_{5/2}\leftrightarrow P_{3/2}$ transition,
\begin{align}
    \kappa = \frac{\alpha_1}{2\hbar^2\Delta}
    = \frac{|d|^2}{30\hbar^2\Delta},
    \label{eq:raman_coupling_prefactor}
\end{align}
which we use below to express the strengths of the different interactions.

\noindent\textbf{Diagonal light shifts and one-axis twisting: }
The $Q=0$ components of Eq.~\eqref{eq:rotating_frame_raman_hamiltonian} describe the diagonal couplings within the spin manifold. The corresponding spin tensors are
\begin{align}
    T_0^{(0)}(\hat{\mathbf{J}})
    &= -\frac{J(J+1)}{\sqrt{3}}\hat{I}, \\
    T_0^{(1)}(\hat{\mathbf{J}})
    &= -\frac{1}{\sqrt{2}}\hat{J}_z, \\
    T_0^{(2)}(\hat{\mathbf{J}})
    &= \frac{1}{\sqrt{6}}
    \left[3\hat{J}_z^2-J(J+1)\hat{I}\right].
\end{align}
The corresponding optical tensors for an ordered pair of tones are
\begin{align}
    T_0^{(0)}(\mathbf{E}_{b'}^*,\mathbf{E}_b)
    &= -\frac{1}{\sqrt{3}}
    \sum_q E_{b',q}^*E_{b,q}, \\
    T_0^{(1)}(\mathbf{E}_{b'}^*,\mathbf{E}_b)
    &= \frac{1}{\sqrt{2}}
    \left(E_{b',+1}^*E_{b,+1}-E_{b',-1}^*E_{b,-1}\right), \\
    T_0^{(2)}(\mathbf{E}_{b'}^*,\mathbf{E}_b)
    &= \frac{1}{\sqrt{6}}
    \left(2E_{b',0}^*E_{b,0}
    -E_{b',+1}^*E_{b,+1}
    -E_{b',-1}^*E_{b,-1}\right).
\end{align}

When the Raman beat notes are sufficiently far from zero compared with the effective coupling strengths, the cross-tone contributions to the diagonal Hamiltonian average to zero. The remaining contributions arise from the light shifts induced by the individual optical tones. We define the total squared field amplitude in each polarization component as
\begin{align}
    \mathcal{I}_q=\sum_b |E_{b,q}|^2,
\end{align}
which is related to the corresponding optical intensity by $I_q=2\epsilon_0c\mathcal{I}_q$ for the electric field convention in Eq.~\eqref{eq:raman_electric_field}.

Substituting the $Q=0$ tensor components into Eq.~\eqref{eq:rotating_frame_raman_hamiltonian} yields
\begin{align}
    \frac{\hat{H}^{(0)}}{\hbar}
    = \delta_0\hat{I}
    + \Omega_z\hat{J}_z
    + \chi_{zz}\hat{J}_z^2,
    \label{eq:diagonal_lightshift_hamiltonian}
\end{align}
with
\begin{align}
    \delta_0
    &= \frac{J(J+1)}{\hbar^2\Delta}
    \left[
        \frac{\alpha_0}{3}\sum_q\mathcal{I}_q
        -\frac{\alpha_2}{6}
        (2\mathcal{I}_0-\mathcal{I}_{+1}-\mathcal{I}_{-1})
    \right], \\
    \Omega_z
    &= \frac{\alpha_1}{2\hbar^2\Delta}
    (\mathcal{I}_{+1}-\mathcal{I}_{-1}), \\
    \chi_{zz}
    &= \frac{\alpha_2}{2\hbar^2\Delta}
    (2\mathcal{I}_0-\mathcal{I}_{+1}-\mathcal{I}_{-1}).
\end{align}
For the experimental transition, these coefficients simplify to
\begin{align}
    \delta_0
    &= \frac{5\kappa}{16}
    \left[10\mathcal{I}_{\pi}
    +3(\mathcal{I}_{\sigma_+}+\mathcal{I}_{\sigma_-})\right], \\
    \Omega_z
    &= \kappa
    (\mathcal{I}_{\sigma_-}-\mathcal{I}_{\sigma_+}), \\
    \chi_{zz}
    &= \frac{\kappa}{4}
    (\mathcal{I}_{\sigma_+}+\mathcal{I}_{\sigma_-}
    -2\mathcal{I}_{\pi}).
    \label{eq:diagonal_lightshift_coefficients}
\end{align}

The scalar contribution produces a common energy shift and can be neglected for dynamics confined to the spin manifold. The vector contribution modifies the effective Zeeman splitting, while the tensor contribution directly realizes the one-axis twisting (OAT) Hamiltonian~\cite{Kitagawa1993}
\begin{align}
    \frac{\hat{H}_{\mathrm{OAT}}^{(0)}}{\hbar}
    = \chi_{zz}\hat{J}_z^2.
    \label{eq:oat_hamiltonian}
\end{align}

The tensor light shift modifies the angular frequency of the neighboring-state transitions according to
\begin{align}
    \omega_{m,m-1}
    = \omega_0+\Omega_z+(2m-1)\chi_{zz}.
\end{align}
To simultaneously address all transitions with a common value of $\Delta m$ using a single Raman beat note, we cancel the tensor light shift by imposing
\begin{align}
    2I_{\pi}=I_{\sigma_+}+I_{\sigma_-}.
    \label{eq:ndls_condition}
\end{align}
We refer to this as the nulled differential light shift (NDLS) condition. A remaining vector light shift can be compensated by retuning the Raman beat note, while both vector and tensor light shifts vanish when $I_{\pi}=I_{\sigma_+}=I_{\sigma_-}$. The experimental realization and calibration of these conditions are described in the following section.

More generally, cross-tone contributions to the $Q=0$ Hamiltonian can be retained by replacing $\mathcal{I}_q$ in the above expressions with
\begin{align}
    \mathcal{I}_q(\mathbf{r},t)
    = \sum_{b,b'} E_{b',q}^*E_{b,q}
    e^{i\omega_{b'b}t-i\Phi_{b'b}(\mathbf{r})}.
    \label{eq:time_dependent_diagonal_coupling}
\end{align}
The resulting spatially and temporally varying diagonal interactions provide the basis for the phonon-mediated Stark interactions discussed later.

\noindent\textbf{Adjacent-level Raman coupling and spin-dependent rotation: }
We now consider two optical tones with frequency difference $\Delta\omega=\omega_i-\omega_j=\omega_0+\delta$, where $\delta$ is the residual Raman detuning from the bare Zeeman resonance. According to Eq.~\eqref{eq:raman_resonance_condition}, the ordered pair $(i,j)$ selects the $Q=-1$ spin tensor components. Both rank-one and rank-two tensors contribute to this resonance, allowing simultaneous linear and quadratic spin dynamics.

There are two polarization pathways contributing to the resonant coupling, with complex amplitudes
\begin{align}
    A &= E_{i,-1}^*E_{j,0}
       = E_{i,\sigma_+}^*E_{j,\pi}, \\
    B &= E_{i,0}^*E_{j,+1}
       = E_{i,\pi}^*E_{j,\sigma_-}.
    \label{eq:adjacent_raman_pathways}
\end{align}
Both pathways lower the magnetic quantum number by one through absorption from tone $j$ and stimulated emission into tone $i$. The corresponding optical tensor components are
\begin{align}
    T_{+1}^{(1)}(\mathbf{E}_i^*,\mathbf{E}_j)
    &= -\frac{A+B}{\sqrt{2}}, \\
    T_{+1}^{(2)}(\mathbf{E}_i^*,\mathbf{E}_j)
    &= -\frac{A-B}{\sqrt{2}}.
\end{align}
The associated spin tensor components are
\begin{align}
    T_{-1}^{(1)}(\hat{\mathbf{J}})
    &= -\frac{1}{2}\hat{J}_-, \\
    T_{-1}^{(2)}(\hat{\mathbf{J}})
    &= \frac{1}{2}\{\hat{J}_z,\hat{J}_-\},
\end{align}
where $\hat{J}_\pm=\hat{J}_x\pm i\hat{J}_y$. Substituting these expressions into Eq.~\eqref{eq:rotating_frame_raman_hamiltonian} gives
\begin{align}
    \frac{\hat{H}^{(1)}}{\hbar}
    = e^{i\delta t-i\Phi_{ij}}
    \left[
        \Omega^{(1)}\hat{J}_-
        +\chi^{(1)}\{\hat{J}_z,\hat{J}_-\}
    \right]
    +\mathrm{H.c.},
    \label{eq:general_adjacent_raman_hamiltonian}
\end{align}
with coupling coefficients
\begin{align}
    \Omega^{(1)}
    &= \frac{\alpha_1}{2\sqrt{2}\hbar^2\Delta}(A+B)
    = \frac{\kappa}{\sqrt{2}}(A+B), \\
    \chi^{(1)}
    &= \frac{\alpha_2}{2\sqrt{2}\hbar^2\Delta}(A-B)
    = -\frac{\kappa}{4\sqrt{2}}(A-B).
    \label{eq:adjacent_raman_couplings}
\end{align}
The linear and quadratic coupling strengths are thus determined by the sum and difference of the two polarization pathways, respectively.

The matrix element connecting neighboring spin states is
\begin{align}
    \frac{\langle m-1|\hat{H}^{(1)}|m\rangle}{\hbar}
    = e^{i\delta t-i\Phi_{ij}}
    \left[\Omega^{(1)}+(2m-1)\chi^{(1)}\right]
    \sqrt{(J+m)(J-m+1)}.
    \label{eq:adjacent_raman_matrix_element}
\end{align}
The rank-two contribution introduces an additional dependence of the coupling on the magnetic quantum number, beyond that arising from the matrix elements of the linear spin operators.

For a resonant beat note, the Hamiltonian can equivalently be written in terms of Cartesian spin operators as
\begin{align}
    \frac{\hat{H}^{(1)}}{\hbar}
    = 2|\Omega^{(1)}|\hat{J}_{\varphi_\Omega}
    +2|\chi^{(1)}|
    \{\hat{J}_{\varphi_\chi},\hat{J}_z\},
    \label{eq:adjacent_raman_cartesian}
\end{align}
where $\hat{J}_\varphi=\hat{J}_x\cos\varphi+\hat{J}_y\sin\varphi$, and
\begin{align}
    \varphi_\Omega &= \arg\Omega^{(1)}-\Phi_{ij}, \\
    \varphi_\chi &= \arg\chi^{(1)}-\Phi_{ij}.
\end{align}
Control over the complex polarization amplitudes therefore allows us to tune both the relative strengths and the relative orientations of the linear and quadratic terms.

When the two polarization pathways share a common phase up to a sign, i.e., $\operatorname{Im}(AB^*)=0$, the linear and quadratic terms act along a common transverse axis, and the ratio of their signed coupling strengths is
\begin{align}
    \frac{\chi_{\varphi z}}{\Omega_\varphi}
    = -\frac{1}{4}\frac{A-B}{A+B},
    \qquad A+B\neq 0.
    \label{eq:linear_quadratic_ratio}
\end{align}
Equal pathway amplitudes ($A=B$) yield a purely linear rotation, whereas opposite pathway amplitudes ($A=-B$) yield a purely quadratic interaction proportional to $\{\hat{J}_\varphi,\hat{J}_z\}$. The latter is equivalent to two-axis counter-twisting about a rotated pair of orthogonal axes.

In the two-beam (2B) configuration used to realize spin-dependent rotation (SDR), the propagation direction of $R_\parallel$ precludes a $\pi$-polarized component. Taking tone $i$ to be carried by $R_\perp$ and tone $j$ by $R_\parallel$, we obtain $A=0$ and $B\neq 0$. Consequently, $\Omega^{(1)}=4\chi^{(1)}$. Choosing the effective Raman phase such that the coupling is real and the rotation axis is along $x$, the resulting Hamiltonian is
\begin{align}
    \frac{\hat{H}_{\mathrm{SDR}}^{(1)}}{\hbar}
    &= \chi_{\mathrm{2B}}^{(1)}
    \left[4\hat{J}_x+\{\hat{J}_x,\hat{J}_z\}\right] \\
    &= \chi_{\mathrm{2B}}^{(1)}
    \left[
        \hat{J}_+(\hat{J}_z+J)
        +(\hat{J}_z+J)\hat{J}_-
    \right],
    \label{eq:sdr_hamiltonian}
\end{align}
where the second equality holds for $J=5/2$, and the nonlinear coupling strength is
\begin{align}
    \chi_{\mathrm{2B}}^{(1)}
    = 2|\chi^{(1)}|
    = \frac{|\kappa|}{2\sqrt{2}}|B|
    = \frac{|d|^2}{60\sqrt{2}\hbar^2|\Delta|}
    |E_{i,\pi}^*E_{j,\sigma_-}|.
    \label{eq:sdr_coupling_strength}
\end{align}

The matrix elements of this Hamiltonian are
\begin{align}
    \frac{\langle m-1|\hat{H}_{\mathrm{SDR}}^{(1)}|m\rangle}{\hbar}
    = \chi_{\mathrm{2B}}^{(1)}
    (J+m-1)\sqrt{(J+m)(J-m+1)}.
    \label{eq:sdr_matrix_elements}
\end{align}
In addition to the usual spin-ladder dependence, the coupling is weighted by a factor $J+m-1$, which vanishes for the transition between $|-J+1\rangle$ and $|-J\rangle$. For the experimental spin-$5/2$ manifold, the SDR Hamiltonian therefore isolates the $|-5/2\rangle$ state while coupling the remaining five Zeeman sublevels.

Suppressing the opposite polarization pathway ($B=0$) reverses the relative sign of the linear and quadratic terms, yielding the analogous interaction in which the $|+5/2\rangle$ state is isolated.

\noindent\textbf{Next-nearest-neighbor Raman coupling and two-axis counter-twisting: }
For a Raman beat note tuned near twice the Zeeman splitting, $\Delta\omega=\omega_i-\omega_j=2\omega_0+\delta$, the resonance condition selects the $Q=\pm2$ spin tensor components. Only the rank-two tensors possess these components, so the resonant interaction is necessarily quadratic in the spin operators.

The resonant coupling arises from a single polarization pathway involving oppositely circularly polarized components of the two optical tones. We define its complex amplitude as
\begin{align}
    C = E_{i,-1}^*E_{j,+1}
    = E_{i,\sigma_+}^*E_{j,\sigma_-}.
    \label{eq:tact_raman_pathway}
\end{align}
The relevant optical and spin tensors are
\begin{align}
    T_{+2}^{(2)}(\mathbf{E}_i^*,\mathbf{E}_j) &= -C, \\
    T_{-2}^{(2)}(\hat{\mathbf{J}}) &= \frac{1}{2}\hat{J}_-^2.
\end{align}
Substitution into Eq.~\eqref{eq:rotating_frame_raman_hamiltonian} gives
\begin{align}
    \frac{\hat{H}^{(2)}}{\hbar}
    = -\frac{\alpha_2}{2\hbar^2\Delta}
    C e^{i\delta t-i\Phi_{ij}}\hat{J}_-^2
    +\mathrm{H.c.}
    \label{eq:general_tact_raman_hamiltonian}
\end{align}
For the experimental transition, the complex coupling coefficient is $\kappa C/4$. Defining the nonlinear coupling strength and effective Raman phase as
\begin{align}
    \chi^{(2)}
    &= \frac{|\kappa|}{4}|C|
    = \frac{|d|^2}{120\hbar^2|\Delta|}
    |E_{i,\sigma_+}^*E_{j,\sigma_-}|, \\
    \varphi &= \arg(\kappa C)-\Phi_{ij},
    \label{eq:tact_coupling_strength}
\end{align}
we recover, for a resonant beat note, the two-axis counter-twisting (TACT) Hamiltonian~\cite{Kitagawa1993}
\begin{align}
    \frac{\hat{H}_{\mathrm{TACT}}^{(2)}(\varphi)}{\hbar}
    = \chi^{(2)}
    \left(
        \hat{J}_-^2 e^{i\varphi}
        +\hat{J}_+^2 e^{-i\varphi}
    \right).
    \label{eq:tact_hamiltonian}
\end{align}

Expressing the ladder operators in terms of Cartesian spin operators yields
\begin{align}
    \frac{\hat{H}_{\mathrm{TACT}}^{(2)}(\varphi)}{\hbar}
    = 2\chi^{(2)}
    \left[
        (\hat{J}_x^2-\hat{J}_y^2)\cos\varphi
        +\{\hat{J}_x,\hat{J}_y\}\sin\varphi
    \right].
    \label{eq:tact_cartesian_hamiltonian}
\end{align}
Equivalently, the Hamiltonian can be written in its principal-axis frame as
\begin{align}
    \frac{\hat{H}_{\mathrm{TACT}}^{(2)}(\varphi)}{\hbar}
    = 2\chi^{(2)}
    \left(
        \hat{J}_{\varphi/2}^2
        -\hat{J}_{\varphi/2+\pi/2}^2
    \right).
    \label{eq:tact_principal_axes}
\end{align}
The effective Raman phase therefore controls the orientation of the twisting axes, which rotate by half the change in $\varphi$. In particular, a phase shift $\varphi\rightarrow\varphi+\pi$ exchanges the two twisting axes and reverses the sign of the Hamiltonian.

The coupling matrix elements between states differing by two units of angular momentum are
\begin{align}
    \frac{\langle m-2|\hat{H}_{\mathrm{TACT}}^{(2)}|m\rangle}{\hbar}
    = \chi^{(2)}e^{i\varphi}
    \sqrt{
        (J+m)(J-m+1)
        (J+m-1)(J-m+2)
    }.
    \label{eq:tact_matrix_elements}
\end{align}
Unlike the adjacent-level resonance, no resonant linear interaction is present, irrespective of the polarization composition of the optical tones.

Both the single-beam (1B) and two-beam (2B) NDLS configurations support this interaction. For the 1B configuration, both frequency tones propagate perpendicular to the quantization axis and share a common polarization. The NDLS condition can then be satisfied by choosing equal intensities in the three polarization components. For linear polarization, this corresponds to an angle $\theta_p=\arccos(1/\sqrt{3})$ between the electric field polarization and the quantization axis. Writing $\mathbf{E}_b=\mathcal{E}_b\boldsymbol{\epsilon}$, where $\boldsymbol{\epsilon}$ is a common normalized polarization vector, gives
\begin{align}
    \chi_{\mathrm{1B}}^{(2)}
    &= \frac{|\kappa|}{12}|\mathcal{E}_i\mathcal{E}_j|
    = \frac{|d|^2}{360\hbar^2|\Delta|}
    |\mathcal{E}_i\mathcal{E}_j|.
    \label{eq:tact_1b_coupling_strength}
\end{align}
Since the two tones share a common optical path, differential optical path fluctuations are strongly suppressed in this configuration.

For both the SDR and TACT interactions, the complete effective Hamiltonian consists of the resonant off-diagonal interaction together with the diagonal light shifts in Eq.~\eqref{eq:diagonal_lightshift_hamiltonian}. Under ideal NDLS conditions, the tensor light shift vanishes and any vector light shift can be absorbed into the definition of the resonance frequency. Residual light shifts arising from imperfect polarization or intensity settings are included in the Hamiltonian models used to characterize the experimental dynamics.

Together, the three resonance conditions provide access to all three independent rank-one spin operators and all five independent rank-two spin operators. These span the space of linear and quadratic spin Hamiltonians in Eq.~\eqref{eq:general_qudit_hamiltonian}, up to a scalar contribution. The extent to which their coefficients can be controlled independently depends on the available optical tones, polarizations, and beam geometries.

\subsubsection*{NDLS and Raman resonance calibration}
\label{sec:ndls_calibration}

Our realization of the SDR and TACT interactions requires the approximately uniform spacing of the Zeeman ladder. We therefore calibrate the polarization and intensity of the Raman fields to minimize the induced differential light shifts before determining the Raman beat-note frequencies used to drive the nonlinear interactions.

For the single-beam (1B) configuration, both Raman tones are carried by $R_\perp$ and share a common linear polarization. The intensities of the two circular polarization components are therefore equal, canceling the vector light shift. The tensor light shift is canceled by adjusting the polarization such that $I_\pi=I_{\sigma_+}=I_{\sigma_-}$. Experimentally, we identify this configuration by adjusting the HWP angle while monitoring the light shift of the $|+5/2\rangle\leftrightarrow|+3/2\rangle$ transition using RF spectroscopy, with only a single tone supplied to the $R_\perp$ AOM.

For the two-beam (2B) configuration, the polarization of $R_\perp$ is adjusted to contain a greater fraction of $\pi$-polarized light than required for the 1B NDLS condition. The additional circularly polarized light from $R_\parallel$ compensates this imbalance. The polarization of $R_\parallel$ is adjusted to minimize the vector light shift, as characterized by RF spectroscopy of the $|+1/2\rangle\leftrightarrow|-1/2\rangle$ transition, for which the tensor light shift does not contribute to the transition frequency.

To calibrate the relative beam powers required to cancel the net tensor light shift, we initialize the qudit in $|+5/2\rangle$ and apply an RF pulse at the bare Zeeman frequency $\omega_0$, with amplitude and duration chosen to implement a $\pi$ rotation in the absence of differential light shifts. The Raman beat note is detuned far from the intra-qudit resonances, and the power of $R_\perp$ is varied while the power of $R_\parallel$ and the polarizations of both beams are held fixed.

Figure~\ref{fig:ndls_calibration}(a) shows the resulting population transfer to $|-5/2\rangle$ as a function of the $R_\perp$ beam power. Differential light shifts inhibit coherent rotation of the entire spin manifold, such that the maximum population transfer identifies the nominal NDLS configuration. We determine the corresponding beam power $P_0$ by fitting the measured population near its maximum to
\begin{align}
    p_{-5/2}(P)=p_{\mathrm{max}}-a(P-P_0)^2,
\end{align}
where $a>0$ and only measurements with $p_{-5/2}>0.5$ are included in the fit.

Having established the NDLS configurations, we calibrate the Raman beat-note frequencies used to implement the 2B SDR and 1B TACT interactions, corresponding to the $|\Delta m|=1$ and $|\Delta m|=2$ resonances, respectively. For each interaction, we measure the qudit state populations following a Raman pulse of fixed duration while scanning the beat-note frequency across the corresponding resonance, as shown in Fig.~\ref{fig:ndls_calibration}(b,c).

The resonance centers are determined by fitting the measured $|-3/2\rangle$ populations to the empirical lineshape
\begin{align}
    p_{-3/2}(\Delta\omega)
    =b+A\,\mathrm{sinc}^2\left(
        \frac{\Delta\omega-\Delta\omega_0}{w}
    \right),
\end{align}
where $\mathrm{sinc}(x)=\sin(\pi x)/(\pi x)$, $\Delta\omega_0$ is the resonance center, $b$ is a population offset, $A$ is the resonance amplitude, and $w$ is a width parameter.

All calibration fits are performed using weighted least squares, with weights determined from the statistical uncertainties of the measured populations. The fitted power and resonance centers establish the experimental operating points used for the subsequent characterization of the nonlinear interactions.

\subsubsection*{Hamiltonian characterization from population dynamics}
\label{sec:hamiltonian_characterization}

We characterize the experimentally implemented nonlinear Hamiltonians by measuring the qudit state populations as a function of the Raman evolution time $t$. The qudit is initialized in an extremal Zeeman state $|m_0\rangle$ and evolved under the resonant Raman interaction, after which the populations of all six Zeeman sublevels are measured.

To quantify deviations from the ideal SDR and TACT interactions, we consider the effective Hamiltonians
\begin{align}
    \frac{\hat{H}_{\mathrm{SDR,full}}^{(1)}}{\hbar}
    &=\Omega_x\hat{J}_x
    +\chi_{\mathrm{2B}}^{(1)}\{\hat{J}_x,\hat{J}_z\}
    +\Omega_z\hat{J}_z
    +\chi_{zz}\hat{J}_z^2, \\
    \frac{\hat{H}_{\mathrm{TACT,full}}^{(2)}}{\hbar}
    &=\chi_{\mathrm{1B}}^{(2)}
    (\hat{J}_+^2+\hat{J}_-^2)
    +\Omega_z\hat{J}_z
    +\chi_{zz}\hat{J}_z^2,
\end{align}
where $\Omega_z$ and $\chi_{zz}$ account for residual linear and quadratic differential light shifts, respectively. The ideal SDR interaction additionally satisfies the constraint
$\Omega_x=(2J-1)\chi_{\mathrm{2B}}^{(1)}$.
We therefore characterize deviations from the ideal SDR coupling structure using
\begin{align}
    \epsilon_x
    =\frac{\Omega_x}{(2J-1)\chi_{\mathrm{2B}}^{(1)}}-1.
\end{align}
For a given set of Hamiltonian parameters $\boldsymbol{\lambda}$, the predicted state populations are
\begin{align}
    p_m(t;\boldsymbol{\lambda})
    =(1-\epsilon)
    \left|
        \langle m|
        e^{-i\hat{H}(\boldsymbol{\lambda})t/\hbar}
        |m_0\rangle
    \right|^2
    +\frac{\epsilon}{2J+1},
    \label{eq:population_dynamics_model}
\end{align}
where the phenomenological parameter $\epsilon$ accounts for an incoherent population background. This parameter is included in both the ideal and full Hamiltonian models, allowing the effects of residual coherent Hamiltonian terms to be distinguished from a uniform population background.

\noindent\textbf{Maximum-likelihood parameter estimation: }
For each evolution time $t_i$, we denote the number of successfully identified measurement outcomes in state $|m\rangle$ by $n_{i,m}$, with $N_i=\sum_m n_{i,m}$ the total number of accepted experimental shots. Experimental shots for which the qudit state cannot be identified (all FCs ``dark") are rejected from the analysis.

Assuming multinomial measurement statistics, we obtain maximum-likelihood estimates of the Hamiltonian parameters by minimizing the deviance~\cite{Baker1984,Cowan1998}
\begin{align}
    D(\boldsymbol{\lambda})
    =2\sum_{i,m}n_{i,m}\log\left[
        \frac{n_{i,m}}{N_i p_m(t_i;\boldsymbol{\lambda})}
    \right],
\end{align}
where terms with $n_{i,m}=0$ are taken to vanish. To reduce sensitivity to local minima arising from the oscillatory population dynamics, we perform bounded numerical optimization from multiple initial parameter vectors and retain the solution with the smallest deviance.

For each interaction, we first fit the ideal Hamiltonian, with the residual light-shift coefficients and $\epsilon_x$ fixed to zero, and subsequently fit the full Hamiltonian with the additional coefficients treated as free parameters. The nonlinear interaction strengths obtained from the full Hamiltonian fits are used to calibrate the dimensionless evolution times $\chi t$ in the subsequent metrological measurements.

\noindent\textbf{Parameter uncertainties: }
We characterize the statistical uncertainties of the fitted Hamiltonian coefficients using profile-likelihood confidence intervals~\cite{Wilks1938,Cowan1998}. The nominal 95\% confidence interval for a parameter $\lambda_j$ is determined from the connected region surrounding the selected optimum satisfying
\begin{align}
    \min_{\boldsymbol{\lambda}_{\setminus j}}
    D(\boldsymbol{\lambda})-D_{\min}
    \leq 3.84,
\end{align}
where all remaining parameters are reoptimized for each fixed value of $\lambda_j$.

We additionally estimate the local parameter covariance matrix from the Hessian of the deviance, $\Sigma_\lambda=2H_D^{-1}$, which is used to propagate statistical uncertainties into derived quantities~\cite{Cowan1998}. In particular, the uncertainty of the residual linear SDR coupling $\epsilon_x$ is calculated according to
\begin{align}
    \operatorname{Var}(\epsilon_x)
    &=\operatorname{Var}(\Omega_x)
    +(2J-1)^2\operatorname{Var}(\chi_{\mathrm{2B}}^{(1)})
    \nonumber\\
    &\quad-2(2J-1)
    \operatorname{Cov}(\Omega_x,\chi_{\mathrm{2B}}^{(1)}).
\end{align}
The corresponding 95\% confidence interval is obtained using the Gaussian approximation.

For the Hamiltonians considered here, the population dynamics are unchanged under simultaneous reversal of the signs of $\Omega_z$ and $\chi_{zz}$. The population measurements therefore do not independently distinguish these two sign-related solutions. The reported confidence intervals characterize the connected likelihood region associated with the selected solution.

\subsubsection*{Ramsey sensitivity enhancement characterization}
\label{sec:ramsey_characterization}
For each nonlinear evolution time $t$, we characterize the Ramsey response of the prepared qudit state by measuring the populations of all six Zeeman sublevels following the signal rotation $R_\phi(\theta)$, as illustrated in the main text. The sensitivity to the rotation angle $\theta$ is inferred from the variance and angular dependence of the measured spin projection $\hat{J}_z$.

\noindent\textbf{Spin moment estimation: }
For each sampled rotation angle $\theta_i$, the measured populations are
\begin{align}
    p_{i,m}=\frac{n_{i,m}}{N_i},
\end{align}
where $n_{i,m}$ is the number of accepted measurement outcomes associated with state $|m\rangle$ and $N_i=\sum_m n_{i,m}$. The first and second spin moments are calculated directly from the measured populations,
\begin{align}
    \langle\hat{J}_z\rangle_i
    &=\sum_{m=-J}^{J}m p_{i,m}, \\
    \langle\hat{J}_z^2\rangle_i
    &=\sum_{m=-J}^{J}m^2 p_{i,m}.
\end{align}

Since the populations are estimated from multinomial trials, the statistical uncertainties of the first and second spin moments are generally correlated. To account for these correlations, we construct the regularized population estimates (the posterior means under a multinomial Jeffreys prior~\cite{Jeffreys1961})
\begin{align}
    \widetilde{p}_{i,m}
    =\frac{n_{i,m}+1/2}{N_i+(2J+1)/2},
\end{align}
and use these to estimate the multinomial population covariance matrix,
\begin{align}
    [\Sigma_{p,i}]_{mn}
    =\frac{
        \widetilde{p}_{i,m}\delta_{mn}
        -\widetilde{p}_{i,m}\widetilde{p}_{i,n}
    }{N_i}.
\end{align}
Defining the moment vector
\begin{align}
    \mathbf{y}_i
    =\begin{pmatrix}
        \langle\hat{J}_z\rangle_i\\
        \langle\hat{J}_z^2\rangle_i
    \end{pmatrix}
    =M\mathbf{p}_i,
\end{align}
where $\mathbf{p}_i$ is the vector of measured populations and $M$ is the linear transformation from populations to spin moments,
\begin{align}
    M=
    \begin{pmatrix}
        -J & \cdots & J\\
        (-J)^2 & \cdots & J^2
    \end{pmatrix},
\end{align}
the corresponding moment covariance matrix is
\begin{align}
    \Sigma_{y,i}=M\Sigma_{p,i}M^{\mathrm{T}}.
\end{align}
The population regularization ensures that $\Sigma_{y,i}$ remains nonsingular even when some Zeeman states have zero observed population. It is used only to determine the statistical weights of the fit and does not modify the measured spin moments.

\noindent\textbf{Estimation of the Ramsey sensitivity: }
For rotations about a fixed axis perpendicular to $z$, the angular dependence of the first and second spin moments can be expressed as
\begin{align}
    \mu_1(\theta)
    &=a\cos\theta+b\sin\theta, \\
    \mu_2(\theta)
    &=c_0+c_1\cos(2\theta)+c_2\sin(2\theta).
    \label{eq:ramsey_moment_model}
\end{align}
These expressions follow from the transformation properties of the spin operators under rotations and hold for arbitrary qudit density matrices. The sensitivity estimation therefore does not require an assumed model of the nonlinear state-preparation dynamics.

We simultaneously fit the measured first and second moments using generalized least squares~\cite{Aitken1935}, minimizing
\begin{align}
    \mathcal{C}(\boldsymbol{\lambda})
    =\sum_i
    [\mathbf{y}_i-\boldsymbol{\mu}(\theta_i;\boldsymbol{\lambda})]^{\mathrm{T}}
    \Sigma_{y,i}^{-1}
    [\mathbf{y}_i-\boldsymbol{\mu}(\theta_i;\boldsymbol{\lambda})],
\end{align}
where $\boldsymbol{\lambda}=(a,b,c_0,c_1,c_2)^{\mathrm{T}}$ and
$\boldsymbol{\mu}=(\mu_1,\mu_2)^{\mathrm{T}}$.
The fitted first moment provides an analytical estimate of the Ramsey signal slope,
\begin{align}
    \partial_\theta\expval{\hat{J}_z(\theta)}
    =\frac{\partial\mu_1}{\partial\theta}
    =-a\sin\theta+b\cos\theta.
\end{align}
At each experimentally sampled rotation angle $\theta_i$, the metrological gain is calculated using the directly measured spin variance,
\begin{align}
    (\Delta\hat{J}_z(\theta_i))^2
    =\langle\hat{J}_z^2\rangle_i
    -\langle\hat{J}_z\rangle_i^2,
\end{align}
and the fitted signal slope, using standard error propagation~\cite{Wineland1992,Wineland1994},
\begin{align}
    \text{dB}\left[2J(\Delta\theta)^2_i\right]
    =10\log_{10}\left[2J
        \frac{ (\Delta\hat{J}_z(\theta_i))^2}{|\partial_\theta\expval{\hat{J}_z(\theta_i)}|^2}
    \right].
    \label{eq:ramsey_measured_gain}
\end{align}
To determine the optimal sensitivity independently of the discrete sampling of the rotation angle, we additionally construct a continuous estimate of the spin variance from the fitted moments, and locate the optimum over the scanned range, 
\begin{align}
    G^{\rm opt}_R(t) = \text{dB}\left[2J(\Delta\theta)^2_{\rm opt}\right]
    =\min_\theta10\log_{10}\left[2J
        \frac{ (\Delta\hat{J}_z(\theta))^2}{|\partial_\theta\expval{\hat{J}_z(\theta)}|^2}
    \right]
\end{align}
giving the optimal Ramsey metrological gain for each nonlinear evolution time $t$.

\noindent\textbf{Uncertainty estimation: }
We propagate the statistical uncertainties of the measured populations into the inferred metrological gain using multinomial bootstrap resampling~\cite{Efron1993}. For each bootstrap realization $r$, synthetic population counts are generated independently at each sampled rotation angle according to
\begin{align}
    \mathbf{n}_i^{(r)}
    \sim\operatorname{Multinomial}(N_i,\mathbf{p}_i).
\end{align}

The corresponding first and second spin moments are calculated and fitted using the same generalized least-squares weighting matrices determined from the original experimental data. This procedure retains the statistical correlations between the measured populations, the inferred spin moments, and the fitted Ramsey signal slope.

For each realization, we calculate both the metrological gain at the experimentally sampled rotation angles using Eq.~\eqref{eq:ramsey_measured_gain} and the gain curve obtained from the fitted moments. The latter is independently minimized over the scanned range to obtain the optimal gain and its corresponding rotation angle for each bootstrap realization. Pointwise gain estimates are retained wherever the corresponding variance is positive and the signal slope is nonzero.

The central estimates are obtained from the original experimental data, while statistical uncertainties are characterized by the $2.5$th and $97.5$th percentiles of the corresponding bootstrap distributions, yielding asymmetric 95\% confidence intervals.

\noindent\textbf{Relative Raman--RF phase fluctuations: }
The SDR interaction is implemented using the two-beam Raman configuration (2B), in which differential optical path fluctuations can introduce shot-to-shot variations in the phase of the nonlinear interaction relative to the RF signal rotation. Such fluctuations rotate the squeezing quadrature relative to the measurement basis, reducing the observed metrological enhancement.

We model these fluctuations as a quasi-static random phase offset $\varphi$ drawn from a zero-mean Gaussian distribution with standard deviation $\sigma_\varphi$. The SDR Hamiltonian for a given realization of $\varphi$ is related to the nominal Hamiltonian by
\begin{align}
    \hat{H}_{\mathrm{SDR}}^{(1)}(\varphi)
    =e^{-i\varphi\hat{J}_z}
    \hat{H}_{\mathrm{SDR}}^{(1)}(0)
    e^{i\varphi\hat{J}_z}.
\end{align}
For an initial eigenstate of $\hat{J}_z$, the ensemble-averaged probe state following the SDR interaction is therefore
\begin{align}
    \overline{\rho}(t)
    =\int_{-\infty}^{\infty}
    \frac{e^{-\varphi^2/(2\sigma_\varphi^2)}}
    {\sqrt{2\pi}\sigma_\varphi}
    e^{-i\varphi\hat{J}_z}\rho(t)
    e^{i\varphi\hat{J}_z}
    \,\mathrm{d}\varphi,
\end{align}
where $\rho(t)$ is the probe state generated by the ideal SDR interaction. In the Zeeman basis, this averaging is equivalent to
\begin{align}
    \overline{\rho}_{mn}(t)
    =\rho_{mn}(t)
    e^{-(m-n)^2\sigma_\varphi^2/2}.
    \label{eq:sdr_phase_noise}
\end{align}

This model preserves the Zeeman state populations while suppressing the coherences between different magnetic sublevels. Consequently, relative Raman--RF phase fluctuations do not affect the population dynamics used to characterize the SDR Hamiltonian but reduce the sensitivity observed in the Ramsey measurements.

We calculate the Ramsey response of $\overline{\rho}(t)$ using the full SDR Hamiltonian determined from the population dynamics measurements, including the residual light-shift coefficients and the uniform population background. For each experimentally sampled interaction time $t_i$, we determine the predicted optimal Ramsey gain $G_{\mathrm{R,sim}}^{\mathrm{opt}}(t_i;\sigma_\varphi)$ over the corresponding experimentally sampled rotation-angle interval.

The magnitude of the phase fluctuations is inferred by minimizing the squared difference between the measured and simulated optimal gains,
\begin{align}
    \mathcal{C}(\sigma_\varphi)
    =\sum_i
    \left[
        G_{\mathrm{R,sim}}^{\mathrm{opt}}(t_i;\sigma_\varphi)
        -G_{\mathrm{R,exp}}^{\mathrm{opt}}(t_i)
    \right]^2,
\end{align}
where the gains are expressed in decibels and $\sigma_\varphi$ is the sole free parameter. Figure~\ref{fig:sdr_phase_noise}(a) shows the predicted optimal Ramsey gain as a function of the dimensionless evolution time $\chi t$ for several values of $\sigma_\varphi$, together with the experimentally measured gains. Increasing phase fluctuations reduces the attainable metrological enhancement and modifies its dependence on the SDR evolution time. Fitting the phase-noise model to the experimental data yields an rms relative phase fluctuation of $\sigma_\varphi=23.9^\circ$. 

To estimate the statistical uncertainty in $\sigma_\varphi$, we independently sample the bootstrap distributions of the measured optimal gains at each interaction time and repeat the phase-noise fit for each realization. We additionally assess the contribution of the Hamiltonian calibration uncertainties by sampling the fitted Hamiltonian parameters from their joint Gaussian distribution, retaining their statistical correlations and restricting the samples to the parameter bounds used in the population dynamics fits. The distribution of inferred rms phase fluctuations obtained from the Monte Carlo uncertainty propagation~\cite{JCGM2008} is shown in Fig.~\ref{fig:sdr_phase_noise}(b). The corresponding 95\% confidence interval is propagated into the predicted optimal Ramsey gain, as indicated by the shaded region in Fig.~\ref{fig:sdr_phase_noise}(a).
The phase-noise fit is repeated using both the sampled Hamiltonian parameters and the sampled Ramsey gains to determine their combined contribution to the uncertainty. The resulting distributions are used to compute asymmetric 95\% confidence intervals.

\noindent\textbf{Experimental cycle time: }
The Ramsey protocol requires measurement of all six Zeeman state populations in each experimental realization. Each population measurement consists of a selective deshelving pulse followed by a fluorescence check, resulting in a total population-readout duration of approximately 6.1~ms. Including Doppler and EIT cooling, state preparation, coherent control, and readout, the total experimental cycle time is approximately
\begin{align}
    T_{\mathrm{cyc}}^{\mathrm{R}}
    \simeq T+9.3~\mathrm{ms},
\end{align}
where $T$ denotes an additional free-evolution interrogation interval. The corresponding sensing duty cycle is
$T/T_{\mathrm{cyc}}^{\mathrm{R}}$. The metrological gains reported here characterize the single-shot rotation-angle sensitivity and do not include the experimental cycle time or duty cycle.

\subsubsection*{Time-reversal protocol analysis}
\label{sec:tr_analysis}
For the time-reversal protocol, we measure the probability of returning to the initial state $|\psi_0\rangle=|-5/2\rangle$ following the sensing sequence illustrated in the main text. Defining the dimensionless evolution parameter $\tau=\chi^{(2)}t$, the ideal TACT evolution operator is
\begin{align}
    U_2(\tau)
    =\exp\left[-i\tau(\hat{J}_+^2+\hat{J}_-^2)\right].
\end{align}
The ideal return probability is then
\begin{align}
    P_{\mathrm{id}}(\theta;\tau)
    =\left|
        \langle\psi_0|
        U_2^\dagger(\tau)R_{\pi/4}(\theta)U_2(\tau)
        |\psi_0\rangle
    \right|^2.
\end{align}
To account phenomenologically for imperfect state preparation, readout, and time reversal, we introduce an amplitude parameter $A$ and model the experimentally measured return probability as
\begin{align}
    P(\theta;\tau,A)=A P_{\mathrm{id}}(\theta;\tau).
\end{align}

\noindent\textbf{Analytical return probability: }
For the ideal time-reversal protocol, the return probability can be evaluated analytically for $J=5/2$. The TACT Hamiltonian
\begin{align}
    \hat{H}_{(2)}^{\mathrm{TACT}}/\hbar
    =\chi^{(2)}(\hat{J}_+^2+\hat{J}_-^2)
\end{align}
couples only states differing in magnetic quantum number by $\Delta m=\pm2$. Consequently, the six-dimensional spin manifold separates into two independent three-dimensional subspaces. For the initial state $|\psi_0\rangle=|-5/2\rangle$, the dynamics are confined to the subspace spanned by $\{|-5/2\rangle,|-1/2\rangle,|+3/2\rangle\}$, in which the dimensionless interaction operator takes the form
\begin{align}
    \hat{J}_+^2+\hat{J}_-^2
    =\begin{pmatrix}
        0 & \sqrt{40} & 0\\
        \sqrt{40} & 0 & \sqrt{72}\\
        0 & \sqrt{72} & 0
    \end{pmatrix}.
\end{align}
The eigenvalues of this operator are $0$ and $\pm4\sqrt{7}$. Defining the dimensionless evolution parameter $\tau=\chi^{(2)}t$ and the quantities
\begin{align}
    q&=\cos(4\sqrt{7}\tau),\\
    r&=\sin(4\sqrt{7}\tau),
\end{align}
the state following the forward TACT evolution $\ket{\psi(\tau)} =U_2(\tau)|\psi_0\rangle$ is 
\begin{align}
    \ket{\psi(\tau)}=\frac{9+5q}{14}|-5/2\rangle
    -i\sqrt{\frac{5}{14}}r|-1/2\rangle
    +\frac{3\sqrt{5}}{14}(q-1)|+3/2\rangle.
    \label{eq:tr_evolved_state}
\end{align}
Since the reverse TACT evolution implements $U_2^\dagger(\tau)$, the ideal return probability following the signal rotation $R_{\pi/4}(\theta)$ can be expressed as
\begin{align}
    P_{\mathrm{id}}(\theta;\tau)
    &=\left|\langle\psi_0|
        U_2^\dagger(\tau)R_{\pi/4}(\theta)U_2(\tau)
        |\psi_0\rangle\right|^2\nonumber\\
    &=\left|\langle\psi(\tau)|
        R_{\pi/4}(\theta)|\psi(\tau)\rangle\right|^2.
\end{align}
Evaluating the rotation matrix elements in the Zeeman basis~\cite{Varshalovich1988} and substituting Eq.~\eqref{eq:tr_evolved_state}, the return amplitude reduces to
\begin{align}
    \langle\psi(\tau)|R_{\pi/4}(\theta)|\psi(\tau)\rangle
    =\cos(\theta/2)(1+Bx+Cx^2),
\end{align}
where $x=\sin^2(\theta/2)$ and the coefficients $B$ and $C$ depend only on the TACT evolution parameter $\tau$,
\begin{align}
    B&=\frac{1}{49}\left[
        -248+60q^2+90q
        +20\sqrt{7}qr-90\sqrt{7}r
    \right],\\
    C&=\frac{1}{49}\left[
        319-150q^2-120q
        -50\sqrt{7}qr+120\sqrt{7}r
    \right].
\end{align}
The ideal return probability is therefore
\begin{align}
    P_{\mathrm{id}}(\theta;\tau)
    =(1-x)(1+Bx+Cx^2)^2.
    \label{eq:tr_analytical_probability}
\end{align}
In the absence of TACT evolution ($\tau=0$), the coefficients reduce to $B=-2$ and $C=1$, recovering the return probability of the initial spin-coherent state,
\begin{align}
    P_{\mathrm{id}}(\theta;0)=\cos^{10}(\theta/2).
\end{align}

To evaluate the classical Fisher information, we require the derivative of the return probability with respect to the signal rotation angle. Defining $f(x)=1+Bx+Cx^2$ and noting that $\partial_\theta x=\sin(\theta)/2$, we obtain
\begin{align}
    \partial_\theta P_{\mathrm{id}}(\theta;\tau)
    =\frac{\sin\theta}{2}\left[
        2(1-x)f(x)(B+2Cx)-f^2(x)
    \right].
    \label{eq:tr_analytical_derivative}
\end{align}
Including the phenomenological amplitude parameter $A$, the measured return probability is modeled as $P(\theta;\tau,A)=A P_{\mathrm{id}}(\theta;\tau)$, with derivative $\partial_\theta P=A\partial_\theta P_{\mathrm{id}}$. These analytical expressions are used in the maximum-likelihood estimation of the return probability and the subsequent evaluation of the classical Fisher information.

\noindent\textbf{Maximum-likelihood estimation: }
For each applied signal rotation $\theta_i\in[0,0.8]$~rad, we denote the number of accepted experimental shots by $N_i$ and the number of successful measurements of the initial state by $n_i$. Assuming binomial measurement statistics, we estimate the parameters $\tau$ and $A$ by minimizing the binomial deviance~\cite{Baker1984,Cowan1998}
\begin{align}
    D(\tau,A)
    =2\sum_i\left[
        n_i\log\left(\frac{n_i}{N_iP_i}\right)
        +(N_i-n_i)\log\left(
            \frac{N_i-n_i}{N_i(1-P_i)}
        \right)
    \right],
\end{align}
where $P_i=P(\theta_i;\tau,A)$ and terms containing zero observed counts are taken to vanish.

Since the return probability depends nonmonotonically on the TACT evolution time, multiple local likelihood minima can occur. To identify the physically relevant solution, we use the independently calibrated interaction strength to determine the expected evolution parameter
\begin{align}
    \tau_{\mathrm{cal}}=\chi_{\mathrm{1B}}^{(2)}t.
\end{align}
We construct the profile deviance~\cite{Cowan1998}
\begin{align}
    D_{\mathrm{prof}}(\tau)=\min_A D(\tau,A)
\end{align}
over an interval centered on $\tau_{\mathrm{cal}}$, with half-width $\max(0.5\tau_{\mathrm{cal}},0.05)$ and restricted to nonnegative evolution parameters. The amplitude parameter is constrained to $0.5\leq A\leq1$.

The profile deviance is evaluated on a discrete grid, and the identified local minima are refined using bounded numerical optimization. Among the candidate solutions satisfying $D_{\mathrm{prof}}(\tau)-D_{\min}\leq2$, we select the solution closest to $\tau_{\mathrm{cal}}$. For the zero-evolution-time reference measurement, $\tau$ is fixed to zero.

The fitted evolution parameter $\hat{\tau}$ is used to estimate the angular dependence of the return probability, while the independently calibrated value of $\chi_{\mathrm{1B}}^{(2)}t$ is used to assign the dimensionless preparation time of each experimental dataset.

\noindent\textbf{Estimation of the metrological gain: }
The classical Fisher information associated with the binary return measurement is~\cite{Braunstein1994}
\begin{align}
    F_C(\theta)
    =\frac{[\partial_\theta P(\theta)]^2}
    {P(\theta)[1-P(\theta)]}.
\end{align}
The corresponding single-shot Cram\'er--Rao bound~\cite{Cowan1998,Braunstein1994} is
$(\Delta\theta)^2\geq1/F_C(\theta)$.
We express the attainable sensitivity relative to the standard quantum limit as
\begin{align}
    G_{\mathrm{TR}}(\theta)
    =10\log_{10}\left[
        \frac{2J}{F_C(\theta)}
    \right].
\end{align}
For each dataset, the optimal metrological gain is obtained by minimizing the gain curve calculated from the fitted return probability and its analytical derivative,
\begin{align}
    G_{\mathrm{TR}}^{\mathrm{opt}}
    =\min_{\theta}
    G_{\mathrm{TR}}(\theta),
\end{align}
where $\theta$ lies in the scanned signal-rotation interval.

In the ideal limit $A=1$, the classical Fisher information approaches the quantum Fisher information of the signal generator as $\theta\rightarrow0$~\cite{Davis2016,Nolan2017}. For $A<1$, the imperfect return probability introduces finite projection noise at zero signal while the signal slope vanishes, resulting in an optimal sensitivity at a finite signal rotation angle.

\noindent\textbf{Uncertainty estimation: }
We estimate the local covariance matrix of the fitted parameters
$\boldsymbol{\lambda}=(\tau,A)^{\mathrm{T}}$
from the Hessian of the binomial deviance~\cite{Cowan1998},
\begin{align}
    [H_D]_{jk}
    =\left.
    \frac{\partial^2D}
    {\partial\lambda_j\partial\lambda_k}
    \right|_{\boldsymbol{\lambda}=\hat{\boldsymbol{\lambda}}},
    \qquad
    \Sigma_\lambda=2H_D^{-1}.
\end{align}
To propagate the statistical uncertainties into the inferred metrological gain, we sample parameter vectors from the multivariate Gaussian distribution~\cite{JCGM2008}
\begin{align}
    \boldsymbol{\lambda}^{(r)}
    \sim\mathcal{N}(\hat{\boldsymbol{\lambda}},\Sigma_\lambda),
\end{align}
retaining the statistical correlations between the fitted interaction parameter and amplitude. Samples outside the parameter bounds used in the fit are rejected. For the zero-evolution-time reference measurement, $\tau$ is held fixed at zero and only the uncertainty in $A$ is propagated.

For each accepted parameter realization, we calculate the return probability, classical Fisher information, and corresponding metrological gain curve. The gain curve is independently minimized over the scan range to obtain the optimal gain and corresponding signal rotation angle for that realization.

The central estimate of the optimal gain is obtained from the selected fit to the original experimental data. Statistical uncertainties are characterized by the $2.5$th and $97.5$th percentiles of the corresponding sampled distributions, yielding generally asymmetric 95\% confidence intervals. The angle-dependent gain uncertainties are determined analogously from the pointwise distributions of the sampled gain curves.

The fitted response parameters and associated goodness-of-fit statistics for all 28 time-reversal measurements are summarized in Fig.~\ref{fig:sm_tr_fitting}. The fitted evolution parameter $\hat{\tau}$ closely follows the independently calibrated expectation $\tau_{\mathrm{cal}}=\chi_{\mathrm{1B}}^{(2)}t$, with the fitted values for nonzero evolution times lying well within the imposed optimization bounds. This agreement supports the interpretation of $\hat{\tau}$ as an effective interaction time. The fitted return-probability amplitude $\hat{A}$ exhibits appreciable run-to-run variations, reflecting deviations from the ideal time-reversal response. All fitted amplitudes lie well within the imposed bounds of $[0.5,1]$.

To assess the goodness of fit, we calculate the reduced binomial deviance $D(\hat{\tau},\hat{A})/\nu$, where $\nu$ is the number of independent signal-rotation measurements minus the number of fitted parameters. Under the assumed statistical model and in the asymptotic limit, the minimized deviance follows a $\chi^2$ distribution with $\nu$ degrees of freedom. Although the fitted model reproduces the dominant features of the measured response, the reduced deviance exceeds the nominal 95th-percentile threshold for 15 of the 28 experimental runs, indicating discrepancies beyond those expected from binomial sampling fluctuations alone. These discrepancies may arise from residual Hamiltonian terms or fluctuations in experimental control parameters not explicitly incorporated into the phenomenological response model. For the experimental run yielding the largest observed metrological enhancement, however, we obtain a reduced deviance of $D/\nu=1.25$ ($p=0.21$), with no statistically significant evidence of model inadequacy. The reported uncertainties quantify statistical uncertainty conditional on the assumed response model and do not explicitly account for residual model discrepancies.

\noindent\textbf{Effects of residual Hamiltonian terms: }
To assess the extent to which residual Hamiltonian terms affect the return probability and attainable metrological sensitivity of the time-reversal protocol, we additionally simulate the sensing sequence using the full TACT Hamiltonian determined from the population dynamics measurements. The forward and reverse evolution operators are
\begin{align}
    U_{\pm}(t)
    =\exp\left[
        -it\left(
            \pm\chi_{\mathrm{1B}}^{(2)}
            (\hat{J}_+^2+\hat{J}_-^2)
            +\Omega_z\hat{J}_z
            +\chi_{zz}\hat{J}_z^2
        \right)
    \right].
\end{align}
Here, we assume that the phase change used to reverse the TACT interaction reverses the sign of the nonlinear coupling while leaving the residual diagonal Hamiltonian terms unchanged.

The resulting return probability, including the uniform population background determined from the Hamiltonian characterization, is
\begin{align}
    P_{\mathrm{full}}(\theta;t)
    &=(1-\epsilon)
    \left|
        \langle\psi_0|
        U_-(t)R_{\pi/4}(\theta)U_+(t)
        |\psi_0\rangle
    \right|^2
    +\frac{\epsilon}{2J+1}.
\end{align}
The corresponding metrological gain is calculated from the classical Fisher information of this return probability.

\noindent\textbf{Experimental cycle time: }
In contrast to the Ramsey protocol, the time-reversal protocol requires only a binary measurement of the population of the initial Zeeman state. The population readout therefore consists of a single selective deshelving pulse and fluorescence check, requiring approximately 1.0~ms. Including cooling, state preparation, coherent control, and readout, the total experimental cycle time is approximately
\begin{align}
    T_{\mathrm{cyc}}^{\mathrm{TR}}
    \simeq T+4.2~\mathrm{ms},
\end{align}
with a corresponding sensing duty cycle
$T/T_{\mathrm{cyc}}^{\mathrm{TR}}$. Although the population readout is approximately six times faster than that required for the Ramsey protocol, the total experimental cycle time is reduced by approximately a factor of two in the regime where the interrogation time is short compared with the experimental overhead. This reduction in cycle time provides an additional practical advantage of the time-reversal protocol beyond its enhanced single-shot rotation-angle sensitivity.

\subsubsection*{Spin Wigner function tomography}
\label{sec:wigner_tomography}
To characterize the quantum states generated by the nonlinear interactions, we reconstruct their spin Wigner functions from measurements of the Zeeman state populations following RF rotations 
\begin{align}
    p_m(\phi,\theta) = |\bra{m}R_\phi(-\theta)\ket{\psi}|^2,
\end{align}
where $\ket{\psi}$ is the qudit state generated by the nonlinear evolution and $R_\phi(-\theta)$ is the rotation used to map the $(\phi,\theta)$ point on the Bloch sphere to the north pole. The reconstruction exploits the rotational covariance of the spin Wigner function~\cite{Agarwal1981,Dowling1994}, allowing its value along an arbitrary direction on the Bloch sphere to be obtained from the Wigner function of the rotated state evaluated at the north pole. At the north pole, the spherical harmonics satisfy
\begin{align}
    Y_{KQ}(0,0)
    =\sqrt{\frac{2K+1}{4\pi}}\delta_{Q0}.
\end{align}
Consequently, only the $Q=0$ components of the spherical harmonic expansion contribute. Since the corresponding spin tensor operators are diagonal in the Zeeman basis, the Wigner function can be reconstructed directly from the measured populations,
\begin{align}
    W(\phi,\theta)
    =\sum_{m=-J}^{J}w_m p_m(\phi,\theta),
\end{align}
where the state-independent Wigner weights are
\begin{align}
    w_m
    =\frac{1}{\sqrt{4\pi(2J+1)}}
    \sum_{K=0}^{2J}
    (2K+1)C_{J,m;K,0}^{J,m},
    \label{eq:wigner_weights}
\end{align}
and $C_{J,m;K,0}^{J,m}$ denotes a Clebsch--Gordan coefficient. The weights depend only on the spin length $J$, such that the reconstruction does not require estimation of the full density matrix or an assumed model of the state-preparation dynamics.

To estimate the statistical uncertainty of the reconstructed Wigner function for a measurement consisting of $N$ shots, we use the posterior mean populations under a multinomial Jeffreys prior~\cite{Jeffreys1961}
\begin{align}
    \widetilde{p}_m
    =\frac{n_m+1/2}{N+(2J+1)/2}.
\end{align}
The variance of the Wigner function estimate is then
\begin{align}
    \operatorname{Var}(W)
    =\frac{
        \sum_m w_m^2\widetilde{p}_m
        -\left(\sum_m w_m\widetilde{p}_m\right)^2
    }{N+(2J+1)/2+1}.
\end{align}
The reconstructed Wigner functions are displayed on the Bloch sphere using the experimentally sampled angular grid, with the RF phase convention accounted for in the mapping between the measurement rotations and spherical coordinates.

\subsubsection*{Metrological comparison across spin sizes}
\noindent\textbf{GHZ generation for $J = 1$ \& $J = 3/2$: }
The Heisenberg-limit saturation in Fig.~3c of the main text arises from GHZ formation for both $J = 1$ and $J = 3/2$. In each case, we initialize the qudit in $\ket{+J}$ and apply a single TACT pulse with the controllable phase set to $\phi = 0$ [refer to Eq.~(\ref{eq:tact_principal_axes})]. The two cases differ in the orientation of the resulting GHZ state. 

For $J = 1$, explaining the GHZ appearance is straightforward since TACT generates dynamics between two out of the three available magnetic sublevels, namely $\ket{+1}$ and $\ket{-1}$ while ignoring the $\ket{0}$. The $\Delta m=\pm2$ selection rule couples the two extremal magnetic sublevels directly, giving
\begin{equation} 
e^{-i\hat{H}_2 t/\hbar}\ket{+1} = \cos{\left(2\chi _{xy} t\right)} \ket{+1} -i \sin{\left(2\chi_{xy} t\right)} \ket{-1}.
\end{equation} 
In this way, the TACT interaction realizes the necessary population transfer producing an equal superposition between the extremal sublevels. In this case, GHZ state $(\ket{+1} -i \ket{-1})/\sqrt{2})$ is generated at $\chi_{xy} t = \pi / 8$ with $3.01$ dB of improvement over the SQL. Equal populations recur at odd multiples of this pulse duration, with alternating relative phase.

For $J = 3/2$, the same selection rule confines the evolution from $\ket{+3/2}$ to two sublevels. However, GHZ production is more nuanced, since there now exist four available sublevels. Specifically, TACT mediates dynamics exclusively between $\ket{+3/2}$ and $\ket{-1/2}$ while precluding $\ket{+1/2}$ and $\ket{-3/2}$. We thus cannot expect GHZ state formation between the exterior magnetic sublevels $\ket{\pm 3/2}$. We confirm dynamics analytically 
\begin{equation}
    e^{-i\hat{H}_2 t/\hbar} \ket{+3/2} = \cos{\left(2\sqrt{3}\chi_{xy} t\right)}\ket{+3/2} - i \sin{\left(2\sqrt{3}\chi_{xy} t\right)}\ket{-1/2}, 
\end{equation} 
with the QFI first reaching the Heisenberg limit at $\chi_{yx} t = \pi / (6\sqrt{3})$, resurging at instances when the z-basis populations become $P_{+3/2}^{(z)} = 1/4$ and $P_{-1/2}^{(z)} = 3/4$, with the formation of the state $\propto (\ket{+3/2} -i \sqrt{3}\ket{-1/2})$ [see Fig.~\ref{fig:j3half-populations}].

The QFI for $z$-rotations falls short of the HL at each observed optimum. Instead, the GHZ superposition forms in a rotated basis that distributes the population of the participating magnetic sublevels particularly (similar to the case of $J = 1$). The generated state is an equal coherent superposition of the extremal eigenstates of 
\begin{equation} \label{eqn:equatorial-operator}
\hat{J}_{\mathbf{n}} = \frac{\hat{J}_x - \hat{J}_y}{\sqrt{2}}. 
\end{equation} 
We confirm the GHZ state formation by computing the QFI with respect to $\hat{J}_{\mathbf{n}}$ [see Fig.~\ref{fig:j3half-populations}].

For $J > 3/2$, the participation of more magnetic sublevels in TACT dynamics can suppress the generation of GHZ states. For the larger $J$ values shown in Fig.~\ref{fig:tact_tr}f, the QFI remains below $4J^2$ even after optimization over the rotation axis. Thus, at the preparation times shown, TACT produces states with enhanced sensitivity that fall short of an exact GHZ state.

\noindent\textbf{Dynamical analysis for OAT and SDR: }
In the main text, we established that OAT and SDR produce dynamics of comparable metrological performance. For simplicity, we initialize dynamics along +y to compare metrological performance across both models. In this convention, $\hat{J}_y$ and $\hat{J}_{\pm} = \hat{J}_z \pm i \hat{J}_x$ may be recast as harmonic oscillator terms within a Holstein-Primakoff (HP) transformation~\cite{PhysRev.58.1098} 
\begin{eqnarray}
    \hat{J}_y&\approx& J - \hat{b}^{\dagger}\hat{b}\\
    \hat{J}_+  &\approx&\sqrt{2J}\;\hat{b}\\
    \hat{J}_- &\approx& \sqrt{2J}\;\hat{b}^{\dagger}
\end{eqnarray}
provided $\langle \hat b^\dagger\hat b\rangle\ll J$, so that $\langle \hat{J}_y\rangle\approx J$. Within this approximation, each interaction may be expanded as
\begin{eqnarray}
\hat{H}_{\mathrm{SDR}}&\approx & \chi_{2\mathrm B} \left(\sqrt{\frac{J}{2}}(2J-1)\hat P + \frac{J}{2}\left\{\hat X, \hat P\right\}\right),\\
    \hat{H}_{\mathrm{OAT}} &\approx & \chi_{zz}\frac{J}{2}\hat{X}^2,
\end{eqnarray}
in terms of the effective HP boson quadratures $\hat{X} = \hat{b}^{\dagger} + \hat{b}$ and $\hat{P} = i(\hat{b}^{\dagger} - \hat{b})$ and interaction strengths of Eqs.~(\ref{eq:sdr_hamiltonian}) and~(\ref{eq:oat_hamiltonian})

To compare dynamical similarities at short times, we extract time-dependent variances for both interactions. These are computed against the time-dependent SDR and OAT quadratures, 
\begin{align}
    \hat X_{\mathrm{SDR}}(t) =& \hat{X}_0 e^{2r_{\mathrm{SDR}}} + \sqrt{\frac{2}{J}} (2J -1) e^{r_{\mathrm{SDR}}} \sinh{r_{\mathrm{SDR}}},\\
    \hat P_{\mathrm{SDR}}(t) =& \hat{P}_0 e^{-2r_{\mathrm{SDR}}},\\
    \hat X_{\mathrm{OAT}}(t) =& \hat{X}_0, \\
    \hat{P}_{\mathrm{OAT}}(t) =&  \hat{P}_0 - 2r_{\mathrm{OAT}}\hat{X}_0
\end{align}
where $r_{\mathrm{SDR}} = J\chi_{2B}t$ and $r_{\mathrm{OAT}} = J\chi_{zz} t$ and $\hat{X}_0= \hat{X}(0)$ and $\hat P_0 = \hat{P}(0)$.

We define the centered covariance matrix by $V_{\mu\nu}=\expval{\{\Delta R_{\mu},\Delta R_{\nu}\}}/2$, where $\mathbf{R}=(\hat{X},\hat{P})^{\mathrm{T}}$ and $\Delta R_{\mu} = R_{\mu} - \expval{R_{\mu}}$. Computing the covariance matrices of the time-dependent quadratures with respect to the bosonic vacuum corresponding to spin-coherent initialization along +y yields 
\begin{eqnarray}
    V^{(\mathrm{SDR})} &=& 
    \begin{pmatrix}
        e^{4r_{\mathrm{SDR}}} & 0 \\
        0 & e^{-4r_{\mathrm{SDR}}}
    \end{pmatrix}, \\
    V^{(\mathrm{OAT})} &=& 
    \begin{pmatrix}
        1 & -2r_{\mathrm{OAT}} \\
        -2r_{\mathrm{OAT}} & 1 + 4r^2_{\mathrm{OAT}}
    \end{pmatrix}.
\end{eqnarray}
Within the quadratic HP approximation, SDR generates exponential squeezing along fixed quadrature axes, as evidenced by the diagonal form of its covariance matrix in the $(\hat{X},\hat{P})$ basis. The linear term in the SDR Hamiltonian produces a displacement $\expval{\hat{X}_{\mathrm{SDR}}(t)}$ that leaves the centered covariance matrix unchanged while rotating the mean spin away from its initial polarization along $+\hat{y}$ toward $+\hat{z}$. In contrast, OAT generates a shearing transformation characterized by time-dependent principal quadrature axes and a stationary mean-spin orientation.

To compare the principal quadrature variances, we set $\chi_{2\mathrm B} = \chi_{zz} = \chi$ and define $J\chi t\geq 0$. Diagonalizing the respective covariance matrices yields $V_{\pm}^{(\mathrm{SDR})} = e^{\pm 4 r}$ and $V_{\pm}^{(\mathrm{OAT})} = \left(r\pm \sqrt{1+r^2}\right)^2$ for $r = J\chi t\geq0$. Expanding for $r\ll 1$ gives,  
\begin{align}
    V_{\pm}^{(\mathrm{SDR})} = \;&1 \pm 4r + 8r^2 \pm \frac{32}{3}r^3
    + \mathcal{O}(r^4), \\
    V_{\pm}^{(\mathrm{OAT})} =\; &1 \pm 2r + 2r^2 \pm r^3 + \mathcal{O}(r^5).
\end{align}

\noindent Within the HP approximation, the minimum and maximum transverse spin variances are $(\Delta\hat{J}_{\perp})^2_{\min} = JV_{-} / 2$ and $(\Delta\hat{J}_{\perp})^2_{\max} = JV_{+} / 2$ and respectively govern optimal squeezing and QFI behavior. At matched coupling strengths, both interactions exhibit the same leading-order scaling with $J\chi t$, with SDR generating squeezing and anti-squeezing at twice the initial rate of OAT.

\noindent\textbf{SDR dynamical dependence on initial spin orientation:}
The preceding Holstein--Primakoff analysis illustrates the
short-time squeezing mechanism of SDR for an initial spin
polarization along $+\hat{y}$. However, the experimentally
implemented protocol initializes the spin along $+\hat{z}$.
To quantify the influence of this choice on the attainable
metrological gains, we numerically evolve spin-coherent states $\vert\theta_0,\phi_0\rangle$ under the SDR Hamiltonian and optimize their initial orientations for two preparation time protocols.

We first consider evolution times fixed by the optimal TACT
preparation times for spin squeezing and QFI, respectively,
as in the main text. For each spin size $J$, we independently
optimize the initial SDR orientation over the Bloch sphere
to minimize $\xi_{\mathrm{R}}^2$ and maximize $F_Q$.
We quantify the additional metrological gain afforded by
optimizing the initial orientation relative to the experimental initialization through
\begin{align}
    \Delta_{\mathrm{sq}} &=
    10\log_{10}\left(
    \frac{\xi_{\mathrm{R},+z}^2}
    {\xi_{\mathrm{R},\mathrm{opt}}^2}
    \right), \\
    \Delta_{F_Q} &=
    10\log_{10}\left(
    \frac{F_{Q,\mathrm{opt}}}{F_{Q,+z}}
    \right),
\end{align}
where both quantities are expressed in decibels and evaluated at equal preparation times.

As shown in Fig.~\ref{fig:SDR_at_TACT}(a,b), optimizing the initial spin orientation allows SDR to outperform OAT in both spin squeezing and QFI across the range of spin sizes considered. The improvement relative to initialization along $+\hat{z}$ increases with $J$ for spin squeezing, reaching approximately $2.2$~dB at $J=8$, while the corresponding QFI improvement approaches approximately $1.6$~dB. For $J>1$, the optimal initial orientations lie in the $y$--$z$ plane with $\phi_0=\pi/2$ and progressively tilt away from the equator toward the south pole with increasing $J$ [Fig.~\ref{fig:SDR_at_TACT}(e--h)]. Despite these improvements, TACT retains a metrological advantage over both interactions at these preparation times.

We next relax the constraint on the preparation time and examine the first local minimum of $\xi_{\mathrm{R}}^2$ and the first local maximum of $F_Q$ reached under SDR dynamics for each initial orientation. For spin squeezing and QFI, we optimize over both $\theta_0$ and $\phi_0$. Figure~\ref{fig:SDR_at_extremum}(a,b) shows that, when allowed to evolve to their respective first extrema, optimized SDR dynamics produce spin squeezing and QFI comparable to those attained by TACT, albeit at longer preparation times [Fig.~\ref{fig:SDR_at_extremum}(c,d)]. For spin squeezing, the advantage of optimizing the initial orientation remains below approximately $1.3$~dB throughout the range considered. For the QFI, initialization along $+\hat{z}$ is optimal among the spin-coherent initial states considered for $J\leq5/2$, including the experimentally realized spin-$5/2$ manifold. For larger $J$, the preferred initial orientation shifts toward the southern hemisphere, and the improvement in QFI increases to approximately $1.4$~dB at $J=8$.

These results demonstrate that the metrological advantage of optimizing the initial spin orientation depends on both the target metrological quantity and the available preparation time. In particular, for the experimentally relevant case of $J=5/2$, initialization along $+\hat{z}$ already attains the optimal first-maximum QFI, while further optimization of the initial orientation primarily benefits protocols subject to shorter preparation times.

\subsubsection*{Many-body metrology}
In the following, we theoretically engineer interactions mediated through the motional degree of freedom as a means toward many-body sensing applications for spin-$5/2$ qudits. First, we give a brief derivation for the effective spin-spin interacting Hamiltonian. We refer to processes involving no change in the magnetic sublevels as ``Stark''--like models.

\noindent\textbf{Phonon-mediated Stark interactions: }\label{sec:eff-stark}
Two-photon pathways involving both beams can also begin and end at the same magnetic sublevel ($\Delta m=0$). These processes carry the relative Raman beatnote frequency $\omega$, and their amplitudes depend on the products of the polarization components of the two beams. For a generic polarization configuration, the effective Stark coupling interaction for $N$ ions takes on the form
\begin{align}\label{eqn:base-eff-stark}
\hat{H}_{\mathrm{Stark}}(\mathbf{r}, t)
={}& \sum_{\mu=1}^N \hbar \omega_{\mu} \hat{a}^{\dagger}_{\mu}\hat{a}_{\mu} + 
\frac{|d|^2}{120\Delta\hbar} \sum_{k=1}^N \sum_{\substack{b,b'=1\\b\neq b'}}^2
e^{i(b-b') \left[\omega t- \vec{k}\hat{r}_{k} + \phi\right]} \hat{D}^k_{\mathrm{s}}
\end{align}
where $\omega_{\mu}$ is the frequency of the $\mu$th mode of oscillation, $\hat{r}_{k}=\hat{r}_k^{(0)} + \sum_{\mu} b_{k, \mu} r_{0, \mu}(\hat{a}^{\dagger}_{\mu} + \hat{a}_{\mu})$~\cite{JamesD.F.V.1998Qdoc} is the radial position operator with $r_{0, \mu} = \sqrt{\hbar / 2m\omega_{\mu}}$ as the oscillator length-scale and $m$ as the ion mass. The internal spin operator 
\begin{equation}
\hat{D}_{\mathrm{s}}^k = D_0\;\hat{\mathbb{I}} + D_z\hat{J}_z^k + D_{zz}(\hat{J}_z^k)^2
\end{equation}
has the coefficients composed of $E_b\in\mathbb R$ 
\begin{align}
D_0 &= \Big[ \frac{25}{2}(E_{1})_0 (E_2)_0 +\frac{15}{4}\big((E_{1})_{+1} (E_2)_{+1} +(E_{1})_{-1} (E_2)_{-1} \big) \Big], \nonumber\\\label{eqn:eff-stark-coeffs}
D_z &= 4\Big[ (E_{1})_{+1} (E_2)_{+1} -(E_{1})_{-1} (E_2)_{-1} \Big], \text{ and}\\
D_{zz} & =\Big[ (E_{1})_{+1} (E_2)_{+1} +(E_{1})_{-1} (E_2)_{-1} - 2(E_{1})_0 (E_2)_0 \Big].\nonumber
\end{align}
While $\hat{D}_{\mathrm{s}}^k$ acquires a form similar to the vector and tensor light shift contributions of Eq.~(\ref{eq:diagonal_lightshift_hamiltonian}), it is distinct in that the two-photon process employs the two beams, and enables coupling onto the motional degree of freedom. 

To take advantage of the motional coupling, we expand the sum over the beam indices in Eq.~(\ref{eqn:base-eff-stark}), working in the limit of Lamb-Dicke where $\eta_{\mu} = \vec{k}r_{0, \mu}\ll 1$ and tuning the beatnote near the blue sideband (BSB) of the center-of-mass (CM) vibrational mode, $\omega \approx \omega_{\mathrm{CM}} + \delta_{\mathrm{CM}}$. Other motional sidebands are assumed to be sufficiently far detuned that their mediated interactions are neglected. In the frame rotating with $\omega_{\mathrm{CM}}$, the effective Hamiltonian takes on the form
\begin{equation}
    \hat{H} \approx \frac{g_{\mathrm{S, CM}}}{\sqrt{N}} \left(E^{(0)}_1 E^{(0)}_2\right)^{-1}\left(\sum_{k=1}^N\hat{D}^k_{\mathrm{s}} \right)\left( \hat{a}^{\dagger}e^{-i\delta_{\mathrm{CM}} t} + \hat{a} e^{i\delta_{\mathrm{CM}} t}\right)
\end{equation}
after discarding off-resonant terms and condensing the effective Stark coupling term $g_{\mathrm{S, CM}} = \frac{\vert d\vert^2 E^{(0)}_1 E^{(0)}_2}{120\Delta\hbar}\eta_0$ with $\eta_0 \equiv k r_{0, \mathrm{CM}}$ and the factor of $b_{k, \mathrm{CM}} = 1/\sqrt{N}$ arising from uniform ion coupling in the CM mode. Without loss of generality, $\phi$ can be tuned to remove relative phase contributions. 

Seeking to employ the motion as a mediator for spin-spin interactions, we now adiabatically eliminate the motional degree of freedom by additionally requiring that the Raman beatnote be far-detuned from the CM frequency, $\vert \delta_{\mathrm{CM}}\vert  \gg \vert g_{\mathrm{CM}}\vert$~\cite{James_2007}. In this way, we acquire the phonon-mediated (ph-m) Stark spin-spin interaction  
\begin{equation}\label{eqn:ph-m-stark-sum}
\hat{H}^{\mathrm{ph-m}}_{\mathrm{Stark}} \approx \frac{g^2_{\mathrm{S, CM}}}{\hbar N\delta_{\mathrm{CM}}} (E^{(0)}_1 )^{-2}(E^{(0)}_2)^{-2} \sum_{k,l=1}^N \hat{D}^k_s\hat{D}^l_s
\end{equation}
where an additional term $[\hat{D}_{\mathrm{s}}^k, \hat{D}_{\mathrm{s}}^l]\hat{n} = 0$ vanishes independently from the number of motional excitations $\expval{\hat{n}} \equiv \expval{\hat{a}^{\dagger}\hat{a}}$. The spin-spin interactions may be separated into even and odd components 
\begin{eqnarray}
    \sum_{k,l=1}^{N}{\hat{D}^k_s\hat{D}^l_s}
    &\equiv& \hat{H}_{\mathrm{Even}} + \hat{H}_{\mathrm{Odd}}\\
    &=& \underbrace{D_z^2\hat{J}_z^2 + \left(D_0 N + D_{zz} \hat{Q}_z\right)^2}_{\mathrm{Even}} + \underbrace{2D_z\hat{J}_z\left(D_0 N + D_{zz} \hat{Q}_z \right)}_{\mathrm{Odd}}
\end{eqnarray}
where $\hat{J}_z = \sum_{k=1}^N\hat{J}_z^k$ and $\hat{Q}_z = \sum_{k=1}^N\left(\hat{J}_z^k\right)^2$. The ``Even'' and ``Odd'' tags in these expressions refer to parity under simultaneous reversal $\hat{J}_z^k\to -\hat{J}_z^k$. Moreover, we remark that the even component contains many-body OAT, collective twisting interactions capable of generating GHZ states~\cite{PhysRevLett.132.113402}, plus higher order interactions such as local quadratic terms proportional to $\hat{Q}_z$ and local quartic and inter-ion terms contained in $\propto \hat{Q}_z^2$. 

\noindent\textbf{Polarization Settings: }
Before we utilize the phonon-mediated  Stark interaction for sensing, it is beneficial to parameterize the field polarization amplitudes in relation to an experimental setup. Explicitly, the field polarization amplitudes $(E_b)_q\equiv E_b^{(0)}\epsilon_b^q$ where $E_b^{(0)}$ is the field amplitude and $\epsilon_b^q$ sets the relative $\sigma^{\pm}$ and $\pi$ polarization for $q=\pm1$ and $0$, respectively. We consider a family of beam polarizations parameterized with $s_b$ such that for beam $b=\parallel$, $\epsilon^q_\parallel = \{\sqrt{1-s_\parallel}, 0, \sqrt{s_\parallel}\}$ with $0\leq s_\parallel\leq1$ purely allocating $\sigma^{\pm}$ components, and for beam $b=\perp$, $\epsilon^q_\perp = \{\sqrt{s_\perp}, \sqrt{1-2 s_\perp}, \sqrt{s_\perp}\}$ with $0\leq s_\perp\leq1/2$.

In this setup, the coefficients for the effective Stark Hamiltonian [see Eqs.~(\ref{eqn:eff-stark-coeffs})] simplify to
\begin{equation}
\begin{aligned}\label{eqn:ph-m-Stark-coeffs}
D_{0}
&=\frac{15}{4}\sqrt{s_\perp}\left(\sqrt{1-s_\parallel} + \sqrt{s_\parallel}\right),\\
D_z
&=4\sqrt{s_\perp}\left(\sqrt{1-s_\parallel} -\sqrt{s_\parallel}\right),\\
D_{zz}
&=\sqrt{s_\perp}\left(\sqrt{1-s_\parallel} + \sqrt{s_\parallel}\right).
\end{aligned}
\end{equation}
since $(E_\parallel)_0=0$. The resultant effective Stark interactions are thus controlled through $s_b$ where $s_\parallel$ changes the operator structure while $s_\perp$ sets its overall strength.

\noindent\textbf{Collective sensing: }
We initialize the ions in $\ket{\rightarrow}^{\otimes N}$, polarized along $x$. For a pure probe and a collective rotation generated by $\hat J_{\mathbf n}=\mathbf n\cdot\hat{\mathbf J}$, the QFI is $4\,\mathrm{Var}(\hat J_{\mathbf n})$. For the comparison in Fig.~5(b,d) of the main text, we optimize over all unit vectors $\mathbf n$ at each preparation time. Defining $\Delta\hat J_a=\hat J_a-\langle\hat J_a\rangle$, we obtain
\begin{equation}
 \Gamma_{ab}=\tfrac12\langle\Delta\hat J_a\Delta\hat J_b+\Delta\hat J_b\Delta\hat J_a\rangle,\qquad
 F_Q^{\mathrm{opt}}=4\lambda_{\max}(\Gamma),\quad a,b\in\{x,y,z\}.
\end{equation}
The eigenvector associated with the largest eigenvalue specifies the optimal rotation axis. Although the diagonal Hamiltonian conserves $\hat J_z$, the covariances $\Gamma_{xz}$ and $\Gamma_{yz}$ can evolve. The optimal axis can therefore have a longitudinal component. Restricting the optimization to the equatorial plane instead gives four times the largest eigenvalue of the $xy$ submatrix.

For states separable across ions, additivity of the QFI on product states and convexity under mixing imply $F_Q\leq 4NJ^2$. We define $t_H$ as the first crossing of this threshold from below and normalize it to the corresponding OAT crossing time using the same axis optimization. The bound corresponds to $10\log_{10}(2NJ/F_Q)=-6.99$~dB for $J=5/2$. For two ions at $s_\parallel=4/15$ and equal $|\lambda|$, we obtain $|\lambda|t_H\simeq0.2713$ for OAT and $0.2108$ for phonon-mediated Stark evolution alone. Their ratio, $0.777$, is the two-ion Stark point in Fig.~5(d). With $\pi/(2|\lambda|)=7.58$~ms, these times are $1.31$ and $1.02$~ms, respectively.

\noindent\textbf{Local and inter-ion contributions: }
Writing $\hbar\lambda$ for the coefficient of $\hat J_z^2$ in Eq.~(\ref{eqn:ph-m-stark-sum}), we define $r=D_{zz}/D_z$, $d=D_0/D_z=15r/4$ and $\hat A_k=\hat J_z^k+r(\hat J_z^k)^2$, where $k$ labels an ion. Then
\begin{align}
\frac{\hat H_{\mathrm{Stark}}^{\mathrm{ph-m}}}{\hbar\lambda}
&=(\hat J_z+r\hat Q_z+Nd)^2\nonumber\\
&=2\sum_{k<l}\hat A_k\hat A_l+\sum_k(\hat A_k^2+2Nd\hat A_k)+N^2d^2.
\end{align}
Only the first term couples distinct ions. The remaining terms and the native static shifts $\hat H^{(0)}$ generate commuting local operations or a global phase. They can change the sensitivity to collective rotations while preserving entanglement across every partition of the ions.

With $g_{\mathrm{S,CM}}$ in energy units, the angular frequency used for the polarization scan is $\chi_{\mathrm S}=s_\perp g_{\mathrm{S,CM}}^2/(\hbar^2\delta_{\mathrm{CM}})$. Using the dimensionless polarization coefficients in Eq.~(\ref{eqn:ph-m-Stark-coeffs}), we have $\lambda=\chi_{\mathrm S}D_z^2/(Ns_\perp)$. This counts the common factor $s_\perp$ once. The Lamb--Dicke factor is already included in $g_{\mathrm{S,CM}}$.

Figure~\ref{fig:ph-m-stark} isolates the effect of retaining the $k=l$ terms in Eq.~(\ref{eqn:ph-m-stark-sum}). This comparison differs from switching the native shifts on and off in Fig.~5(b,d). In the polarization scan, $s_\parallel=4/15$ and $11/15$ yield near-Heisenberg sensitivities around $\chi_{\mathrm S}t\simeq0.83$, with the common factor $s_\perp$ absorbed into the interaction scale. At $s_\parallel=4/15$, retaining the mediated intra-ion terms narrows the time window of near-Heisenberg sensitivity.

\noindent\textbf{Exact GHZ preparation with tensor interactions: }
We consider $N$ identical ions, each with spin $J=5/2$, initially polarized along $x$ in the product state $\ket{\rightarrow}^{\otimes N}$. Our goal is to generate a coherent superposition of two states in which all ions are polarized in opposite directions along a common axis $\mathbf n$,
\begin{equation}
\ket{\mathrm{GHZ}}=\frac{1}{\sqrt{2}}\left(\ket{+J}_{\mathbf n}^{\otimes N}+e^{i\varphi}\ket{-J}_{\mathbf n}^{\otimes N}\right).
\end{equation}
The two components have collective spin projections $+NJ$ and $-NJ$ along $\mathbf n$. The variance is therefore $(NJ)^2$, yielding the maximum possible quantum Fisher information, $F_Q^{\mathrm{opt}}=4N^2J^2$.

Conventional OAT generates such a state at $\lambda t=\pi/2$. We now show how the phonon-mediated Stark interaction achieves the same result for arbitrary $N$ despite the additional tensor contributions. Equation~(\ref{eqn:ph-m-Stark-coeffs}) gives
\begin{equation}
r=\frac{\sqrt{1-s_\parallel}+\sqrt{s_\parallel}}{4(\sqrt{1-s_\parallel}-\sqrt{s_\parallel})}.
\end{equation}
Whereas $s_\parallel=4/15$ gives $r\simeq1.00952$, the experimentally accessible polarization $s_\parallel=9/34$ gives $r=1$ and $d=15/4$. The Hamiltonian then becomes
\begin{equation}
\hat H_{\mathrm{Stark}}^{\mathrm{ph-m}}=\hbar\lambda\left[\sum_{i=1}^{N}\left(\hat j_z^{(i)}+(\hat j_z^{(i)})^2+\frac{15}{4}\right)\right]^2.
\end{equation}
We assume that the native single-ion light shifts have been compensated. Since they commute with the phonon-mediated interaction, their accumulated phases can be canceled independently by single-ion control.

Consider a Zeeman product state $\ket{m_1,\ldots,m_N}$. For each spin-$5/2$ ion,
\begin{equation}
m_i^2+\frac{15}{4}=\begin{cases}
4 & |m_i|=1/2,\\
6 & |m_i|=3/2,\\
10 & |m_i|=5/2.
\end{cases}
\end{equation}
Each ion therefore contributes an even integer in addition to its magnetization. Summing over the ions, we define
\begin{equation}
M=\sum_{i=1}^N m_i,\qquad 2L=\sum_{i=1}^N\left(m_i^2+\frac{15}{4}\right).
\end{equation}
Thus $L$ is always an integer, whereas $M$ is an integer for even $N$ and a half-integer for odd $N$. At $\lambda t=\pi/2$, the phase acquired by each configuration factorizes as
\begin{equation}
e^{-i\pi(M+2L)^2/2}=e^{-i\pi M^2/2}e^{-2\pi iML},
\end{equation}
since $e^{-2\pi iL^2}=1$. The first factor is the conventional OAT phase. The second determines the effect of the tensor interactions.

For even $N$, the second factor is unity for every configuration, so the evolution directly reproduces OAT. For odd $N$, it reduces to $(-1)^L$. Since $L$ is a sum of single-ion contributions, the local quadratic operation $e^{i\pi\hat Q_z/2}$ cancels this phase up to a global phase.

The resulting GHZ components are polarized along $\pm x$ for even $N$ and $\pm y$ for odd $N$. Thus, for any number of spin-$5/2$ ions, the protocol saturates the many-body Heisenberg limit [Fig.~5(c)].

\iffalse % Previous GHZ derivation
\noindent\textbf{Exact GHZ preparation.}
Equation~(\ref{eqn:ph-m-Stark-coeffs}) gives
\begin{equation}
r=\frac{\sqrt{1-s_\parallel}+\sqrt{s_\parallel}}{4(\sqrt{1-s_\parallel}-\sqrt{s_\parallel})}.
\end{equation}
Thus $s_\parallel=4/15$ gives $r\simeq1.00952$, whereas $s_\parallel=9/34$ gives exactly $r=1$ [Fig.~5(c)]. With the native shifts compensated, define $\hat L=(\hat Q_z+15N/4)/2$. Each ion contributes $2$, $3$, or $5$ to $\hat L$ for $|m|=1/2$, $3/2$, or $5/2$, respectively. At $\lambda t=\pi/2$, the Stark evolution relative to $\hat U_{\mathrm{OAT}}=\exp(-i\pi\hat J_z^2/2)$ is
\begin{equation}
\hat U_{\mathrm{Stark}}\hat U_{\mathrm{OAT}}^\dagger=e^{-2\pi i(\hat L\hat J_z+\hat L^2)}=
\begin{cases}
\hat I & N\text{ even},\\
e^{-i\pi\hat L} & N\text{ odd}.
\end{cases}
\end{equation}
This follows because $\hat L$ has integer eigenvalues and $\hat J_z$ has integer or half-integer eigenvalues for even or odd $N$, respectively. For odd $N$, the local quadratic phase $e^{i\pi\hat Q_z/2}$ cancels the extra factor up to a global phase.

For integer $M$, $e^{-i\pi M^2/2}=e^{-i\pi/4}(1+i e^{-i\pi M})/\sqrt{2}$. For half-integer $M$, the same phase equals $\sqrt{2}e^{-i\pi/8}\cos(\pi M/2)$. Acting on the initial state, these identities give equal-weight superpositions of oppositely polarized product states along $x$ for even $N$ and $y$ for odd $N$. The variance along the corresponding axis is $(NJ)^2$, yielding $F_Q^{\mathrm{opt}}=4N^2J^2$.

\fi

\noindent\textbf{Single-ion purity and intermediate rotations: }
Since the intra- and inter-ion Hamiltonians are diagonal in the same Zeeman basis, they commute. The intra-ion evolution can therefore be applied equivalently before or after the entangling interaction. Although it can modify the quantum Fisher information associated with collective rotations, it cannot change the entanglement between ions.

An intermediate rotation about a transverse axis removes this equivalence. By converting the phases generated by local twisting into population redistributions in the Zeeman basis, the rotation modifies the fluctuations of the operator coupling each ion to the vibrational mode. This provides a mechanism to accelerate both entanglement generation and the development of metrological gain.

The single-ion operator $\hat A_i=\hat J_z^i+r(\hat J_z^i)^2$ determines the spin-dependent force acting on ion $i$. Its eigenvalues in the Zeeman basis are $a_m=m+rm^2$. For an initial product state with identical single-ion amplitudes $c_m$, we define $p_m=|c_m|^2$ and $\tau=\lambda t$. Each other ion in level $n$ contributes a conditional phase difference $2\tau(a_m-a_{m'})a_n$ to the coherence between $m$ and $m'$. Tracing over the other ions gives
\begin{equation}
\mathrm{Tr}(\rho_i^2)=\sum_{m,m'}p_mp_{m'}\left|\sum_n p_n e^{-2i\tau(a_m-a_{m'})a_n}\right|^{2(N-1)}.
\end{equation}
Single-ion phases cancel in the purity. Expanding the squared modulus and averaging $(a_m-a_{m'})^2$ over two independent draws gives~\cite{YangEntanglement2018}
\begin{equation}
S_2=-\ln\mathrm{Tr}(\rho_i^2)=8(N-1)\tau^2[\mathrm{Var}(\hat A_i)]^2+O(\tau^4).
\end{equation}
For the $x$-polarized coherent state, odd moments vanish, $\langle m^2\rangle=J/2$ and $\langle m^4\rangle=J(3J-1)/4$. Hence $\mathrm{Var}(\hat A_i)=J/2+r^2J(2J-1)/4$. For $J=5/2$, the initial quadratic coefficient relative to OAT at fixed $\lambda$ is $(1+2r^2)^2$, equal to $9$ at $r=1$ and approximately $9.23$ at $s_\parallel=4/15$. This enhancement need not persist at later times.

For Fig.~5(e), we apply $e^{-i\beta\hat J_x}e^{-i\alpha\hat Q_z}$ before the phonon-mediated Stark interaction, with $\alpha=9\pi/40$. At $\beta=0$ the twist changes only the phases of $c_m$. A subsequent rotation changes $p_m$. At $s_\parallel=4/15$, a $15^\circ$ rotation increases $\mathrm{Var}(\hat A_i)$ from $3.798$ to $5.567$, enhancing the initial entropy coefficient by a further factor of $2.15$.

For two ions with the native shifts compensated, the following comparison uses the full covariance matrix. The last two columns are evaluated at $\tau=0.15$. The rotated preparation reduces the interaction time to the ion-separable bound by approximately $30\%$ relative to Stark evolution from the coherent state. A net reduction in total preparation time requires the additional pulses to take less than $0.0636/|\lambda|$.

%%%%%%%%%%%%%%%% SUPPLEMENTARY TEXT %%%%%%%%%%%%%%%

%\subsection*{Supplementary Text}
%The Supplementary Text section can only be used to directly support statements made in the main text e.g. to present more detailed justifications of assumptions, investigate alternative scenarios, provide extended acknowledgements etc. Material in this section cannot claim results or conclusions that weren't mentioned in the main text. To refer to this section from the main text, just write (Supplementary Text).

%\subsubsection*{Example supplement heading}

%The two main sections of the supplement can be split up using headings.

% If your supplement is very short you might need to uncomment the following line to avoid
% layout problems with the figures and tables.
%\newpage

%%%%%%%%%%%%%%%% SUPPLEMENTARY FIGURES %%%%%%%%%%%%%%%

\pagebreak

\begin{figure}
    \centering
    \includegraphics[width=\textwidth]{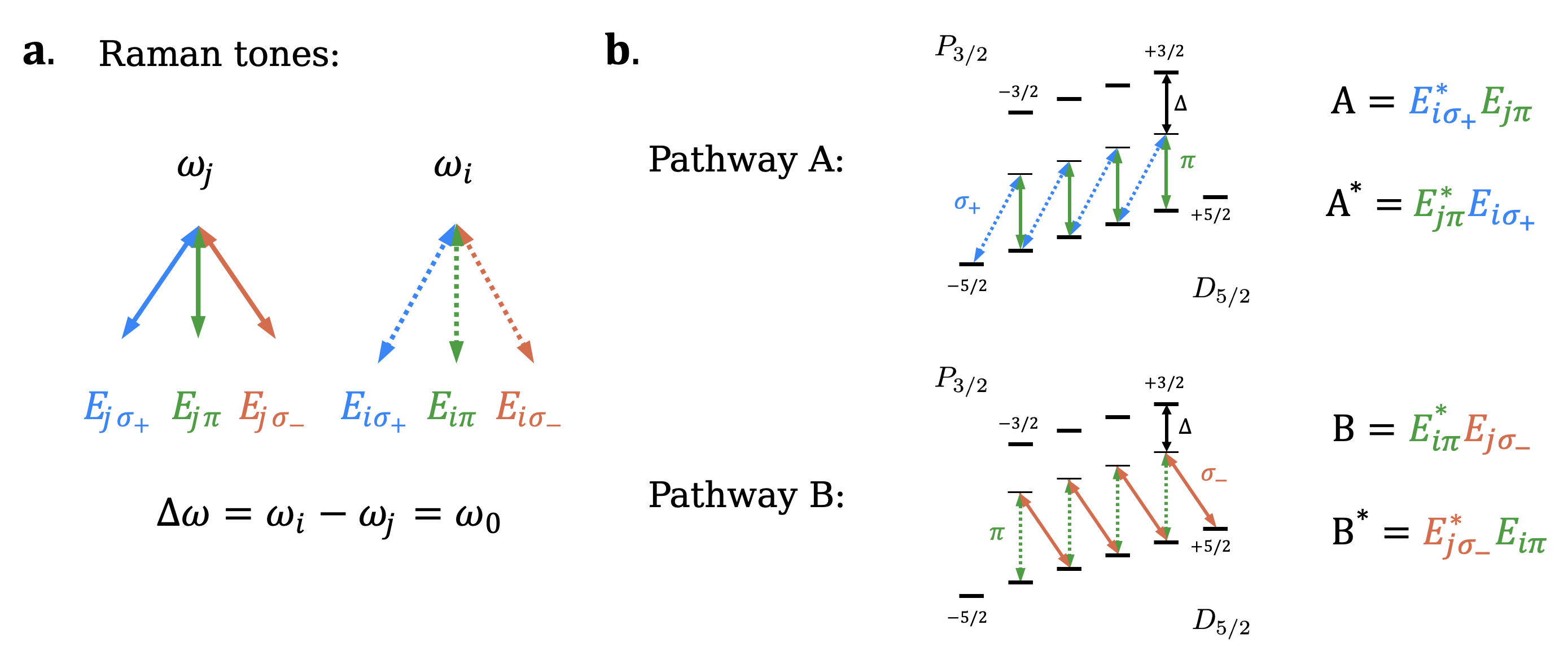}%
    \caption{\textbf{Raman polarization pathways contributing to $\Delta m=\pm1$ transitions.} (\textbf{a}) Spherical polarization components of two optical frequency tones $\omega_i$ and $\omega_j$, whose frequency difference is resonant with the linear Zeeman splitting $\omega_0$. Solid and dotted arrows distinguish the polarization components of the two tones, with corresponding complex electric field amplitudes $E_{j,q}$ and $E_{i,q}$ for $q\in\{\sigma_+,\pi,\sigma_-\}$. (\textbf{b}) The two Raman polarization pathways coupling neighboring Zeeman states within the $D_{5/2}$ manifold via virtual excitation to the $P_{3/2}$ manifold with optical detuning $\Delta$. Pathway A involves $\sigma_+$- and $\pi$-polarized light, while pathway B involves $\pi$- and $\sigma_-$-polarized light. The complex polarization products $A$ and $B$ contribute to the $\Delta m=-1$ transitions, and their complex conjugates contribute to the reverse transitions. The two pathways have distinct dependences on the magnetic quantum number $m$, arising from their respective Clebsch--Gordan coefficients. Coherent interference between these pathways enables control over the relative strengths and orientations of the effective linear and quadratic spin interactions.}
    \label{fig:dm1_pathways}
\end{figure}

\begin{figure}
    \centering
    \includegraphics[width=\textwidth]{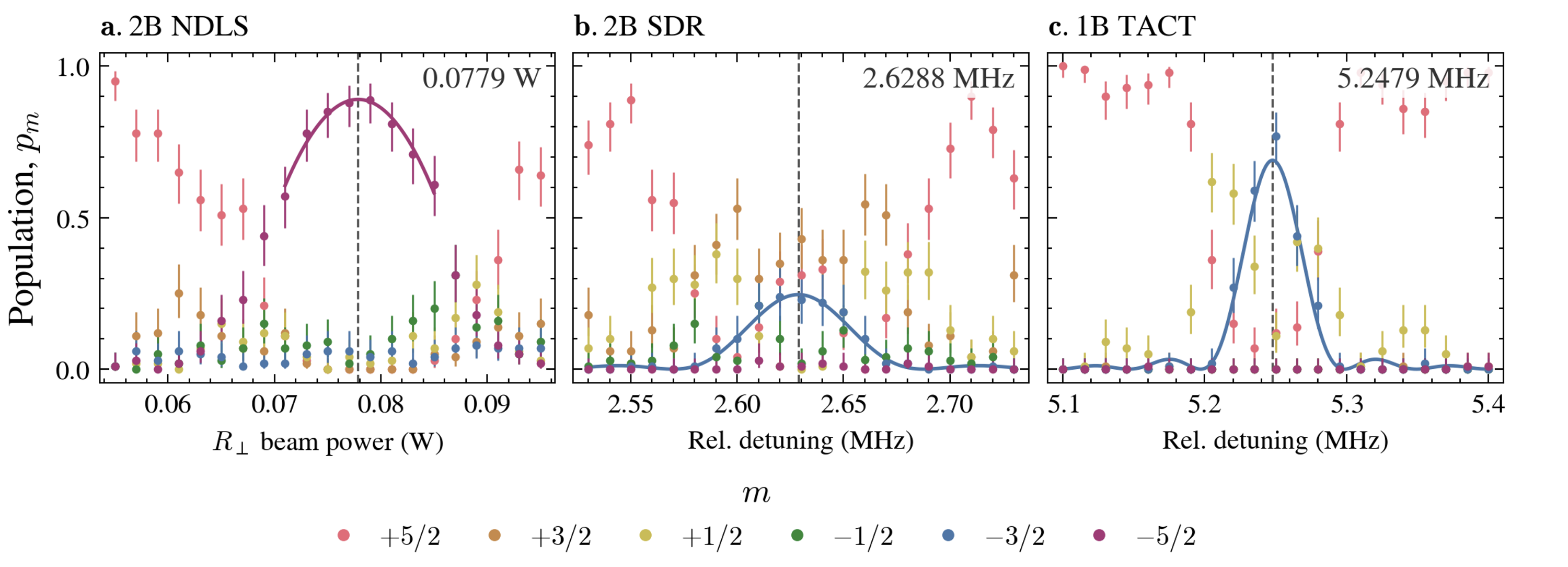}%
    \caption{Calibration of the NDLS configuration and resonant Raman interactions. (\textbf{a}) Measured population transfer to $|-5/2\rangle$ following a resonant RF $\pi$ pulse applied to the initial state $|+5/2\rangle$, as a function of the $R_\perp$ beam power in the 2B configuration. The Raman beat note detuning $\delta\omega/(2\pi)=8\,$MHz is set away from the intra-qudit resonances, and the power of $R_\parallel$ is held fixed. The solid line is a parabolic fit near the maximum population transfer, identifying the nominal NDLS operating point. (\textbf{b,c}) Measured qudit state populations following Raman pulses of fixed duration as a function of the Raman beat-note detuning for the 2B SDR and 1B TACT interactions, respectively. The resonance centers are determined from sinc-squared fits to the $|-3/2\rangle$ populations. Population error bars indicate 95\% binomial confidence intervals calculated using the Clopper--Pearson method~\cite{Clopper1934}.}
    \label{fig:ndls_calibration}
\end{figure}

% \begin{figure}
% 	\centering \includegraphics[width=\textwidth]{supplemental/sm_ls_measurements.png}
%     \caption{Residual differential splitting when TACT beams are on approximately 80 mW in each tone. The three RF Rabi scans (left) with the qudit prepared in $m=+3/2, -1/2,$ and $-3/2$ are analyzed to estimate the residual neighboring state splittings and characteristic fluctuations (right).}
%     \label{fig:sm_ls_measurements}
% \end{figure}

\begin{figure}
	\centering
    \includegraphics[width=\textwidth]{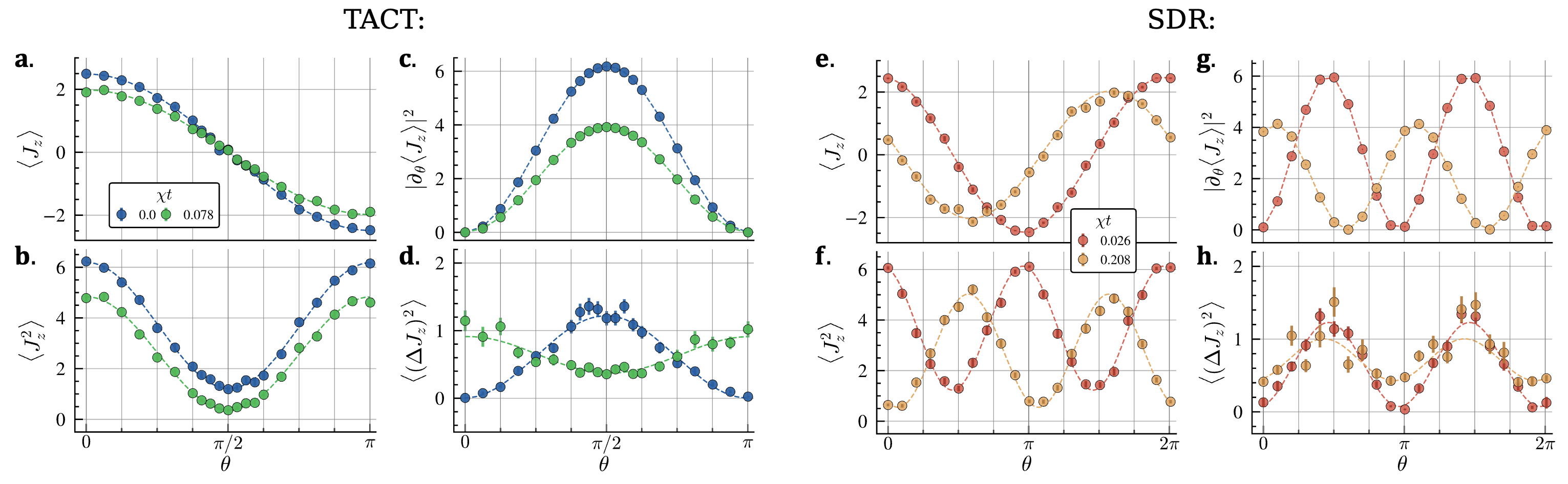}
    \caption{Characterization of Ramsey sensitivity enhancement for TACT- (left) and SDR-generated (right) probe states. Dashed lines in (a,b) and (e,f) are best fit curves to the sampled first and second moments for TACT and SDR, respectively. (c,g) The signal response strength as estimated from the fitted moments. Data points indicate the fit evaluated at the experimentally sampled rotation angles. (d,h) The estimated variance in $\hat{J}_z$ (data points) and the variance predicted by the fit (dashed lines).}
    \label{fig:sm_squeezing}
\end{figure}

\begin{figure}
    \centering
    \includegraphics[width=\textwidth]{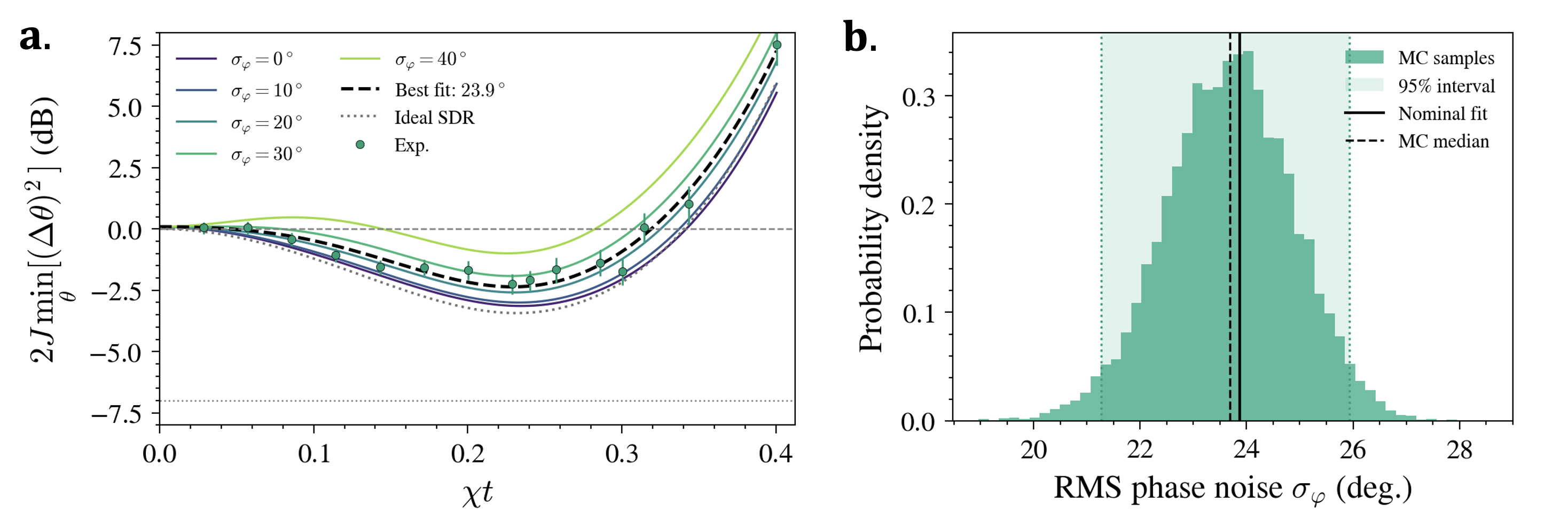}%
    \caption{Characterization of relative Raman--RF phase fluctuations. (\textbf{a}) Optimal Ramsey metrological gain as a function of the dimensionless SDR evolution time $\chi t$. Colored curves show the predictions of the full SDR model, including the uniform population background, for different rms relative phase fluctuations $\sigma_\varphi$. Experimental measurements are shown as points, and the dashed curve shows the best-fit phase-noise model with $\sigma_\varphi=23.9^\circ$. The dotted curve shows the ideal SDR prediction. The shaded region indicates the range of predicted gains associated with the 95\% confidence interval of $\sigma_\varphi$. (\textbf{b}) Distribution of the inferred rms phase fluctuations obtained by Monte Carlo propagation of the statistical uncertainties. The solid and dashed vertical lines indicate the nominal fit and the median of the sampled distribution, respectively, and the shaded region indicates the 95\% confidence interval.}
    \label{fig:sdr_phase_noise}
\end{figure}

% \begin{figure}
% 	\centering
%     \includegraphics[width=0.8\textwidth]{supplemental/sm_sqz_dynamics.png}
%     \caption{Resulting metrological gain for Ramsey type measurements with TACT- and SDR-generated probe states. Dashed green lines show predicated sensitivity gain from ideal TACT and SDR simulations. Solid orange lines show predicted QCRBs also from ideal TACT and SDR simulations.}
%     \label{fig:sm_sqz_dynamics}
% \end{figure}

\begin{figure}
	\centering
    \includegraphics[width=0.8\textwidth]{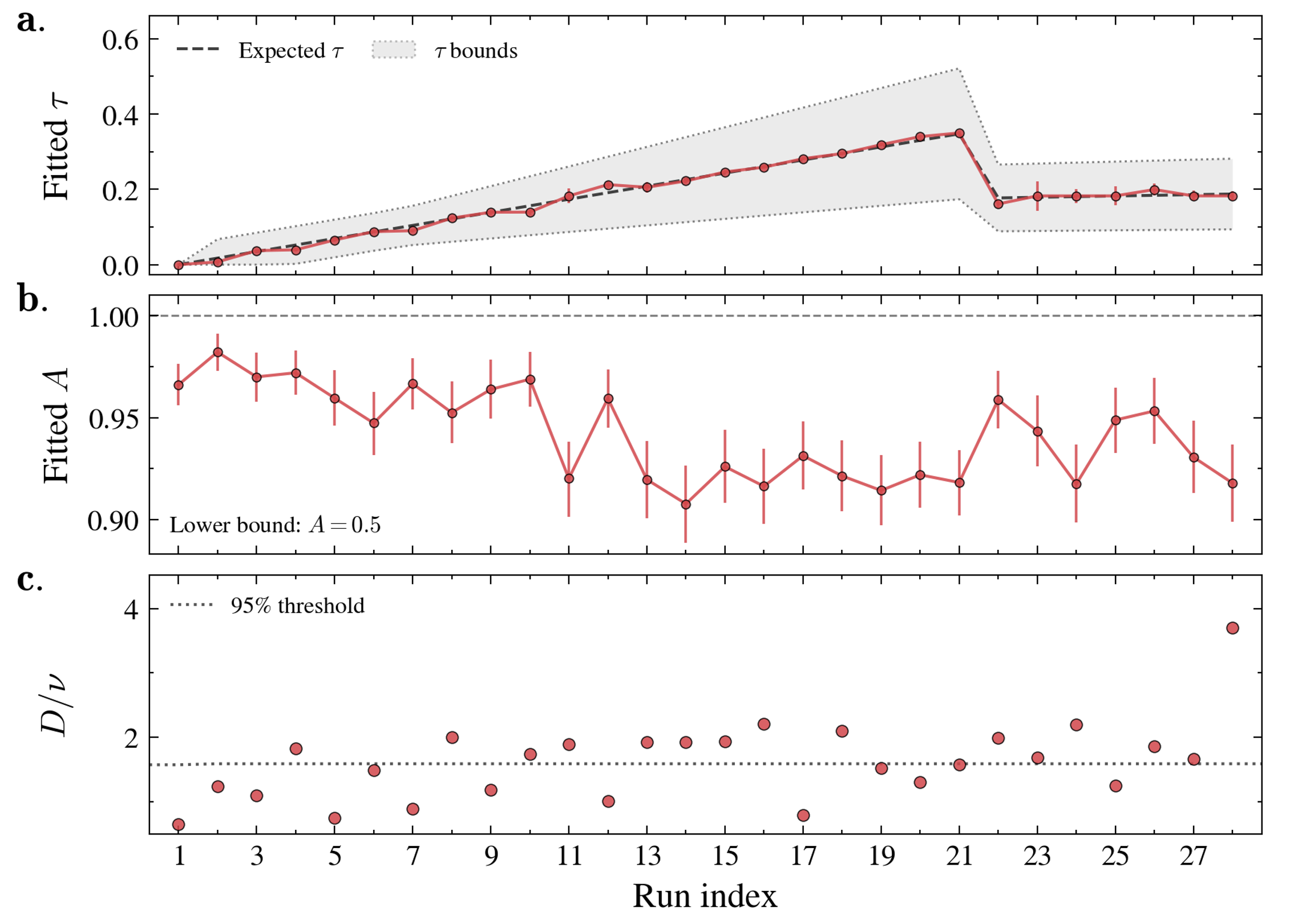}
    \caption{Summary of time-reversal response fits. (\textbf{a}) Fitted dimensionless interaction parameter $\tau$ for each experimental run, compared with the independently calibrated expectation $\tau_{\mathrm{expected}}=\chi t$ (dashed line). The shaded region indicates the bounds imposed during likelihood optimization. (\textbf{b}) Corresponding fitted return-probability amplitude $A$, constrained to the interval $[0.5,1]$. Error bars in (\textbf{a,b}) indicate the central 95\% intervals obtained from Monte Carlo uncertainty propagation. (\textbf{c}) Reduced binomial deviance $D/\nu$, where $\nu$ is the number of degrees of freedom. The dotted line indicates the nominal 95th percentile of the reduced-deviance distribution under the assumed response model.}
    \label{fig:sm_tr_fitting}
\end{figure}

% \begin{figure}
% 	\centering
%     \includegraphics[width=0.9\textwidth]{supplemental/sm_ramsey_contrast.png}
%     \caption{Spin coherence characterization.}
%     \label{fig:sm_ramsey}
% \end{figure}

% \begin{figure}
% 	\centering
%     \includegraphics[width=0.9\textwidth]{supplemental/sm_dc_sensitivity.png}
%     \caption{DC magnetic-field sensitivity. a) DC magnetic-field sensing protocol pulse sequences with squeezed states (top) and non-gaussian states (bottom). b) The optimal interrogation time for probe state generated by TACT pulse with duration $\chi t$. Green represents the Ramsey protocol which omits the second time-reversed TACT pulse, and uses full $\expval{J_z}$ readout. Blue represents the time-reversal protocol, which uses the initial state return probability $P(\theta)$. Stars indicate the best interrogation time at optimal field sensitivity across all TACT times. c) The resulting time-normalized sensitivity for each $\chi t$ at the optimal interrogation time $T_{\rm opt}$ accounting for our required state prep and measurement time per cycle.}
%     \label{fig:sm_dc_sensitivity}
% \end{figure}

\begin{figure}
	\centering
    \includegraphics[width=0.9\textwidth]{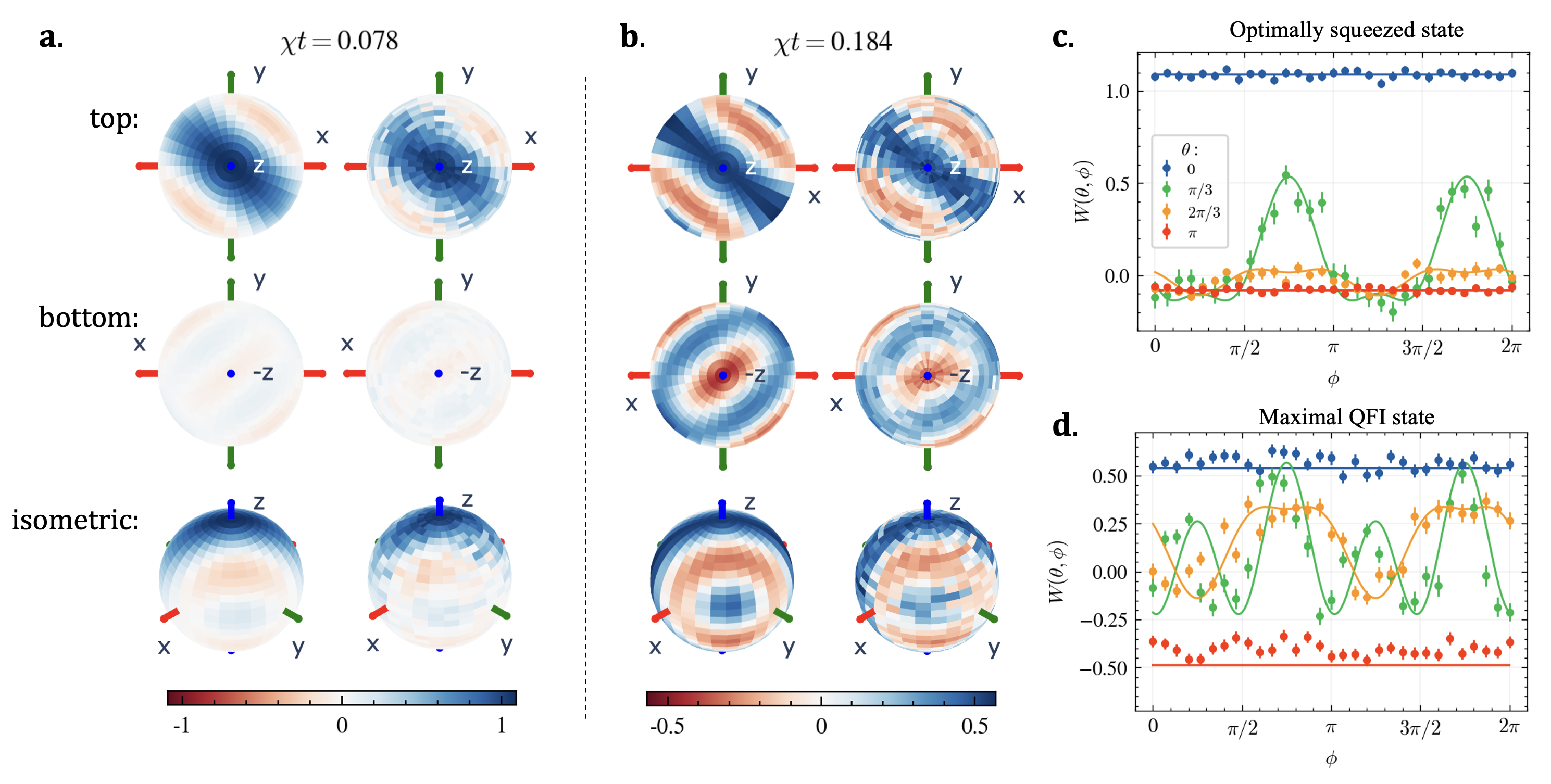}
    \caption{Wigner function tomography of TACT-generated states. (a) Simulated Wigner function plotted on a spin-5/2 Bloch sphere (left) and the experimental reconstruction (right). (b) Same as (a) but for longer TACT interaction time, near the maximal QFI state. (c) and (d) show phase scans at latitudes set by $\theta=[0,\pi/3,2\pi/3,\pi]$. Solid lines represent predicted scans for corresponding states generated by ideal TACT evolution.}
    \label{fig:sm_wigner_scans}
\end{figure}

 \begin{figure}[t]
    \centering
    \includegraphics[width=1\linewidth]{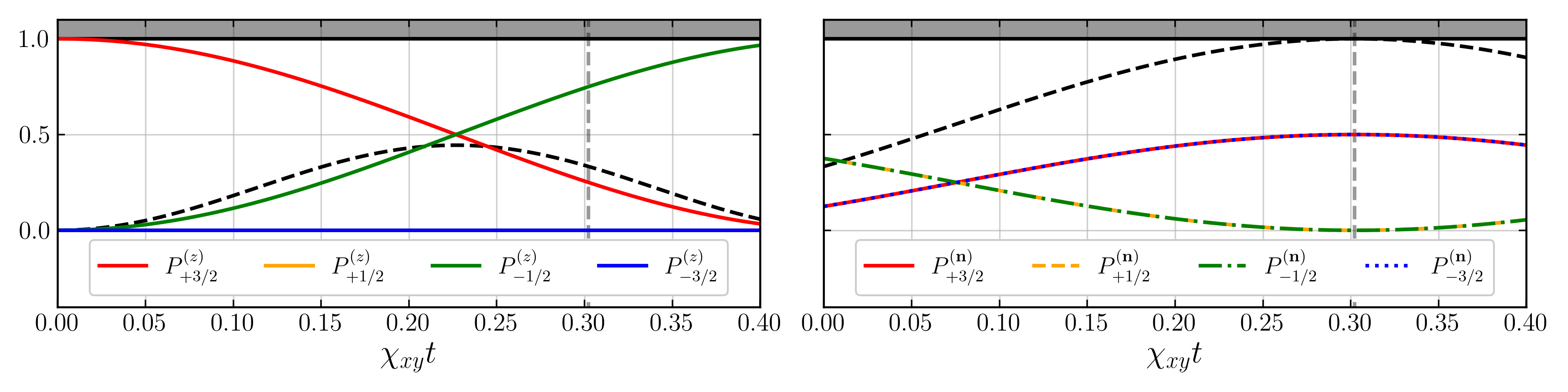}
    \caption{GHZ-state generation by a single TACT pulse for $J = 3/2$. Colored curves show the magnetic-sublevel populations for a qudit initialized in $\ket{ +3/2}$. Left: TACT couples only the $m=+3/2$ and $-1/2$ sublevels. The dashed black curve shows the QFI for rotations about $z$, normalized to the Heisenberg limit $4J^2=9$. Right: Populations along the equatorial axis $\mathbf{n}=(\hat{\mathbf{x}}-\hat{\mathbf{y}})/\sqrt2$, with the normalized axis-optimized QFI shown by the dashed black curve. At $\chi_{xy}t=\pi/(6\sqrt3)$ (vertical dashed line), the QFI reaches the Heisenberg limit and the state forms an equal coherent superposition of $m_{\mathbf n}=\pm3/2$. At this same time, the two occupied $z$-basis sublevels have populations $P^{(z)}_{+3/2} = 1/4$ and $P^{(z)}_{-1/2} = 3/4$, respectively.}
    \label{fig:j3half-populations}
\end{figure}

% \begin{figure}[t]
%     \centering
%     \includegraphics[width=0.5\linewidth]{supplemental/sm_sdr_oat_comparison.png}
%     \caption{Optimal QFI ($F_Q$) and squeezing parameter ($\xi_s^2$) for the OAT (blue) and SDR (green dashed) dynamics for a single spin-$5/2$ atom. Vertical red lines designate optimal TACT squeezing and QFIs. Upper shaded region delineates the SQL.}
%     \label{fig:OAT-SDR-comparison}
% \end{figure}

\begin{figure}[h!]
    \centering
    \includegraphics[width=1\linewidth]{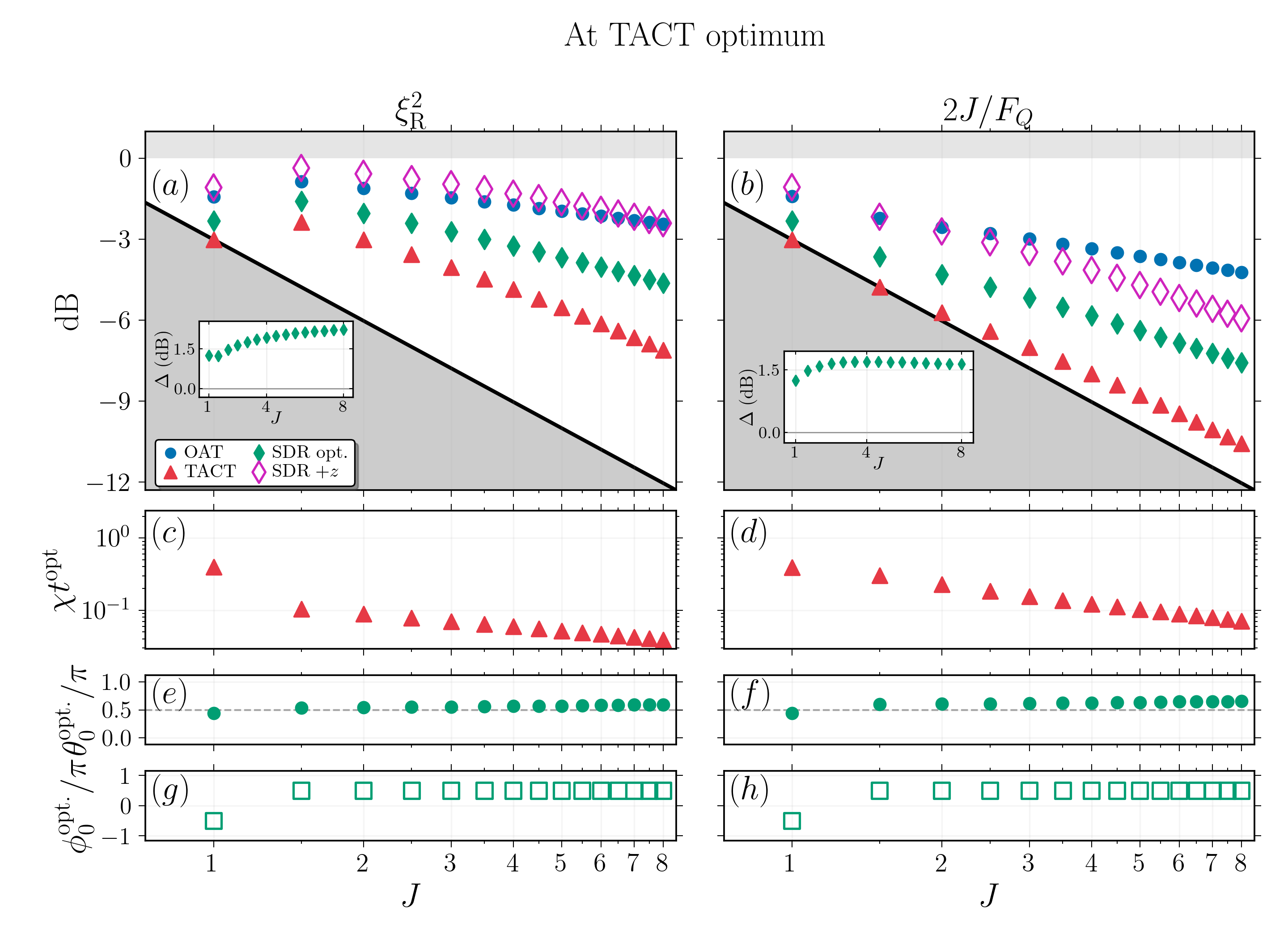}
    \caption{\textbf{Dependence of SDR metrological performance on the initial spin orientation at the optimal TACT preparation time.}(a) Wineland spin-squeezing parameter $\xi_{\mathrm{R}}^2$ and (b) normalized inverse quantum Fisher information $2J/F_Q$ as functions of the spin size $J$, evaluated at the respective optimal TACT preparation times shown in (c) and (d). We initialize OAT (blue circles) and TACT (red triangles) along $+y$ and $+z$, respectively. For SDR, we compare spin-coherent states with numerically optimized initial orientations (filled green diamonds) against the $+z$ initialization (open magenta diamonds). Insets show the additional metrological gain $\Delta$ obtained by optimizing the SDR initialization relative to $+z$. The black solid lines indicate the Heisenberg limit, while the shaded regions above delineate SQL performance. (e,f) Optimal initial polar angles $\theta_0^{\mathrm{opt}}$ and (g,h) azimuthal angles $\phi_0^{\mathrm{opt}}$ for SDR, obtained by independently minimizing $\xi_{\mathrm{R}}^2$ (left column) and maximizing $F_Q$ (right column) at the corresponding optimal TACT preparation times. Dashed horizontal lines indicate equatorial initialization.}
    \label{fig:SDR_at_TACT}
\end{figure}

\begin{figure}[h]
    \centering
    \includegraphics[width=1\linewidth]{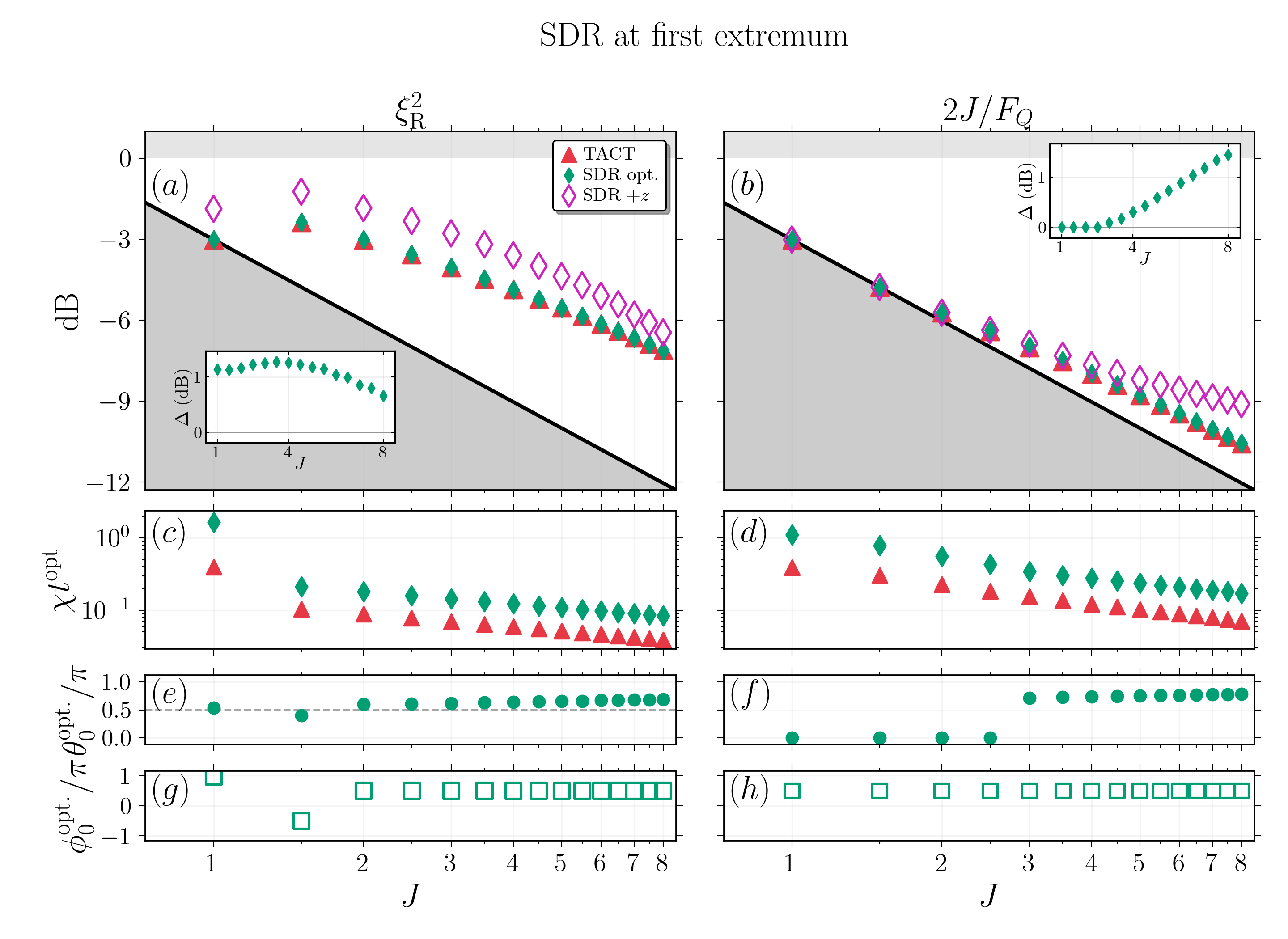}
    \caption{\textbf{Metrological performance of SDR at its first dynamical extremum.} (a) Wineland spin-squeezing parameter $\xi_{\mathrm{R}}^2$ and (b) normalized inverse quantum Fisher information $2J/F_Q$ as functions of the spin size $J$ for TACT (red triangles) and SDR (filled green diamonds), evaluated at their respective optimal preparation times shown in (c) and (d). For SDR, we optimize the initial spin-coherent orientation to minimize the first local minimum of $\xi_{\mathrm{R}}^2$ and maximize the first local maximum of $F_Q$. Open magenta diamonds correspond to $+z$ initialization, evaluated at the same SDR preparation times. Insets show the additional metrological gain $\Delta$ obtained by optimizing the initial orientation relative to $+z$. Black solid lines indicate the Heisenberg limit. (e,f) Initial polar angles $\theta_0^{\mathrm{opt}}$ and (g,h) azimuthal angles $\phi_0^{\mathrm{opt}}$ corresponding to the optimized SDR dynamics.}
    \label{fig:SDR_at_extremum}
\end{figure}

\begin{figure}[ht]
    \centering
    \includegraphics[width=0.6\linewidth]{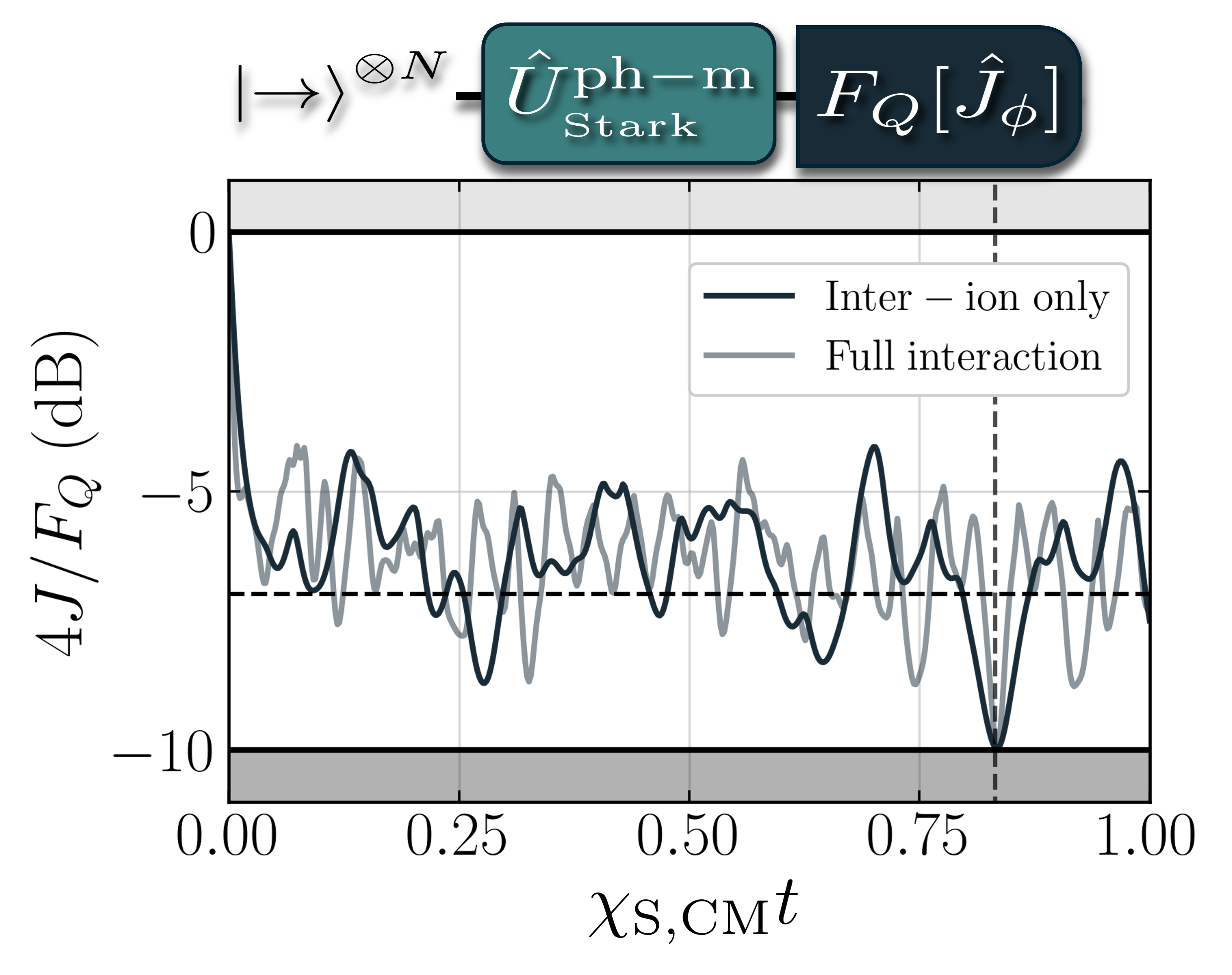}
    \caption{Collective-sensing performance for two spin-$5/2$ ions initialized in $\ket{\rightarrow}^{\otimes2}$, setting $s_\parallel=4/15$ in the ph-m Stark interaction. Optimal QCRB computed with respect to $\hat{J}_{\phi}$. Dark and light curves respectively exclude and retain the mediated intra-qudit terms ($k=l$). The vertical dashed line marks the near-Heisenberg sensitivity attained by the inter-ion-only interaction at $\chi_{\mathrm S}t\approx0.83$. Horizontal dashed line at $-6.99$ dB depicts the ion-separable QFI bound. Shaded regions delineate the SQL and Heisenberg limit.}
    \label{fig:ph-m-stark}
\end{figure}

%%%%%%%%%%%%%%%% SUPPLEMENTARY TABLES %%%%%%%%%%%%%%%

\clearpage

\begin{table} % Do not use \begin{table*}
    \centering
    \renewcommand{\arraystretch}{2.5}
    \setlength{\tabcolsep}{18pt}
    \caption{Scalar ($K=0$), vector ($K=1$), and tensor
    ($K=2$) polarizabilities, normalized by the squared
    reduced dipole matrix element
    $|d|^2=|\langle J^\prime||\mathbf{d}||J\rangle|^2$,
    for the three dipole-allowed angular momentum
    configurations \cite{Varshalovich1988}. The expressions apply for allowed
    transitions and tensor ranks $K\leq 2J$.}
    \begin{tabular}{c | c c c}
        & $J^\prime=J-1$ 
        & $J^\prime=J$ 
        & $J^\prime=J+1$ \\
        \hline
        % \hline
        $\alpha_0/|d|^2$
        & $\dfrac{1}{J(J+1)(2J+1)}$
        & $\dfrac{1}{J(J+1)(2J+1)}$
        & $\dfrac{1}{J(J+1)(2J+1)}$ \\
        
        $\alpha_1/|d|^2$
        & $\dfrac{1}{J(2J+1)}$
        & $\dfrac{1}{J(J+1)(2J+1)}$
        & $-\dfrac{1}{(J+1)(2J+1)}$ \\
        
        $\alpha_2/|d|^2$
        & $-\dfrac{1}{J(2J-1)(2J+1)}$
        & $\dfrac{1}{J(J+1)(2J+1)}$
        & $-\dfrac{1}{(J+1)(2J+1)(2J+3)}$ \\[5pt]
    \end{tabular}
    \label{tab:polarizabilities}
\end{table}

\begin{table}
\centering
\caption{Normalized optimal interaction time, optimal quantum Fisher information, and R\'enyi entropy at the optimal QFI time for the multi-qudit interaction protocols we consider.}
\begin{tabular}{c|c c c}
Protocol & $|\lambda|t_H$ & $F_Q^{\mathrm{opt}}$ & $S_2$\\
\hline
OAT & 0.2713 & 30.98 & 0.230\\
Stark & 0.2108 & 26.33 & 0.409\\
Twist, Stark & 0.1845 & 44.32 & 0.409\\
Twist, $15^\circ$ rotation, Stark & 0.1472 & 53.76 & 0.696\\
\hline
\end{tabular}
\label{tab:protocol-comparison}
\end{table}

%%%%%%%%%%% CAPTIONS FOR OTHER SUPPLEMENTARY FILES %%%%%%%%%%

\clearpage % Clear all remaining figures and tables then start a new page

%%%%%%%%%%%%%%%% SUPPLEMENTARY REFERENCES %%%%%%%%%%%%%%%

% Do NOT include a reference list in the supplement.
% All references must be in a single list at the end of the main text.
% The copyeditors will ensure that the correct reference list appears with each version of the paper
% (print, HTML, PDF, mobile app, metadata for bibliographic databases etc.)

\end{document}